\documentclass[useAMS,usenatbib]{mn2e}
\usepackage{graphicx}
\usepackage{amssymb}
\usepackage{rotating}
\usepackage{float}

\newcommand{\apj}{ApJ}

\newcommand{\mnras}{MNRAS}

\newcommand{\MC}{\multicolumn}
\newcommand{\kms}{km~s$^{-1}$}

\newcommand{\HI}{H{\sc i}}
\newcommand{\HII}{H{\sc ii}}
\newcommand{\sunn}{$_{\odot}$}
\newcommand{\p}{$\pm$}

\newcommand{\dg}{$\dagger$}
\newcounter{qub}
\newcommand{\qq}{\addtocounter{qub}{1}\arabic{qub}}

\title[Dwarfs in nearby voids: SALT spectroscopy, II]
{Dwarfs in nearby voids: results of SALT spectroscopy, II}

\author[S.A.~Pustilnik, A.Y.~Kniazev, A.L.~Tepliakova, Y.A.~Perepelitsyna]
{S.A.~Pustilnik,$^{1}$\thanks{E-mail: sap@sao.ru (SAP)} A.Y.~Kniazev,$^{2,3,4}$\thanks{E-mail: a.kniazev@saao.nrf.ac.za (AYK)}
A.L.~Tepliakova,$^{1}$ Y.A.~Perepelitsyna,$^{1}$ \\
$^1$ Special Astrophysical Observatory of RAS, Nizhnij Arkhyz, Karachai-Circassia 369167, Russia \\
$^2$ South African Astronomical Observatory, PO Box 9, 7935 Observatory,  Cape Town, South Africa \\
$^3$ Southern African Large Telescope Foundation, PO Box 9, 7935 Observatory, Cape Town, South Africa \\
$^4$ Sternberg Astronomical Institute, Lomonosov Moscow State University, Universitetskij Pr. 13,  Moscow 119992, Russia
}

\begin{document}

\label{firstpage}

\date{Accepted: 2026 March 3; Recieved: 2026 March 2;  in original form: 2026 January 22}

\pagerange{\pageref{firstpage}--\pageref{lastpage}} \pubyear{2026}

\maketitle

\begin{abstract} 
We present results of spectroscopy with the Southern African Large Telescope of 35 objects
from the Nearby Void Galaxy (NVG) sample, residing in the Local Volume (LV). The observed galaxies represent mainly
the intermediate range of luminosities, with M$_{\rm B,tot}$ between  --14.7 and --17.3~mag.
For 28 galaxies, confirmed as residing in the nearby voids, we obtain spectra of the diverse quality.
For all of them, we detect hydrogen and strong oxygen lines that allow us to derive parameter O/H in the
observed \HII\ regions. For 16 galaxies, we detect the faint line [O{\sc iii}]$\lambda$4363,
which allows us to directly derive the electron temperature T$_{\rm e}$ and obtain their
gas O/H by the direct method.
For two objects without [O{\sc iii}]$\lambda$4363 line, their value of 12+log(O/H) falls below $\sim$7.4~dex.
To estimate their O/H, we use the empirical 'strong line' method of Izotov et al.
For 10 objects without [O{\sc iii}]$\lambda$4363 line, with the higher O/H, the modified version of the
'semi-empirical' method of Izotov and Thuan is used. It takes into account the effect of
the excitation parameter O$_{\mathrm 32}$ on the empirically estimated T$_{\rm e}$.
Of the 35 objects from the parent NVG sample, seven have mistaken radial velocities and do not reside in the nearby voids.
We summarise the current status of the LV void galaxies spectral study.
We also discuss the two LV strong metallicity-outliers, DDO215 and ESO252-001, resembling the unusual
distant void galaxy VGS~12 with the compelling evidence of cold accretion.
\end{abstract}


\section[]{Introduction}
\label{sec:intro}
\setcounter{figure}{0}

Voids are enormous regions of the reduced density of matter as seen in the large-scale
structure (LSS) of the Universe. They are well traced observationally as delineated by the luminous galaxies
on the slices of wedge diagrams. They also naturally emerge in models of the LSS as presented in
various N-body simulations \citep[e.g.][and references there]{Weygaert16}.
Due to the specific conditions in voids, their galaxies and substructures can have properties of delayed
formation and evolution, and thus resemble galaxies in the early Universe \citep[e.g.][]{Aragon13, Weygaert16, Aragon19}

To-date, theoretical predictions and N-body simulations of void galaxies are limited
in mass resolution, and hence, only a few clear predictions of void galaxy properties are published
\citep[e.g.][]{Kreckel11b, Curtis2024}. In the observational context, despite several void galaxy samples
are studied, all of them but our own are rather distant, with the typical distances of 80 to 200 Mpc:
e.g., VGS (Void Galaxy Survey) \citep{Kreckel12} and CAVITY \citep{CAVITY2023}.
Due to the apparent magnitude limit of the main redshift surveys used for formation of void galaxy samples,
and to the applied statistical completeness requirements, their lower absolute B,r magnitudes are limited
at about --17~mag. Therefore, most of these void galaxy studies probe only the upper part of void galaxy
luminosity function   \citep[LF; e.g.,][and references therein]{Rojas05,Patiri06,Kreckel12,CAVITY2023}.

We are realising an alternative approach of studying the void galaxy sample(s), aimed to the objects
residing in the nearby voids, with the distances  D $\lesssim$ 20-25 Mpc. This allows one to consider much less
luminous and less massive void galaxy population, with M$_{\rm B}$ $\lesssim$ --10~mag.

In our previous works we were interested in the search for new eXtremely Metal Poor (XMP, 12+log(O/H) $\lesssim$ 7.3
dex) dwarfs in the nearby voids, which predominantly are the lowest luminosity objects; they have M$_{\rm B}$
fainter than \mbox{--14~mag}. In total, about 30 XMP void dwarfs were found with 12+log(O/H) = 7.05 -- 7.3~dex
\citep{DDO68,J0926,PaperIII,PEPK19,XMP.SALT,XMP.BTA,SALT2,U3672}. The general trend of void galaxies to be more
metal-poor than
their counterparts with the similar luminosity in a denser environment was firmly demonstrated in the papers mentioned
earlier. However, to address a broader picture of void galaxy evolution, including both their diversity and the possible
dependence of their properties on mass or luminosity, one needs a more extensive data on their gas metallicity,
stellar and baryon masses and kinematics of their material.

In our previous study of the unbiased sample of a hundred galaxies within the nearby Lynx-Cancer void
\citep{PaperI,Triplet,PaperIV,PaperVI,PaperVII}, several interesting results were obtained. However, due to rather small
statistics and only one void explored, it took a larger and more representative void galaxy sample, in order to confirm
and expand the early results. The current unbiased study of all about 240 void galaxies within the Local Volume (LV) is,
thus, a natural continuation of the Lynx-Cancer void study.

In particular, for completion of the spectral study of the whole sample, more data for void galaxies in the upper part
of the LF, up to \mbox{M$_{\rm B} \sim$ --19~mag}, are needed. For the above-mentioned samples of galaxies in the distant
voids, the range of the absolute magnitudes of --17 to --20~mag is well represented. However, very few data on their
gas metallicity is published to date \citep[e.g.][]{Kreckel15}.
While, in general, more massive galaxies have the tendency to be more self-organised and less-dependent on the environment,
the real diversity of their properties in voids was not properly addressed.

In this context, an interesting example of such a galaxy, VGS~12, with M$_{\rm B}$=--19.2~mag
and with the highly reduced gas metallicity (by $\sim$0.7~dex in 12+log(O/H)) was recently
presented  by \citet{Egorova2025}. Such unusual objects represent an interesting subgroup, in which the accretion of
the unprocessed intergalactic gas can have the profound effects on galaxy properties and evolution. While VGS~12 is
a distant galaxy at D$\sim$76~Mpc, in the NVG sample of \citet[][hereafter PTM19]{PTM19} within the volume with
D $\leq$ 25~Mpc, there are
many galaxies with similar luminosities, which, thanks to their proximity, can be searched for this phenomenon and
studied in more detail. In particular, there are several void 'luminous' disc galaxies within the Local Volume.
\citet{Egorova2019} recently compiled a sample of 18 intermediate luminosity galaxies in the nearby voids for the search
for intergalactic gas accretion. One of their selection criteria was the substantially reduced gas metallicity.

In this paper we present the results of spectroscopy of 35 objects, originally selected as void galaxies within
the LV. See details of the sample in Section~\ref{sec:sample}.
We address the gas metallicity of more luminous void galaxies, mostly with M$_{\rm B}$  range of --14.7 to --18~mag.
As a test of the possible effect of void environment on this evolutionary parameter, we compare the obtained data
with that for the 'reference' sample of the Local Volume late-type galaxies, residing in a denser environment, presented
by \citet{Berg12}.

\setcounter{qub}{0}
\begin{table*}
\begin{center}
\caption{Journal of SALT spectral observations. Void galaxies}
\label{tab:journal}
\hoffset=-2cm
\begin{tabular}{r|l|l|l|r|l|c|c} \hline  \hline \\ [-0.2cm]
\MC{1}{r|}{} &
\MC{1}{c|}{Name} &
\MC{1}{c|}{Date} &
\MC{1}{c|}{Galaxy coord.}&
\MC{1}{c|}{Exp.time}&
\MC{1}{c|}{PA} &
\MC{1}{c|}{$\theta$\arcsec}&
\MC{1}{c}{Airmass}  \\

\MC{1}{r|}{} &
\MC{1}{c|}{1} &
\MC{1}{c|}{2} &
\MC{1}{c|}{3} &
\MC{1}{c|}{4} &
\MC{1}{c|}{5} &
\MC{1}{c|}{6} &
\MC{1}{c}{7} \\
\hline 
\qq&ESO409-015    &2023.08.10 &J000531.9-280554  & 2$\times$1100& 326.5 & 1.8 & 1.24 \\
\qq&UGC00695      &2023.08.15 &J010746.5+010350  & 2$\times$1100& 138   & 1.4 & 1.22 \\
\qq&ESO115-021    &2024.08.06 &J023747.8-612025  & 2$\times$1100&  38.5 & 1.9 & 1.26 \\
\qq&ESO154-023    &2024.08.02 &J025650.2-543414  & 2$\times$1100&  47   & 1.6 & 1.28 \\
\qq&NGC1311       &2024.08.30 &J032006.9-521108  & 2$\times$1100&  41.5 & 1.9 & 1.21 \\
\qq&IC1959        &2024.07.31 &J033312.6-502451  & 2$\times$1100& 326.5 & 1.6 & 1.27 \\
\qq&ESO302-021    &2024.11.18 &J035552.6-404105  & 2$\times$1100&   9   & 1.5 & 1.22 \\
\qq&ESO359-029    &2024.11.22 &J041250.6-330012  & 1$\times$1200&  57   & 1.9 & 1.19 \\
\qq&ESO119-016    &2024.10.03 &J045129.2-613903  & 2$\times$1100&  35.5 & 1.6 & 1.18 \\
\qq&HIJ0525-63    &2023.10.17 &J052553.4-631547  & 2$\times$1100&   2   & 1.4 & 1.20 \\
\qq&PGC017603     &2024.11.29 &J054142.2+064051  & 2$\times$1100& 330.5 & 1.7 & 1.29 \\
\qq&PGC017716     &2024.11.28 &J054502.1+050409  & 2$\times$1100&  36.5 & 1.9 & 1.28 \\
\qq&ESO364-029    &2024.10.05 &J060545.0-330454  & 2$\times$1100& 306.5 & 1.3 & 1.17 \\
\qq&ESO490-017    &2024.11.28 &J063757.1-260001  & 2$\times$1100& 103.5 & 1.7 & 1.23 \\
\qq&PGC076040     &2024.11.30 &J064656.6-175627  & 2$\times$1100&  18   & 2.0 & 1.25 \\
\qq&ESO059-001    &2023.11.10 &J073118.5-681115  & 2$\times$1100& 132.5 & 1.5 & 1.26 \\
\qq&ESO496-010    &2023.11.11 &J084906.0-261917  & 2$\times$1100& 315.5 & 1.5 & 1.19 \\
\qq&PGC044982     &2024.05.06 &J130214.4-171415  & 2$\times$1100&  59.8 & 1.5 & 1.23 \\
\qq&ESO274-001    &2024.06.08 &J151413.4-464833  & 2$\times$1100&  37.5 & 1.3 & 1.39 \\
\qq&HIPASSJ1558-10 &2024.06.09 &J155820.1-103215  & 2$\times$1100& 306   & 1.4 & 1.26 \\
\qq&IC4951        &2024.05.15 &J200931.8-615101  & 2$\times$1100& 349.5 & 1.4 & 1.17 \\
\qq&NGC7064       &2024.07.30 &J212903.0-524603  & 2$\times$1100&  95.34& 1.6 & 1.18 \\
\qq&PGC069224     &2023.09.06 &J223454.5-044206  & 2$\times$1100& 287   & 1.8 & 1.26 \\
\qq&PGC069415     &2024.06.09 &J223908.8-044537  & 2$\times$1100&   0.5 & 1.5 & 1.27 \\
\qq&ESO346-007    &2024.06.14 &J225323.9-384758  & 2$\times$1100& 336.5 & 1.4 & 1.17 \\
\qq&PGC069990     &2023.06.23 &J225445.2-265324  & 2$\times$1100&   3.5 & 1.6 & 1.19 \\
\qq&NGC7412A      &2024.06.09 &J225709.0-424817  & 2$\times$1100&  94   & 1.5 & 1.25 \\
\qq&PGC732721     &2023.07.22 &J230243.7-290904  & 2$\times$1100&  53   & 1.7 & 1.17 \\
\hline \hline \\[-0.2cm]
\end{tabular}
\end{center}
\end{table*}

\setcounter{qub}{0}
\begin{table*}
\begin{center}
\caption{Journal of SALT spectral observations. Objects with wrong velocities}
\label{tab:journal}
\hoffset=-2cm
\begin{tabular}{r|l|l|l|r|l|c|c} \hline  \hline \\ [-0.2cm]
\MC{1}{r|}{} &
\MC{1}{c|}{Name} &
\MC{1}{c|}{Date} &
\MC{1}{c|}{Galaxy coord.}&
\MC{1}{c|}{Exp.time}&
\MC{1}{c|}{PA} &
\MC{1}{c|}{$\theta$\arcsec}&
\MC{1}{c}{Airmass}  \\

\MC{1}{r|}{} &
\MC{1}{c|}{1} &
\MC{1}{c|}{2} &
\MC{1}{c|}{3} &
\MC{1}{c|}{4} &
\MC{1}{c|}{5} &
\MC{1}{c|}{6} &
\MC{1}{c}{7} \\
\hline 
\qq&PGC771694     &2024.11.22 &J000103.0-260521  & 2$\times$1100&  98   & 1.9 & 1.27 \\
\qq&PGC712531     &2024.08.05 &J033903.0-304921  & 2$\times$1200&  98   & 2.1 & 1.23 \\
\qq&PGC3078543    &2024.05.15 &J163606.9-573246  & 2$\times$1100& 357   & 1.4 & 1.32 \\
\qq&PGC064718     &2023.05.26 &J202733.8-550525  & 2$\times$1100&  41   & 1.7 & 1.22 \\
\qq&PGC677866     &2023.05.26 &J215749.0-331932  & 2$\times$1100&  65.5 & 2.0 & 1.17 \\
\qq&PGC3221776    &2023.07.16 &J221532.3-280342  & 2$\times$1100& 198   & 1.5 & 1.17 \\
\qq&PGC749455     &2023.11.11 &J231758.1-274907  & 2$\times$1100&  88.5 & 1.4 & 1.26 \\
\hline \hline \\[-0.2cm]
\end{tabular}
\end{center}
\end{table*}

The paper is structured as follows. Section~\ref{sec:sample} outlines the galaxy sample.
Section~\ref{sec:observing} covers the SALT spectroscopic observations and the data
reduction procedure. Section~\ref{sec:OH} details the emission-line flux measurements
and the methods adopted for O/H determination. Section~\ref{sec:results} reports the
derived gas O/H values for all observed galaxies. Section~\ref{sec:discussion} discusses
these results in a broader context, and Section~\ref{sec:conclusions} summarises our
main findings. The on-line supplementary materials include: finding charts for all
programme galaxies with the spectrograph slit orientation overlaid (Appendix~A), based on the images
from the Legacy database \citep{Legacy};
plots of the 1D spectra (Appendix~B); and tables of measured line intensities,
derived physical parameters, and 12+log(O/H) values (Appendix~C).
Throughout this paper we adopt a Hubble constant of 73~\kms~Mpc$^{-1}$ within the
Local Volume, consistent with the value used for the NVG sample in PTM19.

\section[]{Sample}
\label{sec:sample}

The parent sample of void galaxies within the volume  with the distances of $\leq$25 Mpc from the Local Group
was presented in PTM19.
We refer to this sample as the 'Nearby Void Galaxy' (NVG) sample. Its original list includes 1354 galaxies
(about 1/5 of all known in the volume).
A substantial part of them falls within the LV (adopted as the volume  within the border D $\leq$ 11~Mpc).
This subsample of the NVG sample consisted originally of about 260 galaxies. In course of the current study, it
was cleaned, since about twenty objects after spectral observations revealed radial velocities outside the
LV limits. The first results of its spectral study are published in \citet{SALT2}.
The 'final' version of the LV void galaxy sample with several value-added parameters and their analysis is under preparation.

As for the parent NVG sample, its main parameters are summarised in PTM19. We briefly review them here.
The full range of the absolute blue magnitudes M$_{\rm B}$ is \mbox{[--7.5, --20.5]~mag}, with the median
M$_{\rm B,med} \sim$  --15.2~mag.
The main part of the NVG sample is comprised of late spirals and dwarf irregulars. More than a half of them are the
low surface brightness (LSB) galaxies.  The distribution on the hydrogen mass in void galaxies is also very broad,
with  log(M(\HI)/M\sunn) = 5.5 -- 9.7, with the median of 8.5.
For about a thousand NVG sample galaxies with known \HI\ data,  gas richness, the ratio M(\HI)/L$_{\rm B}$, varies from
gas-poor (of 0.03) to very gas-rich (of 26), with the median of $\sim$1.

\section[]{SALT observations and data processing}
\label{sec:observing}

Spectroscopic observations were performed with the SALT
\citep[SALT;][]{Buck06,Dono06} operating in service mode during the period between
May 2023 and November 2024 (for details see Tables~1 and 2). The observations utilised
the Robert Stobie Spectrograph \citep[RSS;][]{Burgh03,Kobul03} equipped with
the VPH diffraction grating PG0900 and a long slit of 1.5\arcsec\ by 8\arcmin\
providing spectral coverage from 3600\AA\ to 6700~\AA\ with an achieved spectral
resolution of FWHM$\sim$6.0~\AA.
The spectral data were acquired using a binning factor of four in the
spatial dimension and two in the spectral dimension, resulting in final
spatial sampling of 0\farcs51~pixel$^{-1}$ and spectral sampling of 0.97~\AA\,pixel$^{-1}$.

Atmospheric refraction at arbitrary slit position angles was compensated by the
Atmospheric Dispersion Compensator (ADC) built into the RSS.
Spectrophotometric standard stars were observed during twilight as part of the SALT
routine calibration programme. A distinctive optical property of SALT is its moving
(unfilled) entrance pupil: the illuminated fraction of the primary mirror changes
continuously over the course of any given exposure, so the instantaneous collecting
area is not constant. As a result, an absolute flux calibration cannot be obtained.
However, because all optical elements and detector systems remain unchanged between
target and standard-star observations, a relative flux calibration is fully achievable,
and the relative spectral energy distribution (SED) of each target can be reliably
recovered. To this end, we used a set of well-characterised spectrophotometric standards
whose spectra were employed to map the wavelength-dependent sensitivity of the combined
telescope--spectrograph system and to correct the observed galaxy SEDs accordingly.

Primary data reduction used the SALT science pipeline \citep{2025JATIS..11b8005K},
which performs bias and overscan subtraction, per-amplifier gain correction,
cross-talk removal, and CCD mosaic assembly.
All subsequent long-slit reduction steps -- extraction, wavelength calibration,
and flux calibration -- followed the procedures described in \citet{Kniazev2022}.

\section[]{Line measurements and O/H determination}
\label{sec:OH}

The procedures for measuring emission-line fluxes in 1D spectra are described in
detail in \citet{Kniazev04}; the same approach was applied in \citet{SALT2}, where
a concise summary can be found.
Briefly, after establishing a robust estimate of the continuum level and its noise,
\mbox{MIDAS}\footnote{MIDAS is an acronym for the European Southern Observatory
package -- Munich Image Data Analysis System.}-based
routines are used to fit emission lines in the continuum-subtracted spectrum with
single Gaussians or, when required, with blends of two or three Gaussian components.

Among the processing steps applied to the measured line fluxes, a key one is
the iterative scheme of \citet{ITL94}, which simultaneously accounts for
interstellar dust reddening and for Balmer absorption in the underlying
young stellar continuum. The iteration converges on a self-consistent pair of values:
the absorption equivalent width $EW(\rm abs)$ and the extinction coefficient
$C(\rm H\beta)$. Throughout this procedure we adopt Case~B Balmer-line ratios
$I(\lambda)/I(\rm H\beta)$ from \citet{Brocklehurst71}.

Oxygen abundances via the classic electron-temperature (T$_{\rm e}$) method rely on
the standard two-zone nebular model of \citet{Aller1984}. Because T$_{\rm e}$
differs between the high- and low-ionisation zones of an \HII\ region
\citep[e.g.][]{Stasinska1990}, separate temperatures must be determined for
O$^{++}$ and O$^{+}$. The temperature T$_{\rm e}$(O$^{++}$) is obtained from
the flux ratio I($\lambda$4363)/I($\lambda$4959$+$$\lambda$5007) of the
[O{\sc iii}] lines, solved using the five-level atom formalism of \citet{Aller1984};
the electron density N$_{\rm e}$ entering this calculation is derived from the
[S{\sc ii}] doublet ratio I($\lambda$6717)/I($\lambda$6731). Because the
[S{\sc ii}] doublet falls outside our spectral range, we fix
N$_{\rm e} = 10$~cm$^{-3}$ throughout, a value typical of \HII\ regions in galaxies.

The temperature T$_{\rm e}$(O$^{+}$) was inferred via the empirical relation
linking T$_{\rm e}$(O$^{+}$) to T$_{\rm e}$(O$^{++}$) from \citet{ITL94},
which is grounded in the grid of photoionised \HII-region models of
\citet{Stasinska1990}. Ionic abundances O$^{+}$/H$^{+}$ and
O$^{++}$/H$^{+}$ were then computed using equations (3) and (5) of
\citet{Izotov2006}.

Due to the relatively low fluxes in the emission lines in about a half of the observed
\HII-regions, the principal weak line,
[O{\sc iii}]$\lambda$4363~\AA, used for the determination of the electron
temperature T$_{\rm e}$ in the 'direct' (T$_{\rm e}$) method,
was not detected in the substantial part of our targets. Therefore, to estimate O/H
in \HII\ regions of these galaxies, we used the semi-empirical method
suggested by \citet{IT07} and modified, as described in \citet{XMP.BTA}. The 'modified semi-empirical'
(hereafter 'MSE') takes into account the substantial dependence of T$_{\rm e}$, derived with the method
of \citet{IT07} (based only on $R_{\mathrm 23}$), on the excitation parameter $O_{\mathrm 32}$
(the ratio of line fluxes of [O{\sc iii}]$\lambda$5007 and [O{\sc ii}]$\lambda$3727). See more
details in papers of \citet{XMP.BTA, SALT2}.

When T$_{\rm e}$ is estimated via mse method, the rest of the
calculations  of the ionic abundances of O$^{+}$/H$^{+}$ and O$^{++}$/H$^{+}$
uses the standard equations of the classic T$_{\rm e}$ method, that is
the same formulae (3) and (5) from \citet{Izotov2006}.

The internal scatter of the mse method is 0.09~dex in log(O/H). It corrects
the systematic offset present in the original calibration of \citet{IT07} and,
crucially, it is valid over a much broader range of the excitation parameter
$O_{\mathrm 32}$ than the restricted interval ($\sim$2--6) of the original \citet{IT07} paper.

This extended applicability is important for our sample: a large fraction of the
\HII-regions lacking a detectable [O{\sc iii}]$\lambda$4363 line have
$O_{\mathrm 32} \lesssim 1.0$, well outside the domain of the unmodified \citet{IT07} relation.
O/H values obtained with the MSE method are flagged as (m) in
Column~9 of Table~\ref{tab:prop_summary}.

For \HII-regions in the lowest metallicity regime,
\citet{Izotov19DR14} suggested an improved empirical method,
which uses the relative fluxes of strong oxygen lines with respect of
H$\beta$. Namely, their Equation (1) reads as:
$$12+\log({\rm O/H}) = 0.950 \times \log(R_{\mathrm 23} - 0.08\times O_{\mathrm 32}) + 6.805 $$
This relation, calibrated on the large number of \HII-regions with O/H, derived
via the direct (T$_{\rm e}$) method, accounts for the large
scatter in the excitation parameter, of $O_{\mathrm 32} (\sim$0.5 -- 50)
 in various
\HII-regions and, thus, reduces the relatively large internal rms scatter of the other
empirical methods based on the strong oxygen lines, down to only $\sim$0.04~dex.
However, its applicability is limited only to the range of 12+$\log$(O/H) $\lesssim$ 7.5.
The above relation was slightly modified by \citet{Izotov21} to account \HII\ regions
with the highest observed values of O$_{\mathrm 32}$.
For presented here rather low-excitation \HII\ regions this modification does not affect the derived estimates of O/H.

Since we have among our observed galaxies two objects satisfying this condition, we use this
method for them and attach index (s) to this way derived value of O/H  in Column~9 of
Table~\ref{tab:prop_summary}, and denote them hereafter as O/H(s).

As demonstrated in \citet{XMP.BTA}, the zero-point of the 12+log(O/H)(s) scale
is offset by $\sim$0.01~dex relative to the direct-method scale 12+log(O/H)(T$_{\rm e}$).
To place all O/H estimates on a uniform footing, the values of 12+log(O/H)(s)
listed in Table~\ref{tab:prop_summary} have been corrected downward by 0.01~dex
with respect to the raw output of the \citet{Izotov19DR14} formula.

\setcounter{qub}{0}
\begin{table*}
\caption{Observed nearby void dwarfs and new O/H data} 
\begin{tabular}{r|l|l|l|l|r|r|l|l|p{3.0cm}} \hline\hline
No.&\MC{1}{c}{Name}&\MC{1}{c}{J2000 Coord}& V$_{\rm orig}$ & D\dg &B$_{\rm t}$ &A$_{\rm B,int}$ &M$_{\rm B}$ & 12+$\log$(O/H) & Notes \\
   &              &                  &\kms      &  Mpc  &mag  &mag    & mag    & $\pm$err.          &       \\
 1 &\MC{1}{c}{2}  &\MC{1}{c}{3}&\MC{1}{c}{4}    &   5     & 6   &   7 &     8  &\MC{1}{c}{9}        &\MC{1}{c}{10}   \\ 
\hline
\qq&ESO409-015    &J000531.9-280554  & 732\p6   &   8.7\dg&15.13&0.00 &--14.65 & 7.78 .02 d         &                \\ 
\qq&UGC00695      &J010746.5+010350  & 636\p1   &   9.2~  &15.33&0.00 &--14.60 & 7.63 .09 d,m       &                \\ 
\qq&ESO115-021    &J023747.8-612025  & 514\p4   &   5.1\dg&13.18&0.28 &--15.73 & 7.80 .08 d,m       &  aver. 3 knots \\ 
\qq&ESO154-023    &J025650.2-543414  & 575\p3   &   5.9\dg&12.74&0.25 &--16.41 & 7.92 .07 d,m       &  aver. 3 knots \\ 
\qq&NGC1311       &J032006.9-521108  & 571\p4   &   5.6\dg&13.39&0.00 &--15.41 & 7.77 .05 d,m       &  aver. 7 knots \\ 
\qq&IC1959        &J033312.6-502451  & 640\p4   &   6.2\dg&13.19&0.26 &--16.06 & 7.90 .05 d         &  aver. d,m     \\ 
\qq&ESO302-021    &J035552.6-404105  & 789\p5   &   9.7~  &15.61&0.00 &--15.35 & 7.85 .04 d         &  aver.         \\ 
\qq&ESO359-029    &J041250.6-330012  & 873\p10  &  10.2~  &14.83&0.11 &--15.39 & 8.02 .13 m         &                \\ 
\qq&ESO119-016    &J045129.2-613903  & 972\p4   &  11.0~  &14.89&0.16 &--15.58 & 7.82 .08 m         &  aver. 3 knots \\ 
\qq&HIPASSJ0525-63&J052553.4-631547  & 895\p6   &   9.8~  &14.96& ... &--15.23 & 8.16 .10 d,m       &  aver. d,m     \\ 
\qq&PGC017603     &J054142.2+064051  & 458\p5   &   8.9~  &15.70&0.00 &--16.33 & 7.89 .07 d,m       &  aver. 2 knots \\ 
\qq&PGC017716     &J054502.1+050409  & 375\p8   &   7.7\dg&15.55&0.14 &--17.06 & 7.78 .08 m         &  aver. 2 knots \\ 
\qq&ESO364-029    &J060545.0-330454  & 786\p3   &   9.2\dg&13.67&0.01 &--16.37 & 7.82 .04 d,m       &                 \\ 
\qq&ESO490-017    &J063757.1-260001  & 501\p2   &   6.3\dg&13.66&0.00 &--15.68 & 7.81 .09 d,m       &                \\ 
\qq&PGC076040     &J064656.6-175627  & 696\p3   &  10.6~  &16.91&0.16 &--15.20 & 8.04 .13 m         &                \\ 
\qq&ESO059-001    &J073118.5-681115  & 529\p3   &   4.6\dg&13.78&0.04 &--15.23 & 7.69 .06 m         &  aver. 3 knots \\ 
\qq&ESO496-010    &J084906.0-261917  & 809\p9   &   8.6\dg&14.83&0.00 &--15.27 & 7.88 .13 m         &  one outer knot\\ 
\qq&PGC044982     &J130214.4-171415  & 749\p2   &   5.8\dg&15.33&0.00 &--13.47 & 8.03 .19 m         &  v.low excit.  \\ 
\qq&ESO274-001    &J151413.4-464833  & 523\p2   &   2.8\dg&11.72&0.71 &--17.35 & 8.00 .09 m         &  aver. 2 knots \\ 
\qq&HIPASSJ1558-10&J155820.1-103215  & 935\p4   &  10.4~  &15.76&0.00 &--15.42 & 7.69 .06 d,m       &  aver. 2 knots \\ 
\qq&IC4951        &J200931.8-615101  & 814\p3   &   6.8\dg&14.03&0.25 &--15.54 & 7.69 .03 d,m       &  aver. 11 knots \\ 
\qq&NGC7064       &J212903.0-524603  & 803\p31  &  10.3~  &12.71&0.50 &--17.05 & 8.07 .05 d,m       &  aver. 5 knots  \\ 
\qq&PGC069224     &J223454.5-044206  & 889\p5   &  10.7~  &15.84&0.01 &--14.49 & 7.63 .06 m         &  aver. 3 knots  \\ 
\qq&PGC069415     &J223908.8-044537  & 830\p2   &   9.9~  &14.97&0.00 &--15.23 & 7.32 .03 s         &  aver. 2 knots \\ 
\qq&ESO346-007    &J225323.9-384758  & 926\p17  &   9.5~  &15.10&0.00 &--14.84 & 8.11 .15 m         &  one knot      \\ 
\qq&PGC069990     &J225445.2-265324  & 818\p6   &   8.5~  &15.27&0.11 &--14.62 & 8.15 .02 d         &  one knot      \\ 
\qq&NGC7412A      &J225709.0-424817  & 929\p3   &   9.4~  &14.51&0.29 &--15.68 & 7.73 .05 d,m       &  aver. 3 knots \\ 
\qq&PGC732721     &J230243.7-290904  & 779\p60  &   8.0~  &17.75&...  &--11.89 & 7.41 .05 s,m       &  w.mean  \\ 
\hline
\multicolumn{10}{p{17.5cm}}{Column descriptions for Table~3; full details are given in Sect.~\ref{ssec:results_void}. Col.~2: galaxy name as listed in the NVG catalogue. Col.~3:} \\
\multicolumn{10}{p{17.0cm}}{J2000 coordinates from NVG. Col.~4: heliocentric radial velocity and its uncertainty, in \kms. Cols.~5--8: distance (Mpc),} \\
\multicolumn{10}{p{17.0cm}}{apparent $B$ magnitude, internal $B$-band extinction, either from the {\it LVG} database, or estimated with the similar way, and absolute} \\
\multicolumn{10}{p{17.0cm}}{magnitude M$_{\rm B}$ corrected for internal extinction. Col.~9: 12+log(O/H) with its 1$\sigma$ uncertainty and the method flag: (d) -- direct} \\
\multicolumn{10}{p{17.0cm}}{T$_{\rm e}$ method; (mse) -- the modified semi-empirical calibration of \citet{IT07} as updated in \citet{XMP.BTA};} \\
\multicolumn{10}{p{17.0cm}}{(s) -- the empirical strong-line estimator of \citet{Izotov19DR14}. Col.~10: ancillary notes; see Sects.~\ref{ssec:comments_XMP} and~\ref{ssec:comments_void}} \\
\multicolumn{10}{p{17.0cm}}{for details. \dg\ denotes a distance measured independently of recession velocity via the TRGB method using {\it HST} imaging.} \\
\end{tabular}
\label{tab:prop_summary}
\end{table*}

\setcounter{qub}{0}
\begin{table*}
\caption{Observed NVG galaxies with wrong velocities}
\begin{tabular}{r|l|l|l|r|r|l|l|l|p{3.0cm}} \hline\hline
No.&\MC{1}{c}{Name}&\MC{1}{c}{J2000 Coord}& V$_{\rm orig}$ & V$_{\rm SALT}$&D     &B$_{\rm t}$ &$M_{\rm B}$ & 12+$\log$(O/H) & Notes \\
   &              &                  &\kms      &  \kms      &Mpc  &mag  &mag     & $\pm$err.          &       \\
 1 &\MC{1}{c}{2}  &\MC{1}{c}{3}&\MC{1}{c}{4}    &   5        & 6   &   7 &     8  &\MC{1}{c}{9}        &\MC{1}{c}{10}   \\
\hline
\qq&PGC771694     &J000103.0-260521  & 400\p59  & 40861\p45  &  6.2&18.81&--20.0  &  ....              &                 \\ 
\qq&AnonJ0257-5432\dg&J025703.9-543220& 575\p10 &  1040\p10  &  5.9&17.0:&--13.5: & 7.50 .14 m         & D$\sim$12.2 Mpc Void \#2\\ %
\qq&PGC712531     &J033903.0-304921  & 839\p123 &  1055\p20  & 10.9&18.29&--12.5  & 8.18 .19 m         & D$\sim$13.9 Mpc \\ %
\qq&PGC3078543    &J163606.9-573246  & 818\p8   & ...        &  6.9& ... & ...    &  ...               & WKK wrong ident. \\ %
\qq&PGC064718     &J202733.8-550525  & 831\p52  & 10802\p90  & 10.6&15.24&--20.8  &  ...               & Only abs.      \\ 
\qq&PGC677866     &J215749.0-331932  & 989\p89  & 8019\p20   & 13.5&19.09&--16.1  & 7.78 .16 m         &                \\ 
\qq&PGC3221776    &J221532.3-280342  & 869\p123 & 15768\p20  & 12.1&19.18&--17.5  &  ...               &                \\ 
\qq&PGC749455     &J231758.1-274907  & 750\p54  & 30980\p20  & 10.1&18.31&--19.9  &  ...               &                \\ 
\hline
\multicolumn{10}{p{17.5cm}}{Table~4 content is the same as for Table~3 besides Column 5 (V$_{\rm SALT}$) and absent column for A$_{\rm B,int}$.} \\
\multicolumn{10}{p{17.5cm}}{\dg AnonJ0257-5432 is a background SF galaxy seen through the NE edge of ESO154-003}. \\ %
\end{tabular}
\label{tab:wrong_summary}
\end{table*}

\section[]{Results of spectral observations and O/H estimates}
\label{sec:results}

\subsection{Void galaxies}
\label{ssec:results_void}

In total, we observed 28 void galaxies falling within the LV.
Also, we observed 7 more galaxies from the NVG  catalog.
They were included into the NVG sample thanks to their radial velocities adopted from the
HyperLEDA\footnote{http://leda.univ-lyon1.fr \citep{LEDA}} database.
However, on the results of our SALT spectroscopy, they appeared (much) more distant and not entering the NVG sample.
One more dwarf star-forming galaxy, close, but outside the LV, AnonJ0257-5432, was found serendipitously.
We briefly summarise its properties in Sec.~\ref{ssec:improved_velocities} and in Table~\ref{tab:wrong_summary}.

Table~\ref{tab:prop_summary} collects the O/H estimates and key photometric
parameters for all 28 confirmed void galaxies. The columns contain the following
quantities. Col.~1: sequential number, matching the entry in Table~1. 
Col.~2: galaxy designation from the NVG catalogue (predominantly from HyperLEDA).
Col.~3: J2000 coordinates. Col.~4: catalogued heliocentric velocity and its
quoted uncertainty, in \kms. Col.~5: adopted distance in Mpc, either a
TRGB-based measurement from {\it HST} imaging, or a kinematic estimate derived
using the peculiar-velocity field of \citet{Tully08} following the prescription
of PTM19. Col.~6: total apparent $B$-band magnitude. Col.~7: internal
$B$-band extinction A$_{\rm B,int}$, assigned from galaxy morphological type and
inclination, either directly from the {\it LVG} database\footnote{https://www.sao.ru/lv/lvgdb}
\citep{Karachentsev2013}, or in the similar way,
using their related formula. Col.~8: absolute magnitude $M_{\rm B}$,
corrected for both Galactic extinction \citep{Schlafly11} and A$_{\rm B,int}$.
Col.~9: 12+$\log$(O/H) with its 1-$\sigma$ uncertainty; where the direct-method
and mse-method estimates agree within their errors, we list their weighted mean,
and likewise when multiple \HII\ regions along the slit yield mutually consistent
values. Col.~10: brief notes for individual objects.


The 1D SALT spectra of the observed void dwarfs are presented in  the on-line materials
in Appendix~B, Figs.~B1-B3. 
The measurements of emission line fluxes as well as derived parameters:
the extinction  coefficient C(H$\beta$), the adopted equivalent width
of Balmer absorption in
the underlying stellar continuum EW(abs), and the equivalent width of
the H$\beta$ emission line EW(H$\beta$) are presented in the on-line materials
in Appendix~C, Tables~C1-C10. For some of the spectra, where the Balmer absorption was
clearly visible in the UV, we modelled the underlying continuum with
the ULySS package\footnote{http://ulyss.univ-lyon1.fr \citep{Koleva2009}}.
This model continuum fitted Balmer absorption, and thus
corrected  to a first approximation the flux
of H$\beta$ emission. For these objects, the EW(abs) derived in the next
step via iterations, as described above, with the procedure from \citet{ITL94},
relates, in fact, to the residual EW(abs), which is already mainly
accounted for by the ULySS fitting.
We do not give the absolute flux in the emission H$\beta$ since,
as explained in Section~\ref{sec:observing}, due to the nature of
SALT observations, the absolute flux calibration is highly uncertain.

At the bottom of these tables we also give the derived T$_{\rm e}$ in the
zones of emission of [O{\sc iii}] and [O{\sc ii}], the relative numbers of
ions O$^{+}$, O$^{++}$ and the total abundance of oxygen
relative to hydrogen, O/H.
As described in Section~\ref{sec:OH},
T$_{\rm e}$(O$^{++}$) is calculated with the direct method when the faint auroral
line [O{\sc iii}]$\lambda$4363 is detected. In the remaining cases it is estimated
with the modified semi-empirical method from \citet{XMP.BTA}, based on the semi-empirical
method of \citet{IT07}. As explained in that section, T$_{\rm e}$(O$^{+}$)
was calculated via the empirical relation (2), adopted from \citet{ITL94}.

Since the [S{\sc ii}]$\lambda\lambda$6717,6731 was outside the range of SALT spectra,
the estimate of electron density N$_{\rm e}$ in the observed \HII\ regions was
impossible. We adopted for further calculations of O/H in the direct and mse
methods N$_{\rm e}$ = 10~cm$^{-3}$ as a typical value for \HII\ regions in
the low-mass late-type galaxies.

\subsubsection{Comments on the most metal-poor galaxies}
\label{ssec:comments_XMP}

Two of the observed galaxies appeared in the very low-metallicity regime.
We briefly discuss them in this section.

{\bf PGC069415 = J223908.8-044537 = DDO215 = SIGRID74}.  This is also a HIPASS \HI\ object and a galaxy from
the 6dF survey. Its oxygen abundance 12+log(O/H) = 7.32$\pm$0.03~dex, derived by the strong-line method
of \citet{Izotov19DR14}, is the mean of the two close values. One of them is for the central region, with quite
low value of parameter O$_{\rm 32} \sim$0.2,  and the other - for an outer region on the South (see Fig.~A2), 
looking as the edge of the western spiral arm.  For its adopted M$_{\rm B} \sim$ --15.23~mag,
this 12+log(O/H) highly deviates downwards (by $\sim$0.6~dex) from the reference relation of \citet{Berg12}.

{\bf PGC732721 = J230243.7-290904}. The spectrum of the only \HII\ region in this rather faint LSB dwarf with the
adopted M$_{\rm B} \sim$ --11.9~mag, allowed us to estimate its parameter 12+log(O/H) at the level of 7.41$\pm$0.05~dex
via the strong-line method of \citet{Izotov19DR14} and via the modified semi-empirical method \citep{IT07, XMP.BTA}.
Its original radial velocity is measured with the rms error of 60~\kms. Our derived V$_{\rm hel}$ = 617$\pm$6~\kms\
appears lower than that by 162~\kms. Consistently, its original distance of 8.0~Mpc should be changed
to $\sim$5.8~Mpc. With the new distance, the galaxy falls into Void~\#21 from the paper PTM19.
Its M$_{\rm B}$, respectively, is reduced down to --11.2~mag. When comparing its position on 'O/H versus M$_{\rm B}$'
plot in Fig.~\ref{fig:ZvsMB_LV}, one finds that it nicely fits the lane of the reference relation from \citet{Berg12}.

\subsubsection{Comments on the other individual void galaxies}
\label{ssec:comments_void}

{\bf PGC044982 = J130214.4-171415}. The only \HII\ region, for which we managed to obtain spectrum, has very
low excitation (O$_{\mathrm 32} \sim$ 0.13). This is substantially smaller than the lowest value of this
parameter, to which the semi-empirical method of \citet{XMP.BTA} was calibrated (O$_{\mathrm 32} \sim$ 0.5).
Therefore, the use
of this method is based on too distant extrapolation. This makes the estimate of its O/H less reliable and should
bear an additional uncertainty.
The same relates to the other empirical method by \citet{PT05}, which uses an analogue of the excitation parameter.

\subsection{New velocities and distances for void galaxies}
\label{ssec:improved_velocities}

For majority of our measured radial velocities, their V$_{\rm hel}$ are consistent with the catalog
data accounting for typical errors and displacement of the studied \HII\ regions from the dynamical centres
of galaxies. The most catalogue data on the radial velocities of void galaxies relate to the dynamical centres
since use their global \HI\ profiles.
A small fraction of galaxies with the significant differences of V$_{\rm hel}$ can be divided into two groups.

One group of five galaxies shows radial velocities many times larger than in the catalogue
(see Section~\ref{ssec:results_mistaken}) that implies the mistaken original velocities derived mostly from
optical spectra with only absorption features.
They all are rather distant and are outside the scope of this work.

For two other galaxies, their new velocities differ substantially from the original values, but their differences
are consistent with rather large errors of the original velocities. These are PGC732721 from Table~\ref{tab:prop_summary}
and PGC712531 from Table~\ref{tab:wrong_summary}. The first one remains within a nearby void, while the second
falls outside the borders of the NVG voids. This now resides closer to a luminous border galaxy.  One more dwarf galaxy
found by chance, is a new nearby galaxy AnonJ0257-5432. It falls into Void \#2 and, thus, adds one more member to the list
of the NVG sample.  We briefly describe it later and in Table~\ref{tab:wrong_summary}.

{\bf AnonJ0257-5432 = J025703.9-543220}. This SF (star-forming) galaxy was discovered serendipitously. This is one of
the brightest
regions in the almost edge-on disc of ESO154-003, situated on its NE edge. On the 2D spectrum of ESO154-003, its
emission-line redshift is substantially higher than for the rest \HII-regions in the ESO154-003 body.
Its velocity is higher by $\sim$460~\kms, that implies its distance of $\sim$12.2~Mpc, if the same kinematic model
is applied as to the whole NVG sample. This likely excludes the co-spatial option for the two objects in the question.
With V$_{\rm hel}$ = 1040~\kms, AnonJ0257-5432 is situated within a few degrees from a couple of two NVG dwarf galaxies
with close radial velocities. Both of them reside in void No.~2 (see PTM19) in difference to ESO154-003, residing
in the closer void No.~10.

\subsection{Galaxies with mistaken velocities}
\label{ssec:results_mistaken}

Six objects, observed in this work, reveal radial velocities which differ substantially
from those adopted in the HyperLEDA. In addition, one galaxy is likely misidentified with an HIPASS
source whose radial velocity places it within a nearby void.
A newly found nearby void dwarf AnonJ0257-5432, mentioned earlier, is also conditionally included in this group.

We show 1D spectra of all these objects in  the on-line materials
in Appendix~B, Fig.~B3  
and present the related data in Table~\ref{tab:wrong_summary}. The Table   
includes the following information. Column 2 - the name of the object adopted from HyperLEDA.
Column 3 - its J2000 coordinates.
Column 4 - the original heliocentric velocity from HyperLEDA used to assign the object
to the NVG sample. Column 5 - the heliocentric velocity on the results of the SALT
spectroscopy.
Column 6 - distance in Mpc as derived from the original radial velocity.
Column 7 - $B$-band magnitude adopted from HyperLEDA. Column 8 - estimated absolute $B$-band magnitude
based on parameters in Columns 5 (transformed to distance with adopted Hubble constant of 73~\kms~Mpc$^{-1}$)
and 7. Column 9 - parameter 12+log(O/H) in \HII\ regions of the three galaxies, where
the strong lines of oxygen and hydrogen were registered. Column 10 - brief notes.

Here we give the brief comments for galaxies which were originally selected in the NVG catalogue (PTM19), according to
their HyperLEDA radial velocities, but, according to our SALT spectra, appeared much more distant. They, hence, do not
enter the Local Volume void galaxy sample. Their 1d spectra are presented in Fig.~B3   
of Appendix~B. 

{\bf PGC771694 = J000103.0-260521}. Its SALT-measured V$_{\rm hel}$ $\sim$40,860~\kms\ corresponds to the distance
D$\sim$550~Mpc and respective M$_{\rm B}$ of --20.0~mag.

{\bf PGC712531 = J033903.0-304921}. This galaxy has a very large error in the original value of radial velocity:
  $\delta$V$_{\rm hel}$ = 123~\kms. The SALT radial velocity appears $\sim$216~\kms\ higher. Thus, its distance,
  estimated with the same methodics, as for the whole NVG sample in PTM19, gives D$\sim$13.9~Mpc. Accordingly, this galaxy is
  removed from the LV void galaxy sample. With the new radial velocity this galaxy does not fall to any of voids from PTM19,
  and hence, should be removed from the NVG sample.

{\bf PGC3078543 = WKK7185 = J163606.9-573246}. This galaxy was suggested by \citet{WKK2001} (WKK) as a counterpart for \HI\
    source HIPASSJ1636-57 with coordinates of J163600.58-573505 and the r.m.s. error of $\sim$100~arcsec. On the SALT
    slit spectrum
    across the galaxy body  we do not detect any spectral feature with the HIPASS \HI\ velocity V$_{\rm hel}$ = 818~\kms\
    \citep{HIPASS.I}.
    The overall spectrum looks like a combinations of two or more spectral components. We conclude that this galaxy is likely
    not related to the HIPASS source.

{\bf PGC064718 =  J202733.8-550525 = ESO186-045}. It's very old velocity measurement by \citet{Bergwall1978}, which is
   classified
   in HyperLEDA as uncertain. Our SALT absorption-line spectrum of this lenticular galaxy clearly indicates
   V$_{\rm hel} \sim$10,800~\kms.
   This results in M$_{\rm B}$ of about --20~mag. Moreover, for the long slit position along the major axis, one notices
   the clear rotation on stellar absorptions (H,K of Ca{\sc ii} and H$\beta$), with the maximal V$_{\rm rot} \sim$200~\kms.
   This large V$_{\rm rot}$ is fully consistent with its high luminosity.

{\bf PGC677866 =  J215749.0-331932}. The radial velocity for this galaxy, according to which it was included into NVG
   sample and was probed as a candidate to the LV member, comes from the 2dFRGS \citep{2dF_2003}. Their V(hel), based
   on absorption
   lines, was published as 989 \p 89~\kms. According to our SALT  emission-line spectrum, its radial velocity is much
   higher, about 8000~\kms. This object does not belong to the NVG sample.

{\bf PGC3221776 =  J221532.3-280342}. Our SALT spectrum is rather noisy so that the absorption features are poorly seen.
   The redshift was determined via two emission lines [O{\sc ii}]$\lambda$3727 and [O{\sc iii}]$\lambda$5007.

{\bf PGC749455 =  J231758.1-274807}. In our rather noisy SALT spectrum of this galaxy one can clearly detect emissions
   [O{\sc ii}]$\lambda$3727 and [O{\sc iii}]$\lambda$5007.

\section[]{Discussion}
\label{sec:discussion}

\subsection{Intermediate results on metallicities of the LV void galaxies}
\label{sec:LV_stat}

\begin{figure*}
\includegraphics[width=12.0cm,angle=-90,clip=]{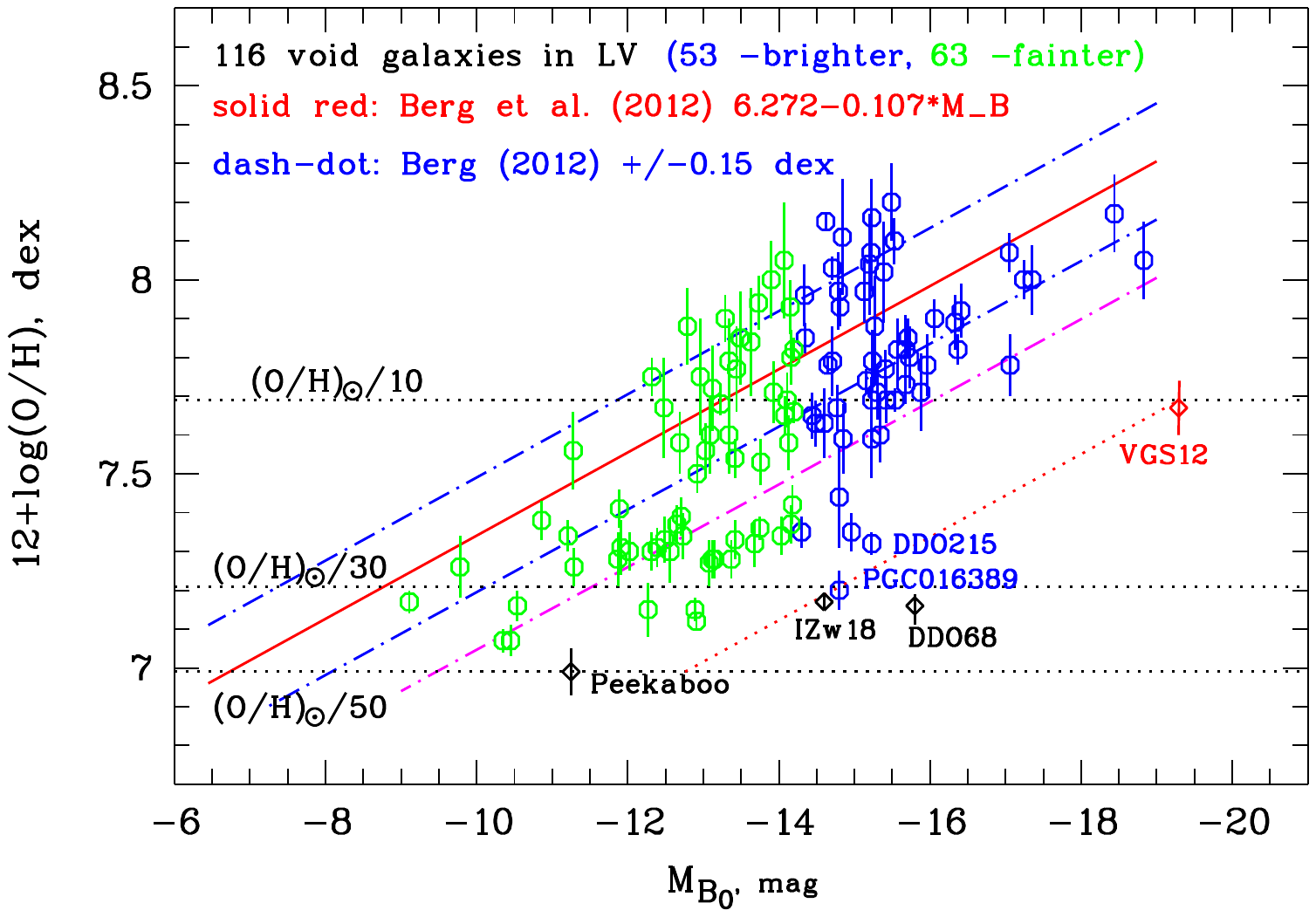}
\caption{
Distribution in the diagram '12+log(O/H) vs M$_{\rm B}$' of the 116 void
galaxies within the LV with known/published O/H.
The data  include results from this paper (27 objects) and from our published papers
\citet{PaperVII, XMP.SALT, XMP.BTA, SALT2} (65 objects) and 24 objects from the literature
\citep{ITL94,ITL97,IT07,ITG12,vZee97,vZee06a,vZee06b,VV2,Kniazev05,Berg12,Skillman13,Aver2022}.
{\it Blue} and {\it green} octagons mark the conditional 'brighter' and 'fainter' parts of void galaxy sample.
Position of the strong outlier, the distant void galaxy VGS12 from \citet{Egorova2025} is shown by {\it red} diamond.
Two similarly strong outliers within the LV, DDO215 and PGC016389 are marked by their names. Positions of the Peekaboo dwarf
\citep{Kniazev2025}, IZw18 and DDO68 are shown by {\it black} diamonds. Horizontal dotted lines show levels
of 12+log(O/H), corresponding to Z(gas) = 1/10, 1/30 and 1/50 of Z\sunn. We adopt hereafter the solar value
of 12+log(O/H)=8.69~dex after \citet{Asplund09}.  See text for details.
}
\label{fig:ZvsMB_LV}
\end{figure*}

The current number of the LV void galaxies with published values of gas metallicity, including the new data for 28
objects from this work, reaches 116 objects. They come from several of our earlier publications
\citep{PaperVII, XMP.SALT, XMP.BTA, SALT2} and from
the literature cited in the legend of Fig.~\ref{fig:ZvsMB_LV}.
The last large portion of such a data will come from spectroscopy with BTA (paper in preparation).
It will include new O/H determinations for about 50 galaxies
from the LV void sample. We expect to have soon in total about 170 LV void galaxies with the known
gas metallicities. This will give us new opportunities to address both,  trends and interrelations
between gas metallicity and other galaxy parameters, and their diversity as indicators for various evolutionary
paths and the local environment types.

Despite the current number of galaxies with known gas O/H comprises about a half of the whole LV void sample
(their updated number is 235 objects), it is useful to get a preliminary impression of the available data.

The plot with the intermediate results for the LV void sample is presented
in Fig.~\ref{fig:ZvsMB_LV}. For image description, see the figure legend and surrounding text.
Here the red solid line represents the relation between luminosity and gas metallicity
for the LV reference sample of late-type galaxies from \citet{Berg12}. Two parallel blue dash-dotted lines mark
a $\pm$1~$\sigma$ rms (0.15~dex) in log(O/H) for their linear regression. The similar magenta line runs
below the 'nominal' relation at --2~$\sigma$ (that is --0.30~dex). The galaxies below
this line should be treated as strong outliers. In the context of discussion in Sect.~\ref{ssec:outliers}, we also
draw the dotted line parallel to the nominal line which runs at --0.7~dex.

Coming back to the distribution of void galaxies in Fig.~\ref{fig:ZvsMB_LV}, one can notice their elevated abundance
in the middle of the luminosity range, between M$_{\rm B}$  of --13 and --16~mag. This can reflect the raising luminosity
function at low luminosities and the loss of the faintest objects due to the effects of observational selection.
Within this luminosity range, one can notice very large scatter in log(O/H). While the reduced metallicity of
void galaxies was noticed already in the earlier works, the finding of 'metal-rich' void objects suggests checking more
complicated scenarios.

One of the options for finding this void 'metal-rich'  group is an admixture of galaxies in the outer regions of voids,
closer to their borders. They were included in the original NVG sample (PTM19). Part of them can appear interlopers and
in fact represent the galaxy population of the denser environments, the so-called 'outer' void galaxies. We already
considered this factor in paper by \citet{SALT2}. To check this option, we exclude all 'outer' subsample objects, leaving
95 inner void galaxies.
Despite several 'metal-rich' outer void galaxies have gone, the total range of the scatter remains the same.

This suggests that there are additional factors within voids that can change their
evolutionary scenarios. We will address the various possibilities in the paper with the whole dataset. One of the options
is the local environment of void galaxies which can act as additional factors on the background of the average reduced
matter density. In particular, if a void galaxy enters a pair with another galaxy, the evolution of both
members can go faster due to the induced star formation and the related ISM metal enrichment.

\subsection[]{Strong metallicity outliers}
\label{ssec:outliers}

A consistent result emerging from our programme
\citep[e.g.][]{PaperVII, XMP.SALT, XMP.BTA, SALT2, Eridanus}
is that late-type void galaxies tend to show depressed gas metallicities at fixed luminosity
relative to counterparts in denser environments, as represented by the LV reference sample
of \citet{Berg12}. This metallicity deficit is widely regarded as a consequence of
the slower evolutionary pace of galaxies embedded in the low-density void environment.
Quantitatively, the typical offset is $\sim$0.15--0.18~dex in 12+log(O/H), corresponding
to $\sim$40\% in linear metallicity $Z$, i.e.\ a factor of $\sim$1.4--1.5 in $Z$.
This is somewhat larger than, yet broadly consistent with, the mean metallicity deficiency
of void galaxies predicted by the numerical simulations of \citet{Curtis2024}.
In addition, the scatter in 12+log(O/H) at fixed luminosity is noticeably larger for
void galaxies than for the reference sample.

One of the interesting issues of this phenomenon is the existence of a subgroup of void galaxies with the largest reduced
metallicities, reaching a factor of several. The reduction by a factor of $\sim$1.5 can be probably treated
in terms of a relatively small difference in the secular evolution and somewhat reduced time-averaged star formation rate,
characteristic of void galaxies. On the other hand, the metallicity difference by a factor of e.g., 4--5, pushes one
to consider more 'severe' factors, such as the substantial infall of the 'unprocessed' intergalactic matter.

In papers by \citet[][and references therein]{Guseva2017, Izotov19DR14} several such strong outliers
were found. The majority of them are blue compact dwarfs or similar objects in the XMP regime.
Only a few of them are situated at close enough distances that allow one to study them in detail. They include,
in particular, the prototype XMP dwarf IZw18 at D$\sim$18~Mpc \citep{Searle72, Aloisi2007} and
DDO68 at D$\sim$12.7~Mpc \citep{DDO68,IT07, Tikhonov2014, Sacchi2016, DDO68-HST}. Several XMP dwarfs, which are
strong metallicity outliers, are found within the Local Volume and, thus, are the suitable targets for more detailed
observational studies of this phenomenon.
They include the record-low-Z dwarf Peekaboo (HIPASSJ1131--31) at D$\sim$6.8~Mpc \citep{Peekaboo,Kniazev2025}, PGC00083
(J0001+3222) at D$\sim$9.1 Mpc \citep{XMP.BTA} and SDSSJ0926+3343 at D$\sim$10.8 Mpc \citep{J0926}.

The important role of the unprocessed gas accretion in the phenomenon of very low metallicity dwarfs was already
discussed by \citet[][and references therein]{Sanchez14, Ceverino16}. However, their work relates mainly to dwarfs with
active star formation and the reduced metallicity of the peripheral young star-forming regions, as earlier noticed
by \citet{Papaderos2008}. They treat the phenomenon of the reduced gas metallicity as an accretion-induced
SF episode, in which the gas mass of a new star-forming region is a mixture of the own gas with that of a blob of
fresh 'pristine' accreting intergalactic gas.
In a more typical environments, this type of the reduced metallicity manifests as a local galaxy phenomenon and
in general is expected to be short-lived since the local abundance anomaly can dissolve within one galaxy revolution
\citep{Ceverino16}.

In voids, due to the specific environment conditions, such accretion flows can be long-lived sources of 'pristine' gas
\citep{Aragon13}, providing a realistic mechanism of supporting a fraction of small void galaxies in the XMP regime.
For more massive void
galaxies, the same mechanism can lead to the substantial dilution of the slowly produced metals, resulting in a range
of observed reduced metallicities with respect of  observed in the more typical environments. 

Meanwhile, besides the XMP dIrs, such strong outliers are found in the nearby voids also among more luminous and
morphologically more typical of late-type spirals. They can be analogs of a distant (D$\sim$76~Mpc) void galaxy VGS~12
with M$_{\rm B} =$ --19.3~mag. It was recently studied in detail by \citet{Egorova2025}. This galaxy, with parameter
12+log(O/H) = 7.67~dex, is one of the
strongest outliers from the reference relation for the LV late-type galaxies from \citet{Berg12}. We mark its
position in the plot of "log(O/H) versus M$_{\rm B}$" in Figure~\ref{fig:ZvsMB_LV}. Its 12+log(O/H) is $\sim$0.7~dex
(or factor of 5) lower than for
the LV reference sample galaxies with the same luminosity. As \citet{Egorova2025} argue, such a strong deficiency of
metals can be caused by the accretion of the substantial mass of the unprocessed intergalactic gas. Besides this
strong metal deficiency, VGS~12 displays the inflowing morphology of \HI\ gas and the polar ring optical structure.

In this work, we found an object with the similarly strong O/H deficiency. This is a late-type spiral DDO215 (PGC069415) with
M$_{\rm B} \sim$ --15.2~mag, situated at the distance of D$\sim$10~Mpc. It was already mentioned in
Sect.~\ref{ssec:comments_XMP} as a new XMP galaxy. As one can see in Fig.~\ref{fig:ZvsMB_LV}, DDO215 falls just above the
dotted red line, which runs parallel to the the main relation for the reference sample of \citet{Berg12}, with the shift
of --0.7~dex in 12+log(O/H), similar to that of VGS~12. As an additional example of such non-BCD (blue compact galaxy)
void galaxies, we add in Fig.~\ref{fig:ZvsMB_LV} one more similar and even more metal-poor Sd galaxy PGC016389
(HIPASSJ0457--42, ESO252-001) at the distance of D$\sim$7~Mpc, recently presented in \citet{SALT2}. Both of them are
the nice candidates for studying in detail the potential manifestations of the cold gas accretion, in particular,
via the deep and high resolution \HI\ mapping.

The results of \HI\ mapping of several XMP dwarfs in the nearby voids,
presented recently by \citet{Kurapati2024}, suggest that manifestation of the cold gas accretion (or/and of minor mergers)
in gas-rich void dwarfs can be rather common.

Several less extreme outliers, with 12+log(O/H) reduced by 0.5-0.6~dex (or factor of 3-4) in the nearby voids were
found in our previous publications. We postpone a more detailed analysis of their group properties to the forthcoming paper.

\section[]{Summary and Conclusions}
\label{sec:conclusions}

Summarising the results and the related discussion, we draw the
following conclusions:

\begin{enumerate}
\item
The new results are presented for the on-going project of the studying
a subsample of 235 NVG galaxies residing in the Local Volume. Of 35 observed objects only 28
appear to reside in voids within the LV. Of the remaining objects, six have mistaken radial velocities
and do not reside in the nearby voids. One more galaxy does not show in the spectrum detectable spectral lines,
and is likely the wrong identification of an HIPASS source.
\item
The strong lines of oxygen are detected and its abundance is estimated in all 28 LV void galaxies, with
the total range of 12+log(O/H) of $\sim$7.3 to $\sim$8.2~dex. In spectra of 15 of them, the faint auroral
line [O{\sc iii}]$\lambda$4363 is detected and the electron temperature T$_{\rm e}$ and the Oxygen abundance,
12+log(O/H), are derived with the direct method. For the remaining 13 objects with the undetected line
[O{\sc iii}]$\lambda$4363, we use two other well-calibrated and checked methods. The empirical strong-line
method of \citet{Izotov19DR14} is used for two galaxies in the lowest metallicity regime.
The semi-empirical method of \citet{IT07}, modified in \citet{XMP.BTA} to account for large variations of
the excitation parameter O$_{\mathrm 32}$, is used for the remaining 11 galaxies. The objects studied in
this work, represent mainly the upper part of void galaxy luminosity function, with the range of
M$_{\rm B}$ of [--14.7, --17.3]~mag and the median of \mbox{--15.4~mag}.
\item
Combining these new results on the gas metallicity with all available data from
several our previous papers and from the literature, we discuss
the relation '12+log(O/H) versus M$_{\rm B}$' on a sample of 116 LV void galaxies.
The main trend of the decreasing O/H with decreasing galaxy luminosity, illustrated
in the plot by the relation for the reference LV sample from \citet{Berg12}, is also
seen for the void galaxies within the LV. However, the two features make a clear difference.
The first one is a substantially reduced O/H relative to the 'reference relation' for
about a half of the void objects. The second feature is the substantially elevated scatter
in gas O/H for a fixed M$_{\rm B}$ in comparison to that of the reference sample.
\item
In the previous papers we noticed the finding in the nearby voids of a small group of XMP dIrs with
M$_{\rm B}$ in the range [--12, --13.5]~mag, which appear the strong metallicity outliers, with the reduced log(O/H) by
a factor of 0.5~dex and more. In this work, we present two strong outliers among more massive late-type spirals,
DDO215 and ESO252-001. With their log(O/H), reduced by a factor of 0.6-0.7~dex (or a factor of four-five in O/H), they
resemble the
unusual distant void 'massive' galaxy VGS~12, for which \citet{Egorova2025} provide the combined evidence of the
cold gas accretion.
The two above new nearby-void strong metallicity-outliers seem to be the good candidates for the detailed multiwavelength
study in search for the cold accretion manifestations.
\end{enumerate}

\section*{Acknowledgements}
This work is based on observations obtained with the Southern African Large
Telescope (SALT), program \mbox{2023-1-MLT-006}  (PI: Kniazev).
The reported study was conducted as a part of the SAO RAS government contract by the Ministry
of Science and Higher Education.
AYK acknowledges support from the National Research Foundation (NRF) of
South  Africa.
The authors thank E.Egorova for help with analysis of several spectra.
The authors thank the anonymous referee for constructive comments resulted
in the paper improvement.
The use of the HyperLEDA and the Local Volume Galaxies databases
is greatly acknowledged.
This research has made use of the NASA/IPAC Extragalactic Database (NED)
which is operated by the Jet Propulsion Laboratory, California Institute
of Technology, under contract with the National Aeronautics and Space
Administration.
We also acknowledge the use of the SDSS and Legacy surveys databases.
Funding for the Sloan Digital Sky Survey (SDSS) has been provided by the
Alfred P. Sloan Foundation, the Participating Institutions, the National
Aeronautics and Space Administration, the National Science Foundation,
the U.S. Department of Energy, the Japanese Monbukagakusho, and the Max
Planck Society. The SDSS Web site is http://www.sdss.org/.
The SDSS is managed by the Astrophysical Research Consortium (ARC) for the
Participating Institutions.
The DESI Legacy Imaging Surveys consist of three individual and complementary projects:
the Dark Energy Camera Legacy Survey (DECaLS), the Beijing-Arizona Sky Survey (BASS), and
the Mayall z-band Legacy Survey (MzLS). DECaLS, BASS and MzLS together include data obtained,
respectively, at the Blanco telescope, Cerro Tololo Inter-American Observatory, NSF's NOIRLab;
the Bok telescope, Steward Observatory, University of Arizona; and the Mayall telescope, Kitt
Peak National Observatory, NOIRLab.
NOIRLab is operated by the Association of Universities for Research in Astronomy (AURA) under
a cooperative agreement with the National Science Foundation. Pipeline processing and analyses
of the data were supported by NOIRLab and the Lawrence Berkeley National Laboratory (LBNL).
Legacy Surveys also uses data products from the Near-Earth Object Wide-field Infrared Survey
Explorer (NEOWISE), a project of the Jet Propulsion Laboratory/California Institute of Technology,
funded by the National Aeronautics and Space Administration. Legacy Surveys was supported by:
the Director, Office of Science, Office of High Energy Physics of the U.S. Department of Energy;
the National Energy Research Scientific Computing Center, a DOE Office of Science User Facility;
the U.S. National Science Foundation, Division of Astronomical Sciences; the National Astronomical
Observatories of China, the Chinese Academy of Sciences and the Chinese National Natural Science
Foundation. LBNL is managed by the Regents of the University of California under contract to the
U.S. Department of Energy.

\section*{Data Availability}
The data underlying this article are available in Appendices~A, B and C, which are
available only in the  on-line materials  of the paper.

\newpage

\appendix




\section{Finding charts with slit positions}
\label{sec:f.charts}

In this Appendix we provide the finding charts of all observed objects
and show the slit position used. To better see the low surface brightness
morphology, we present the charts with the inverse colours.
The finding charts are prepared from the deepest available images in
the Legacy surveys  public database (Dey et al. 2019). 
In Figures~A1 -- A2, we show finding charts for 28 void galaxies from
Table~3. In Figure~A3 we show similar charts for
8 objects with wrong velocities from Table~4.

\begin{figure*}
\includegraphics[width=4.2cm,angle=-0,clip=]{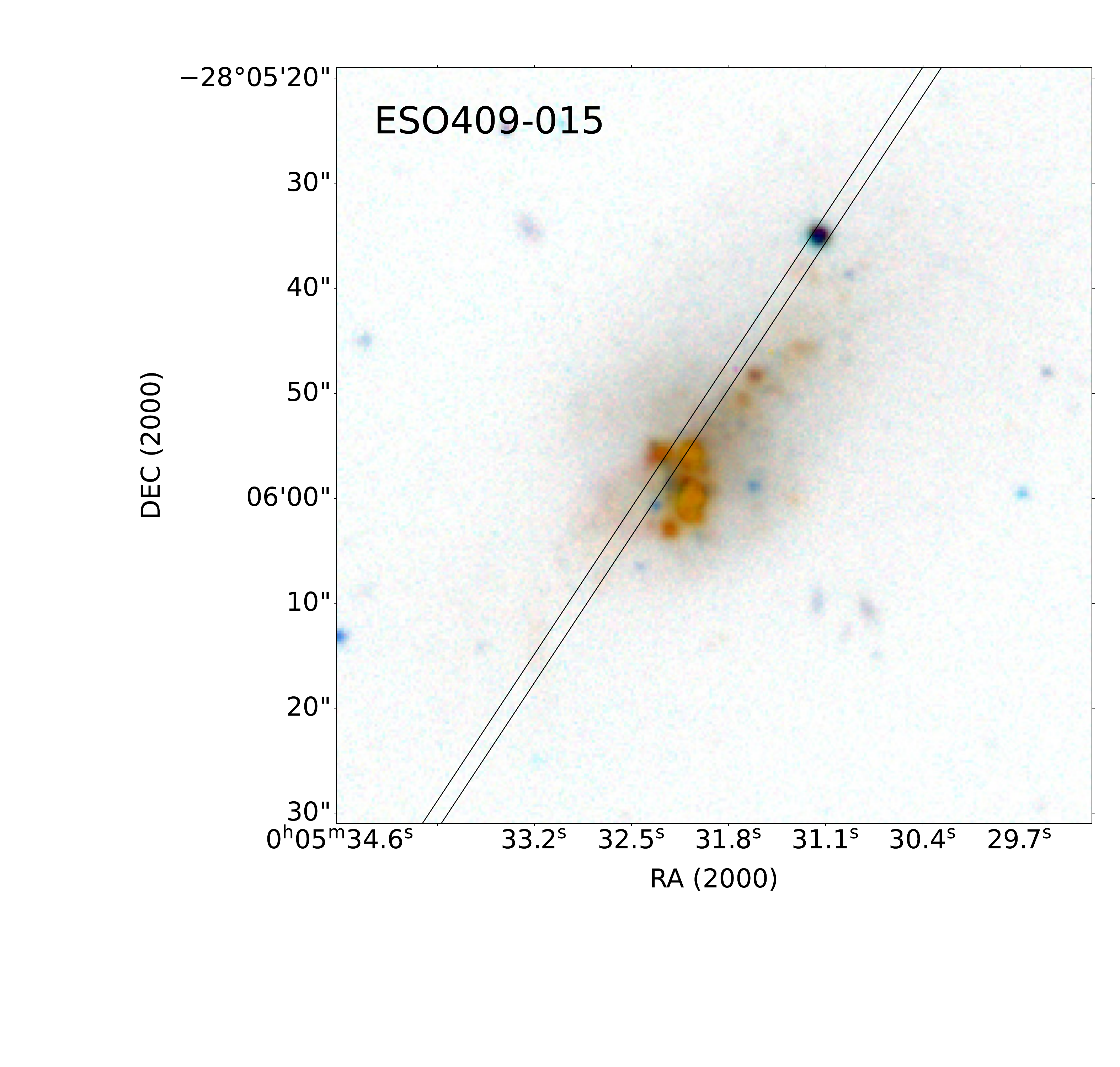}
\includegraphics[width=4.1cm,angle=-0,clip=]{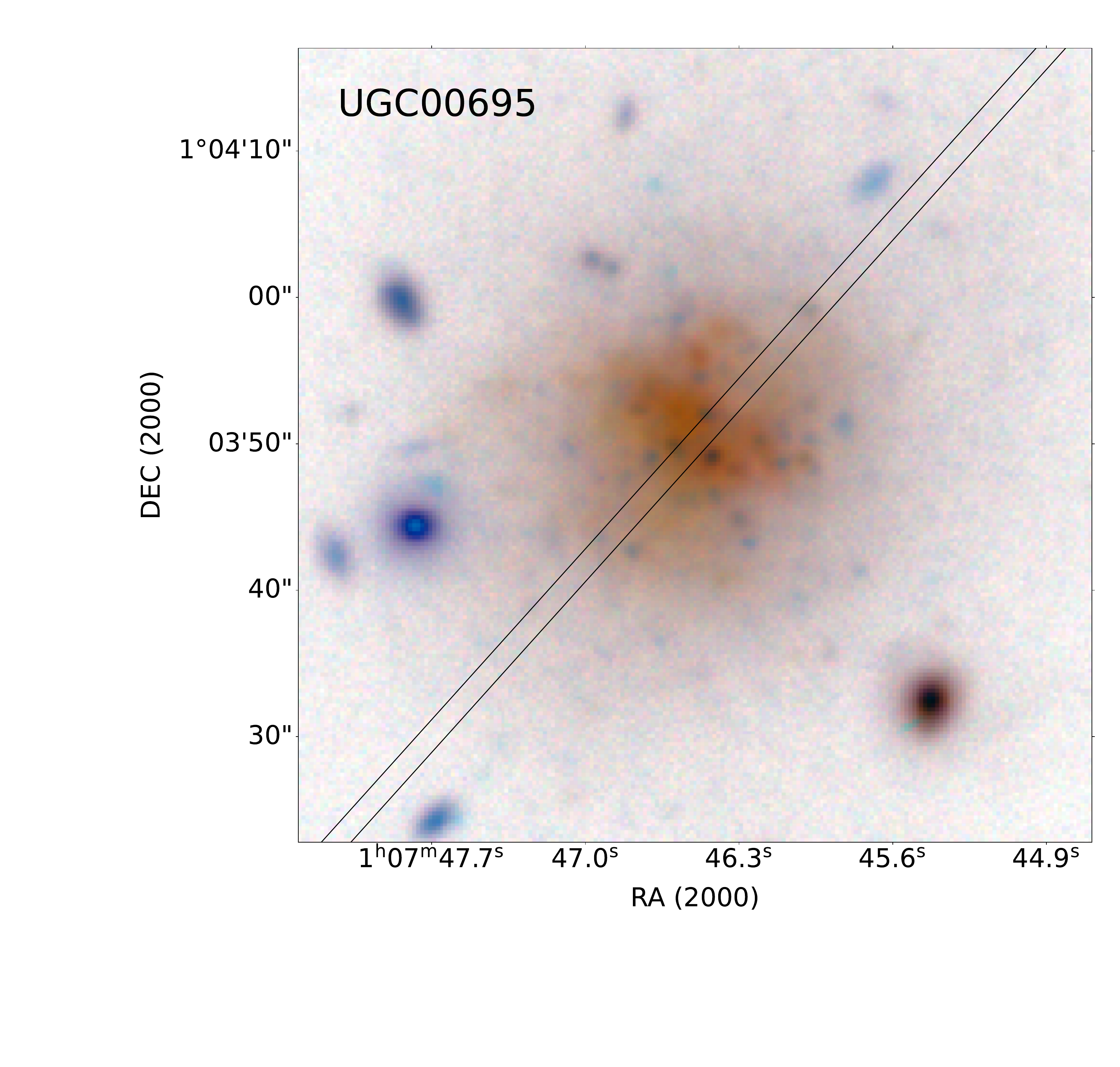}
\includegraphics[width=4.2cm,angle=-0,clip=]{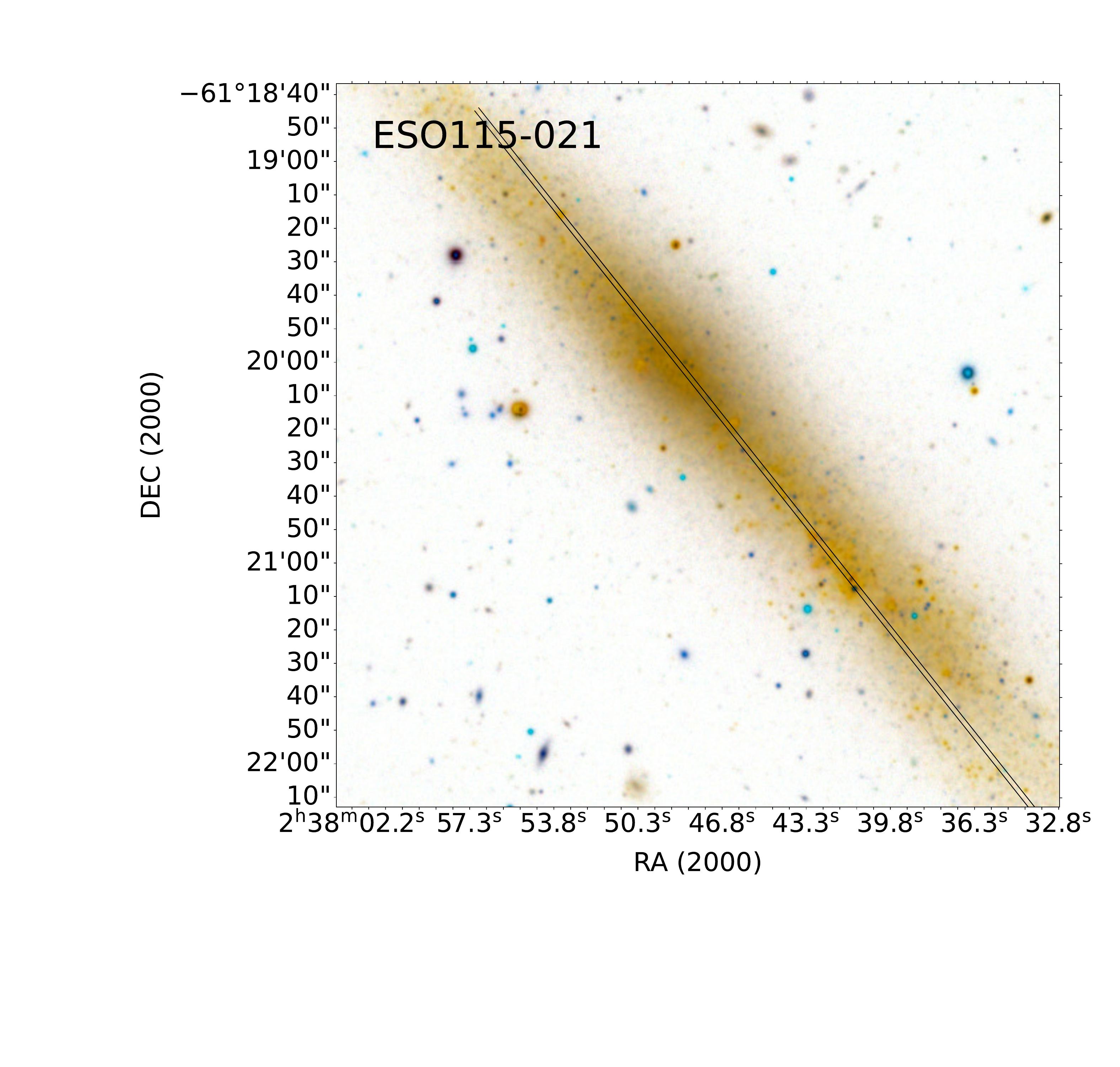}
\includegraphics[width=4.2cm,angle=-0,clip=]{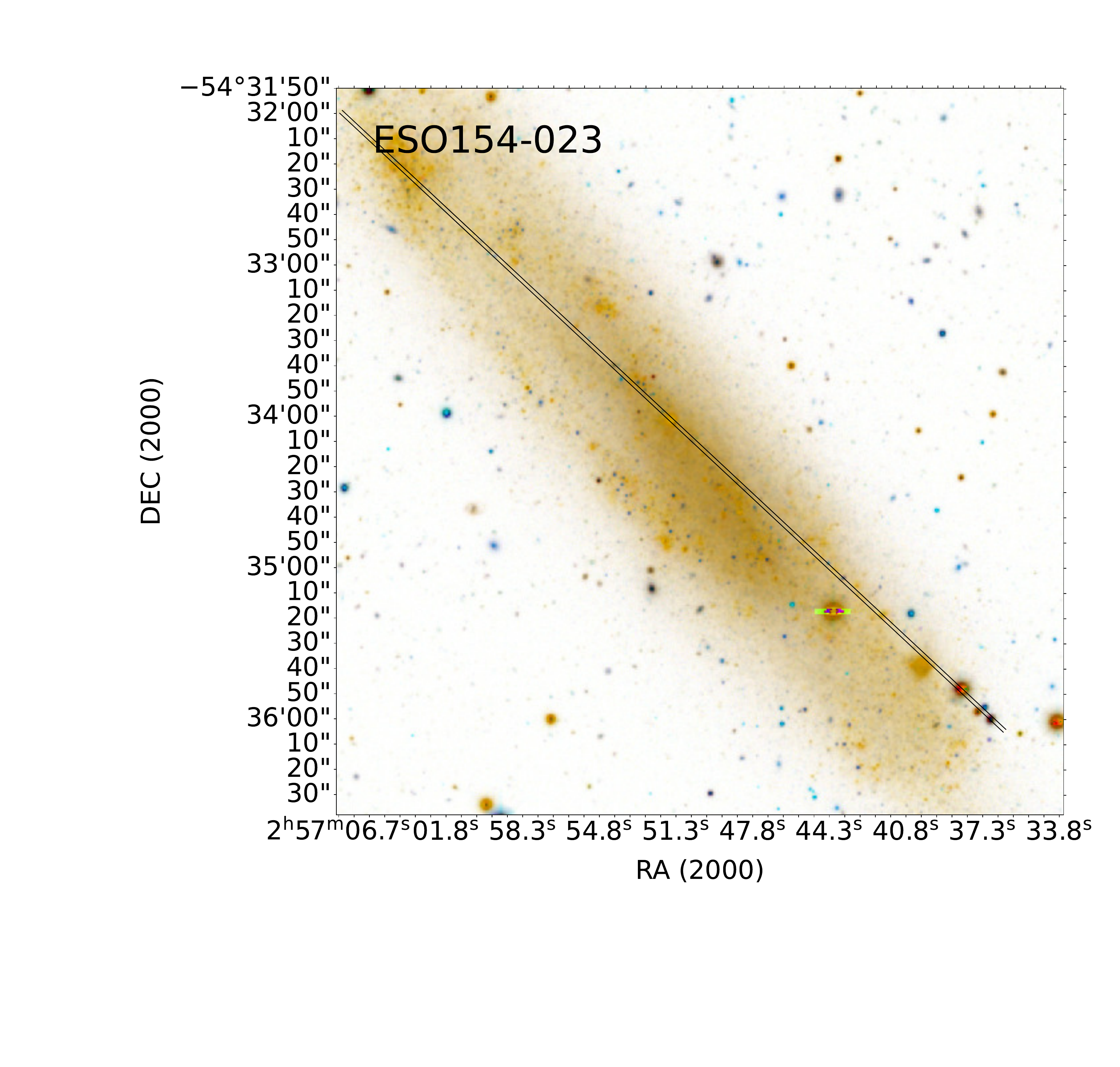}
\includegraphics[width=4.2cm,angle=-0,clip=]{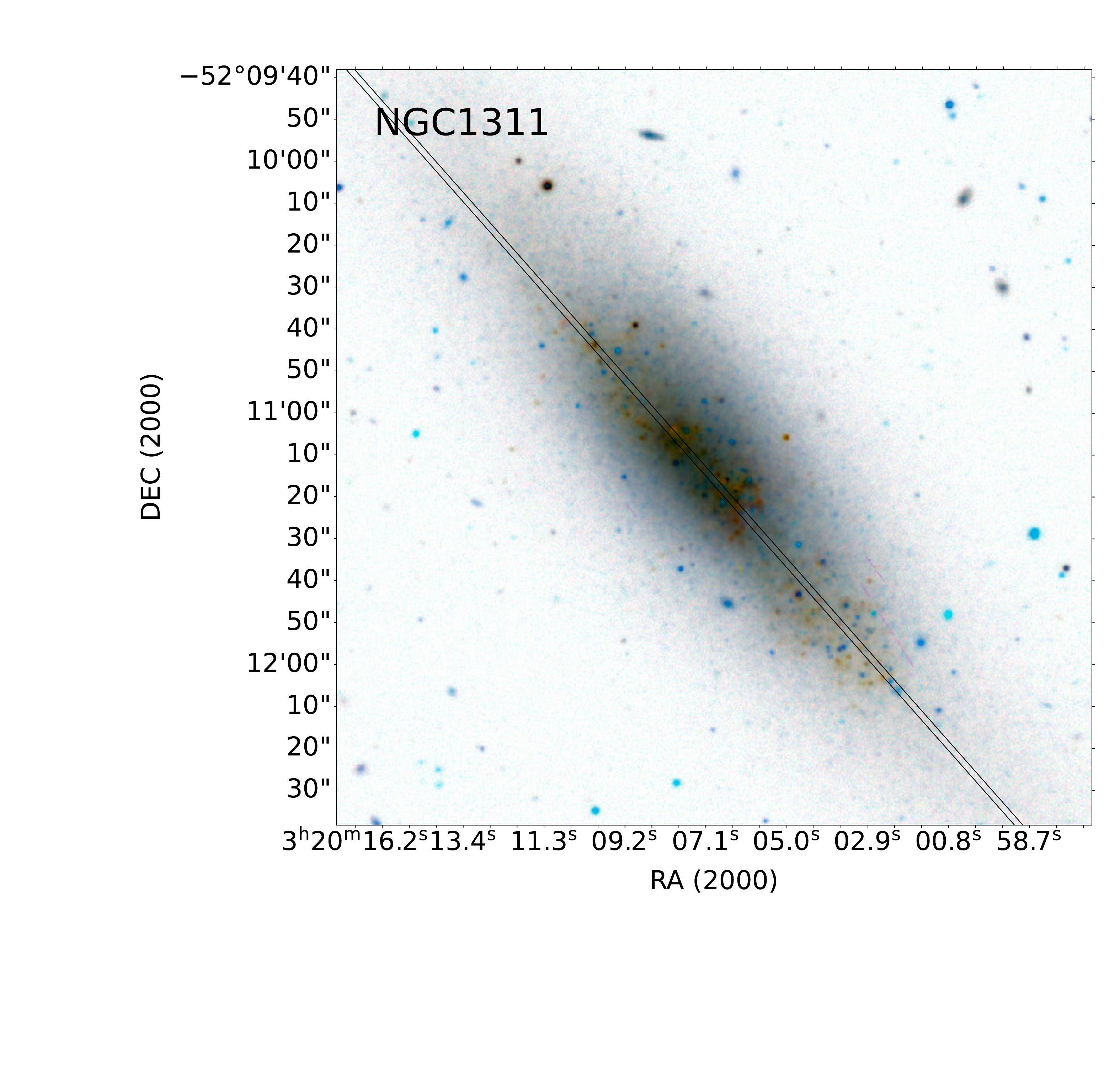}
\includegraphics[width=4.2cm,angle=-0,clip=]{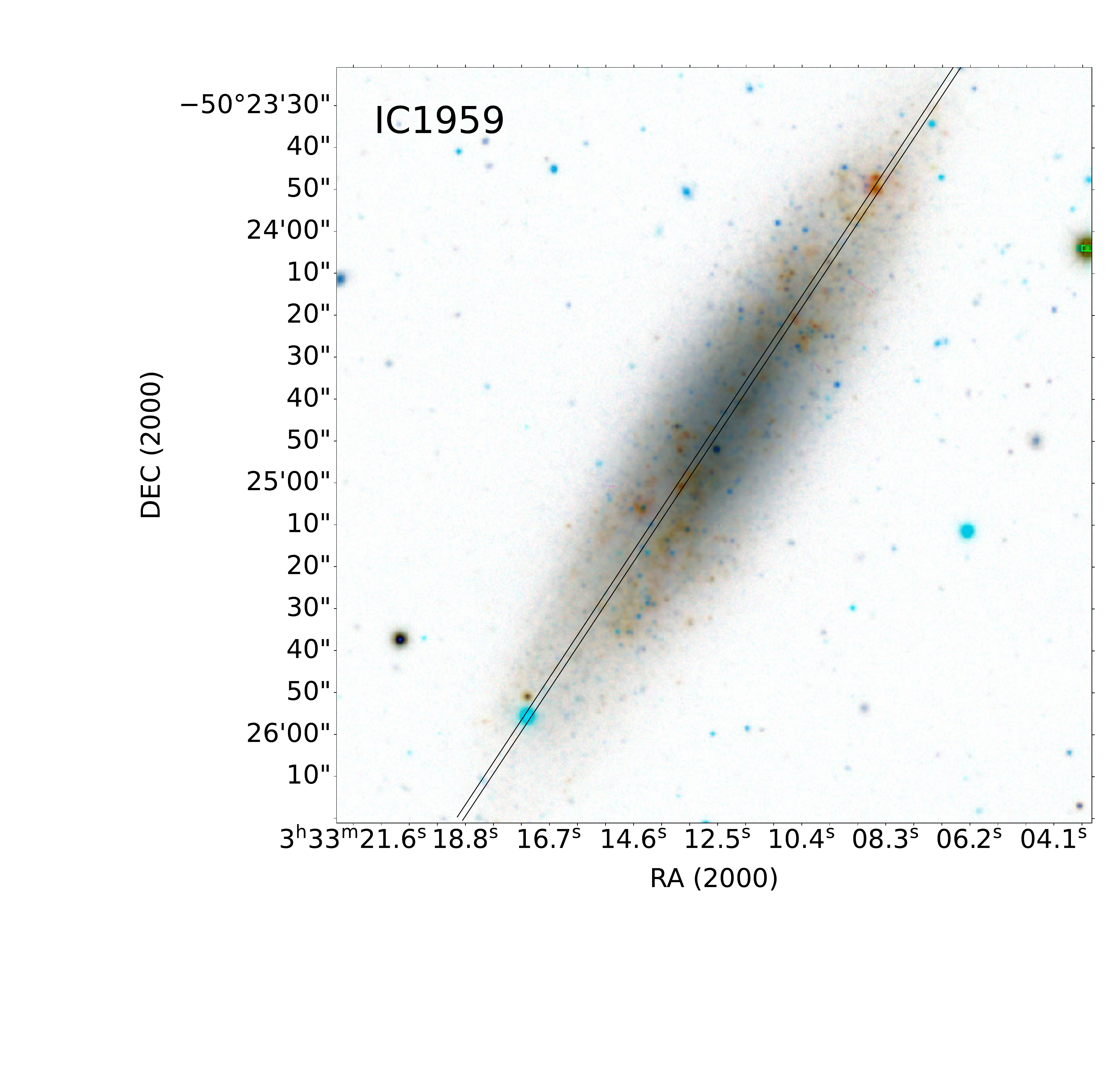}
\includegraphics[width=4.2cm,angle=-0,clip=]{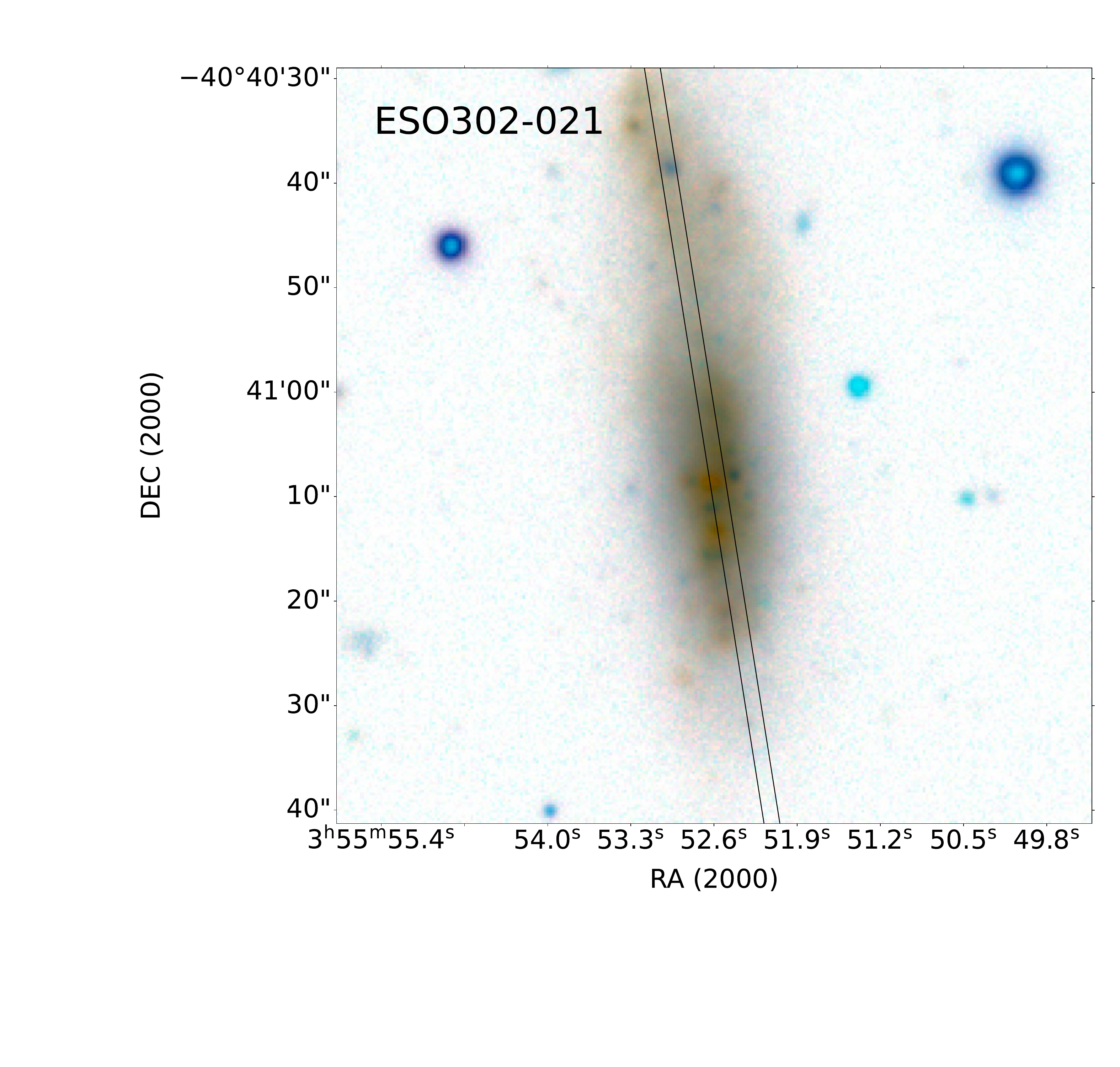}
\includegraphics[width=4.2cm,angle=-0,clip=]{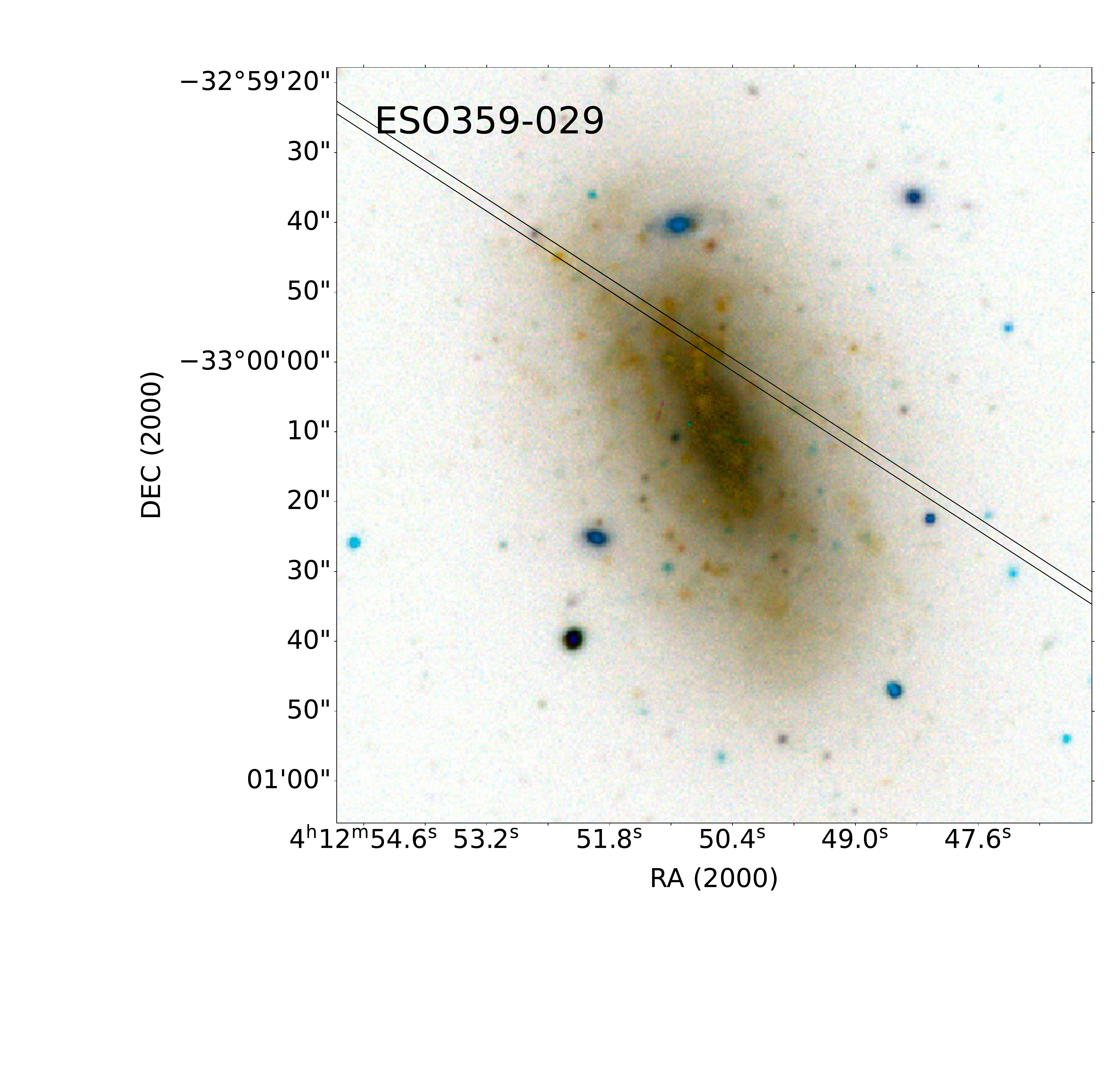}
\includegraphics[width=4.2cm,angle=-0,clip=]{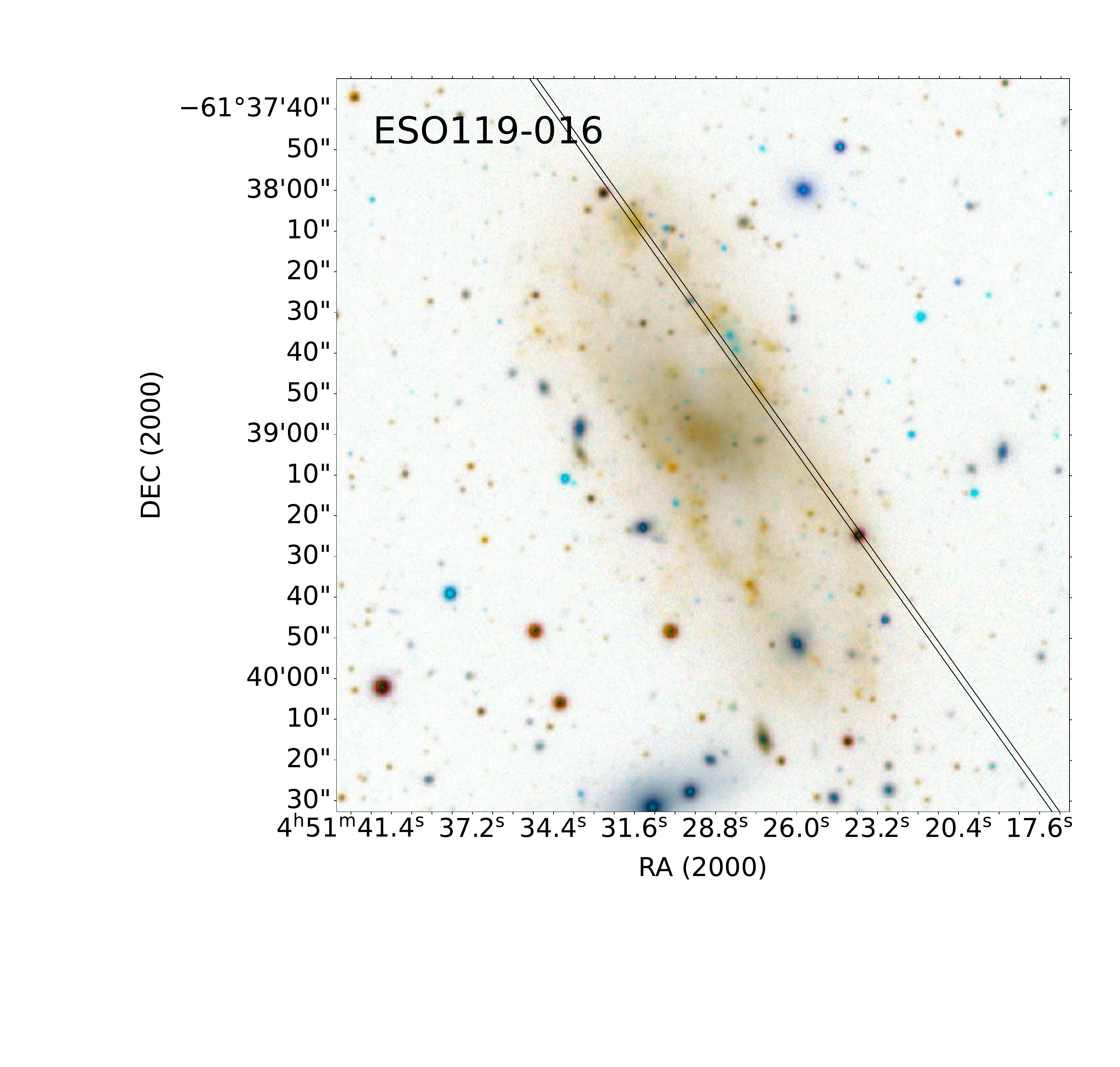}
\includegraphics[width=4.2cm,angle=-0,clip=]{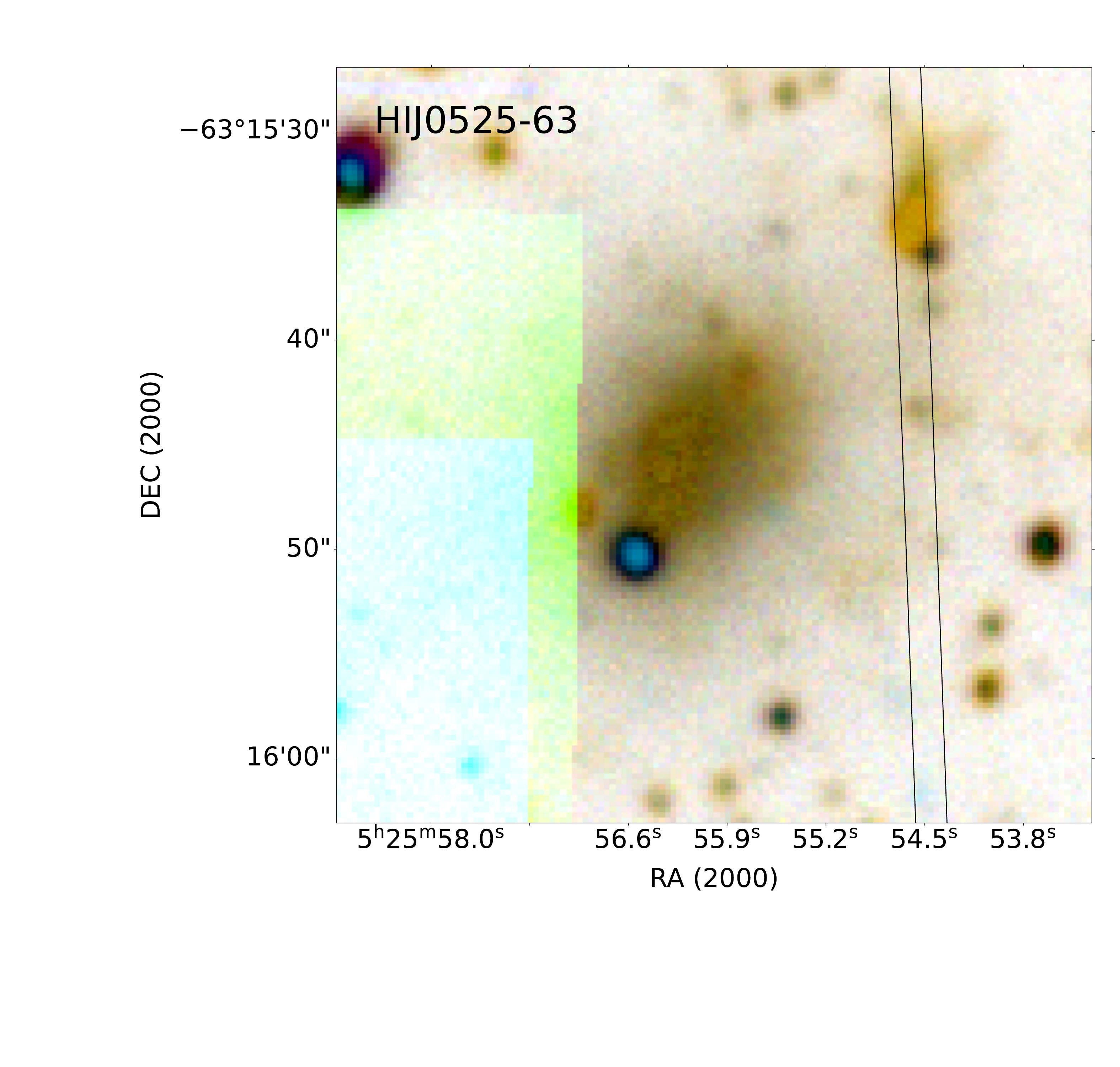}
\includegraphics[width=4.2cm,angle=-0,clip=]{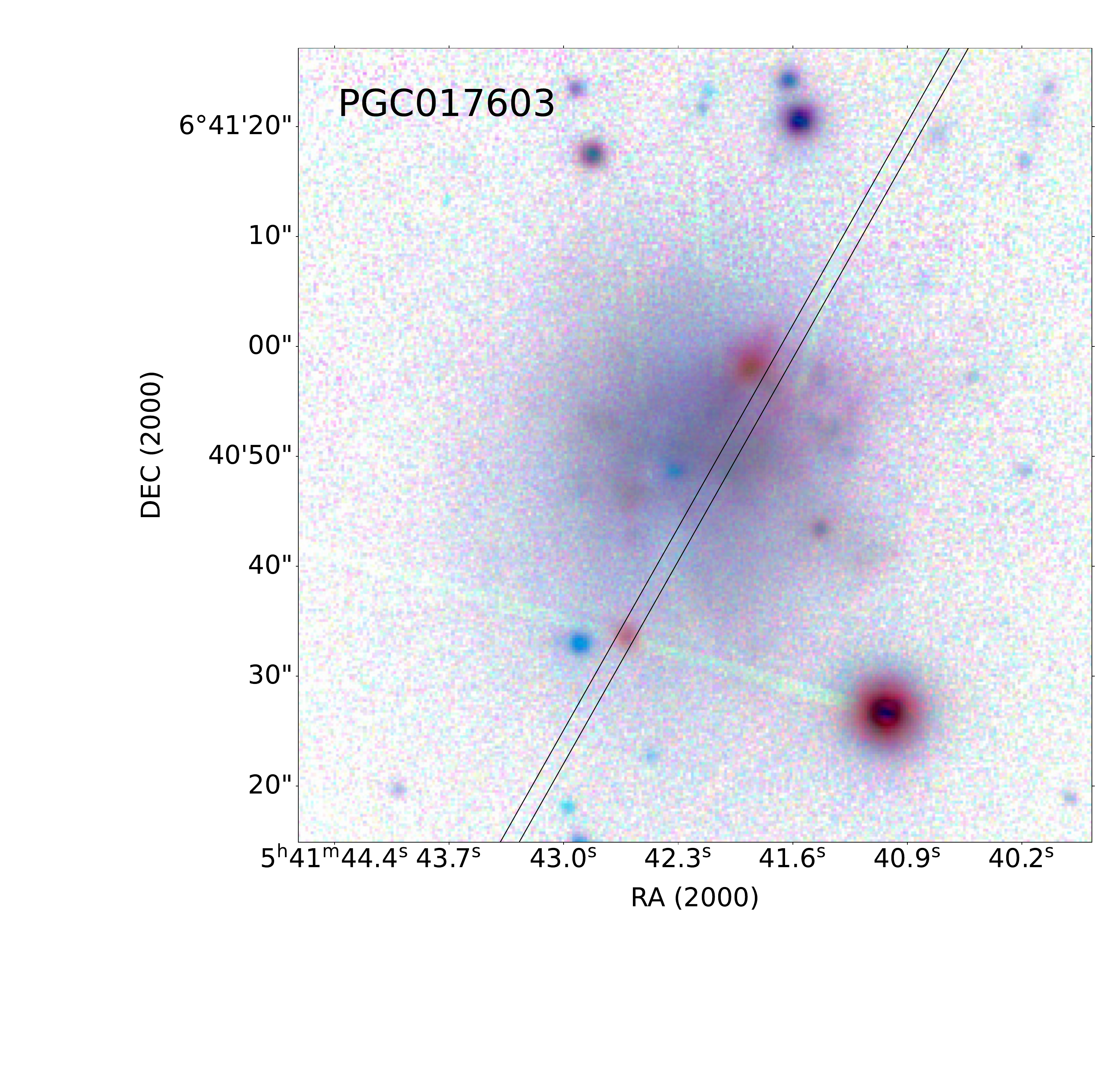}
\includegraphics[width=4.2cm,angle=-0,clip=]{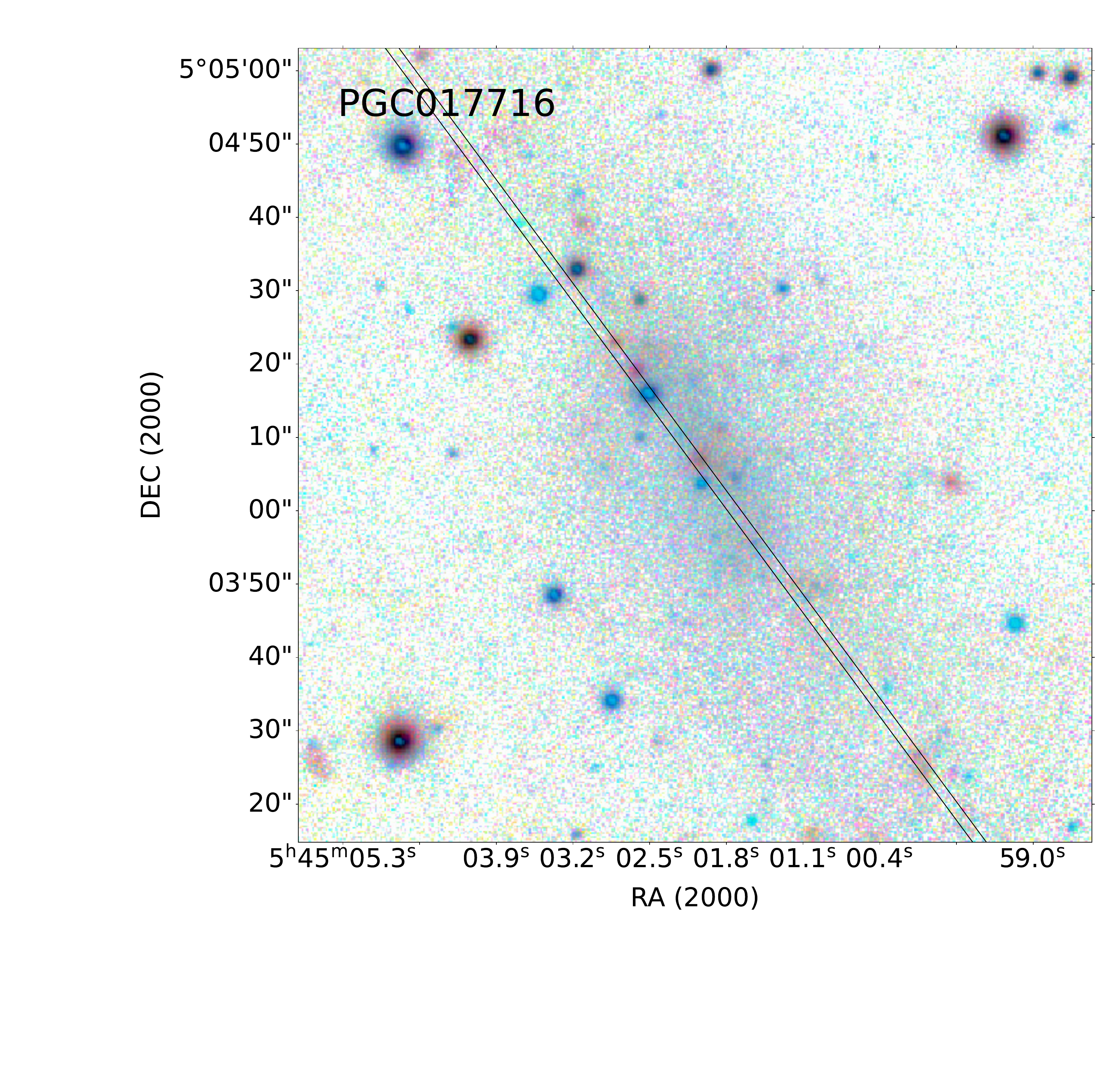}
\includegraphics[width=4.2cm,angle=-0,clip=]{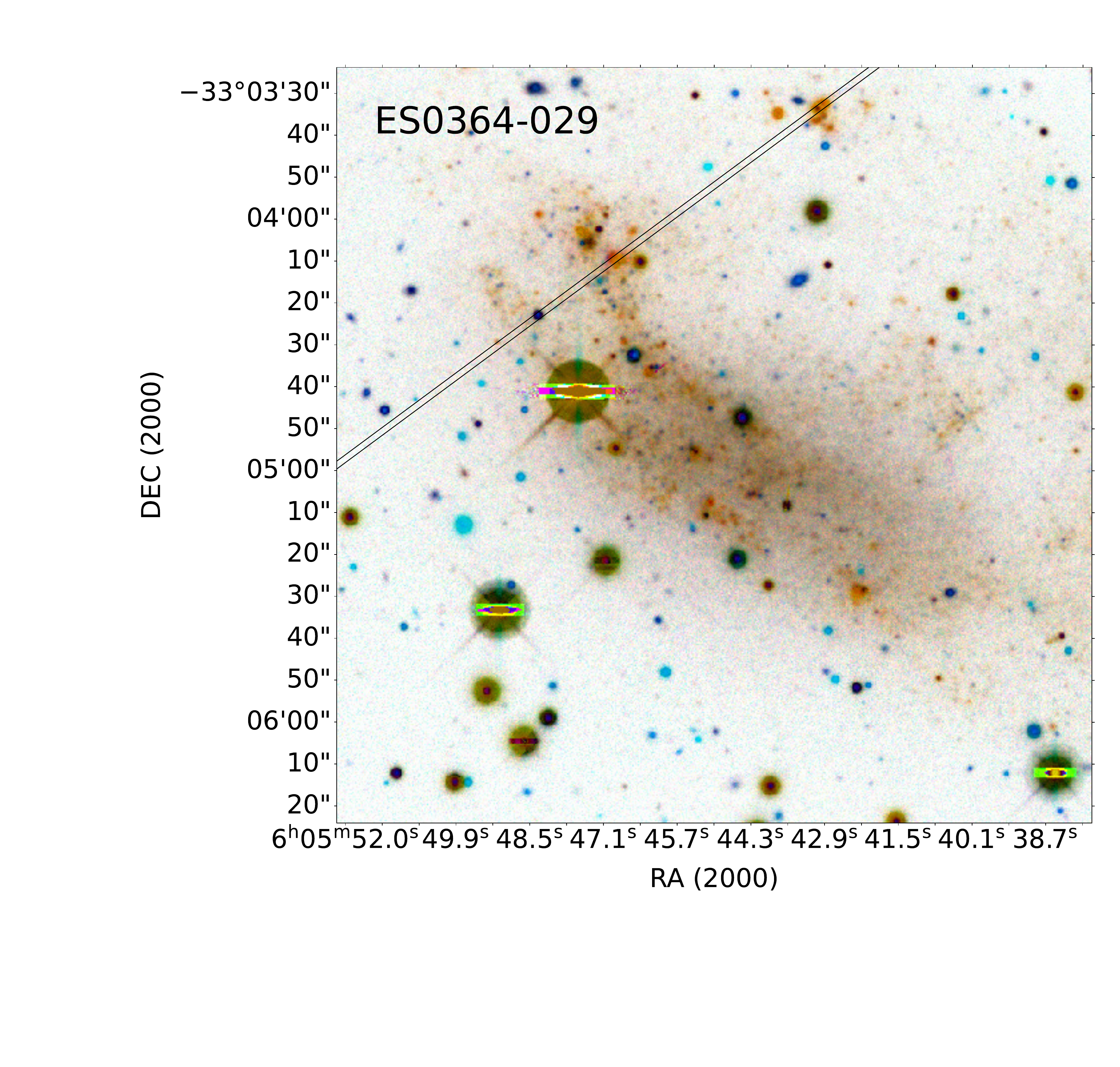}
\includegraphics[width=4.2cm,angle=-0,clip=]{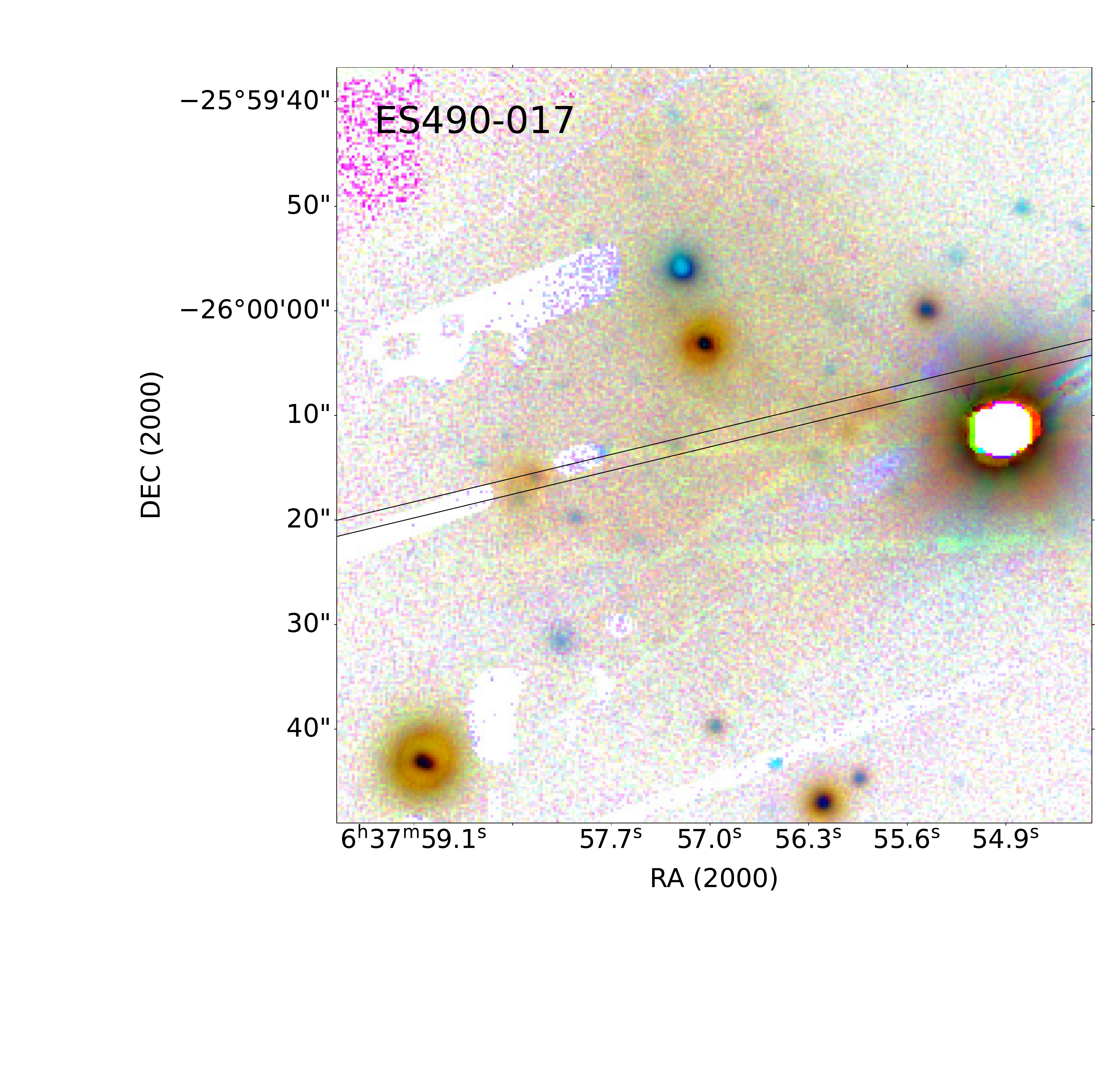}
\includegraphics[width=4.2cm,angle=-0,clip=]{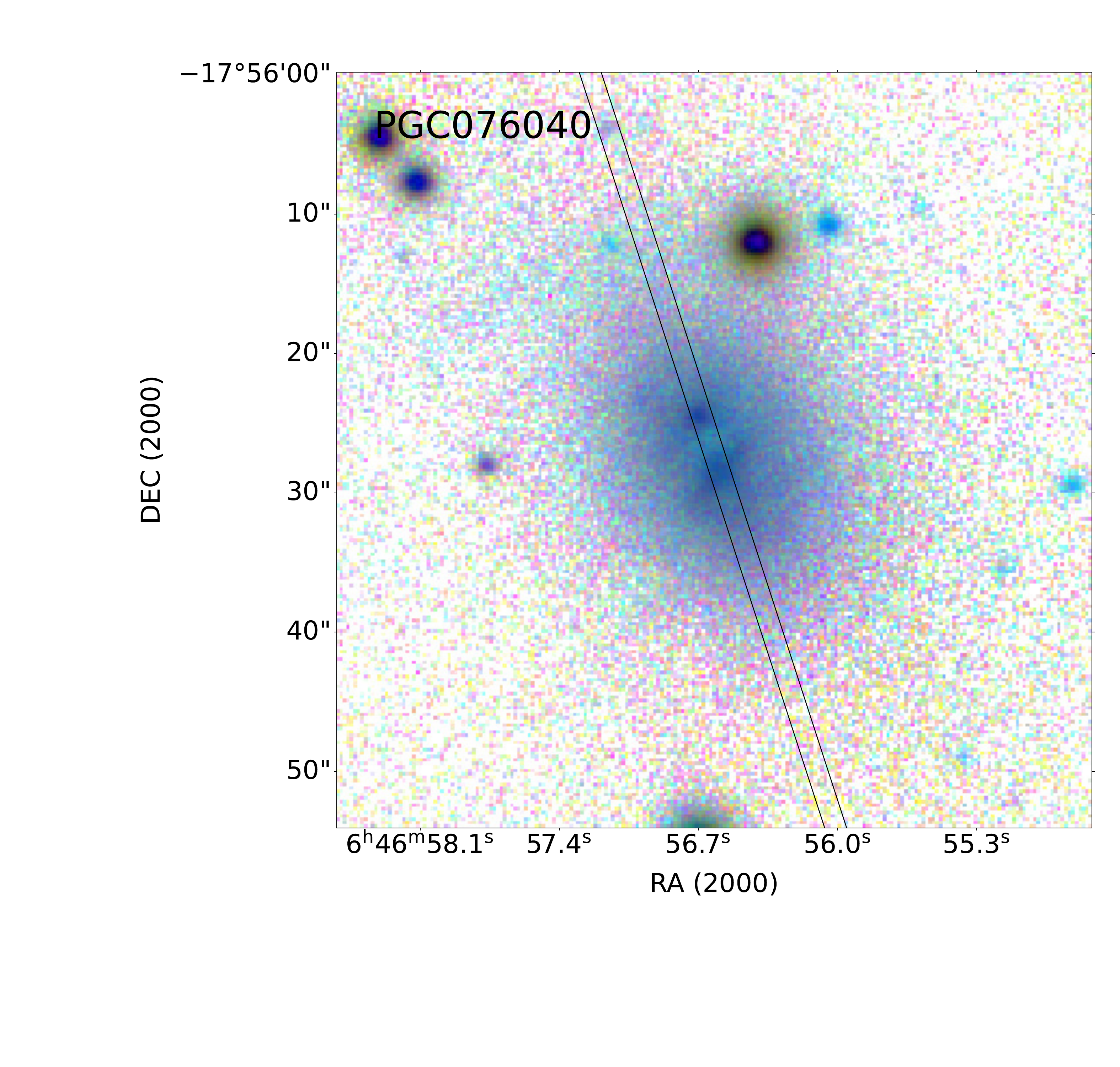}
\includegraphics[width=4.2cm,angle=-0,clip=]{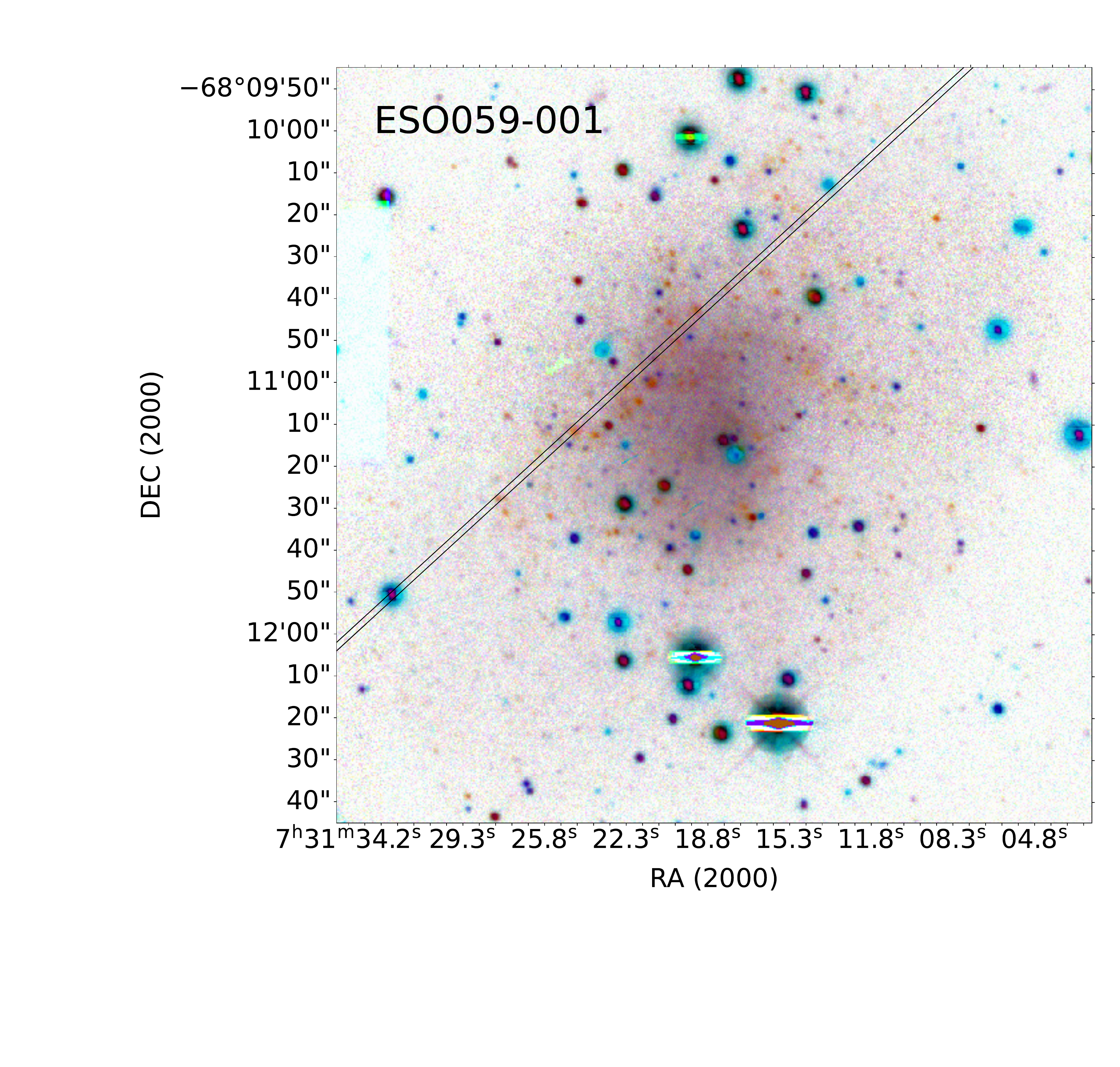}
\includegraphics[width=4.2cm,angle=-0,clip=]{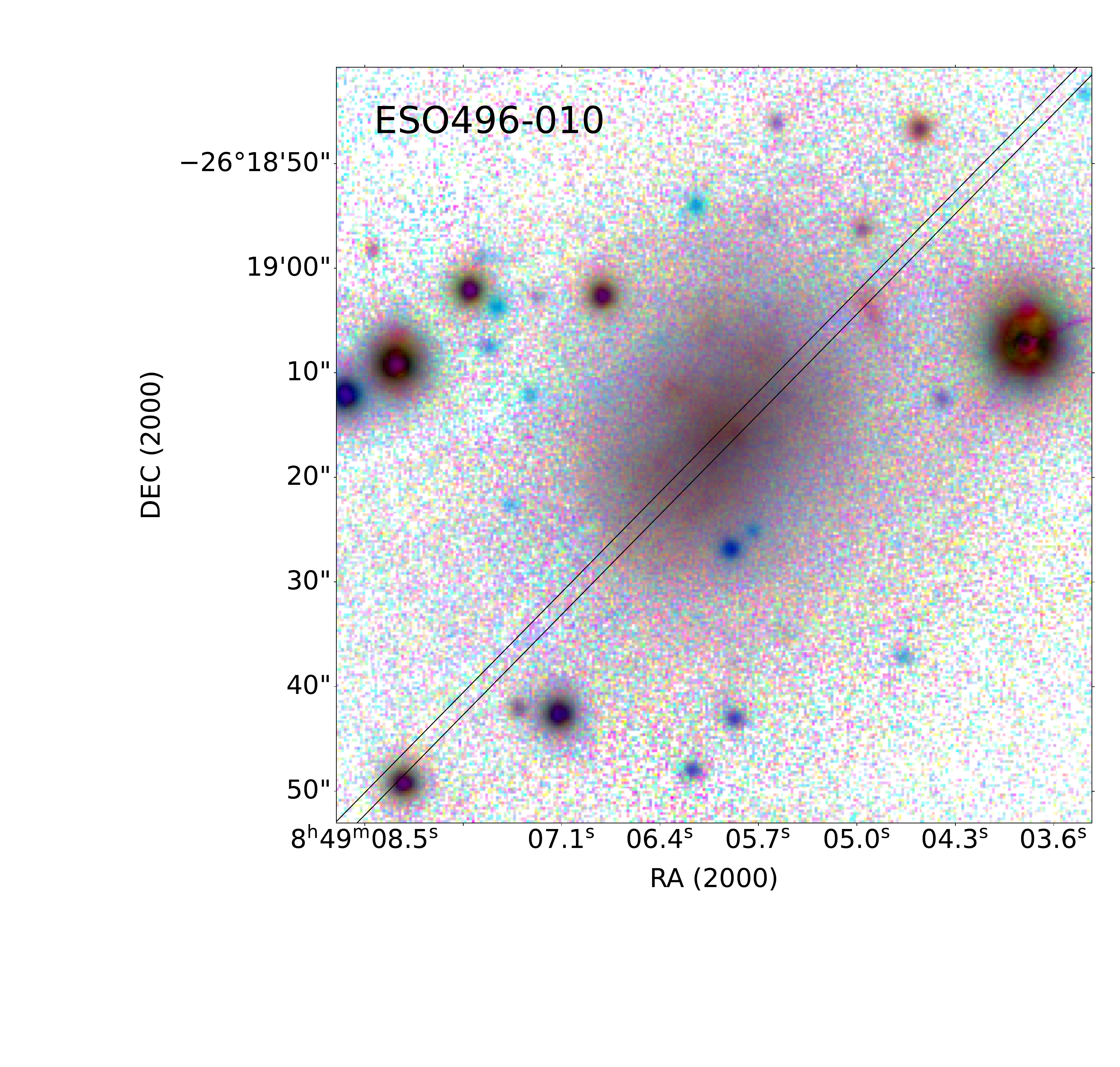}
\includegraphics[width=4.2cm,angle=-0,clip=]{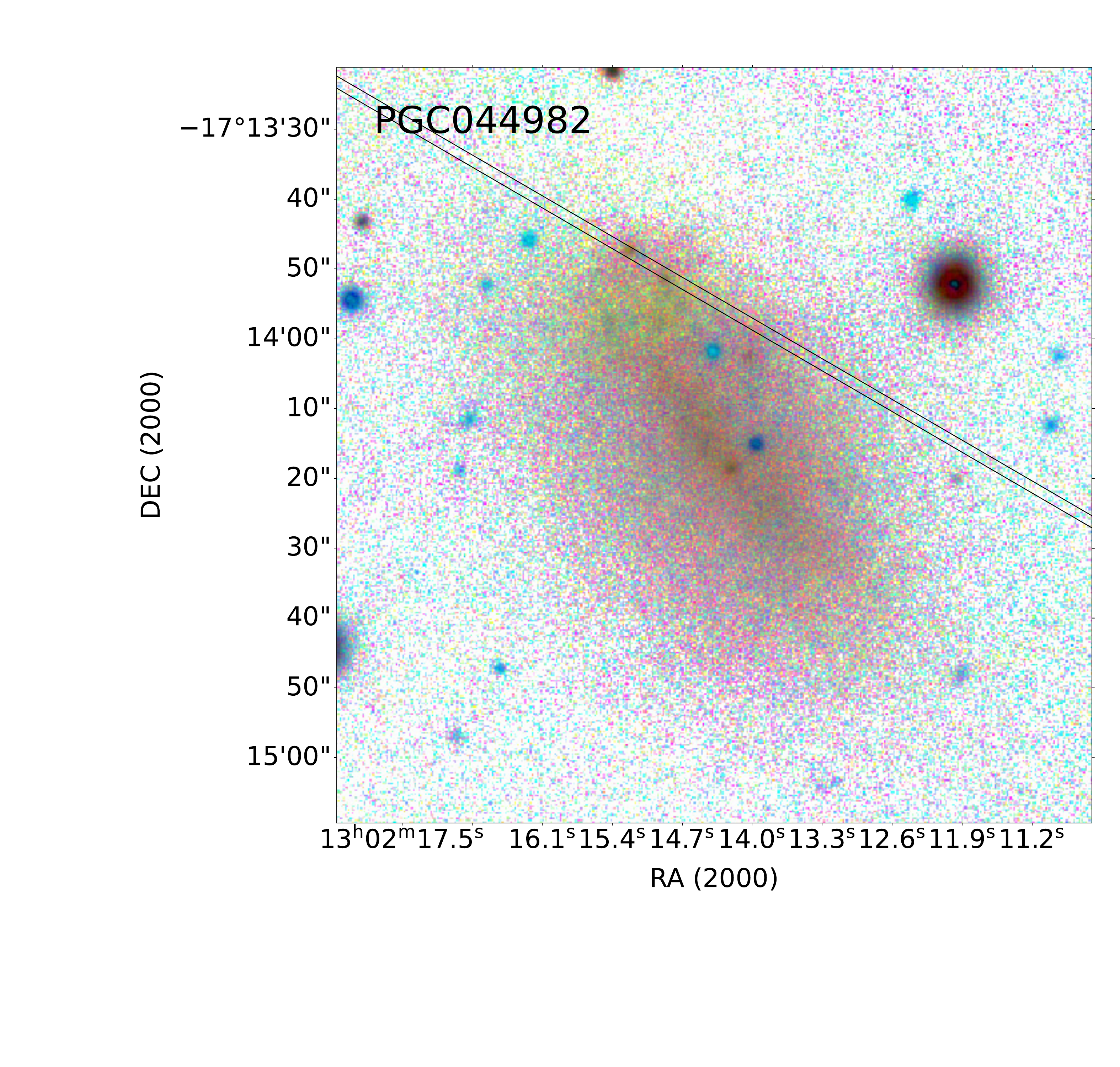}
\includegraphics[width=4.2cm,angle=-0,clip=]{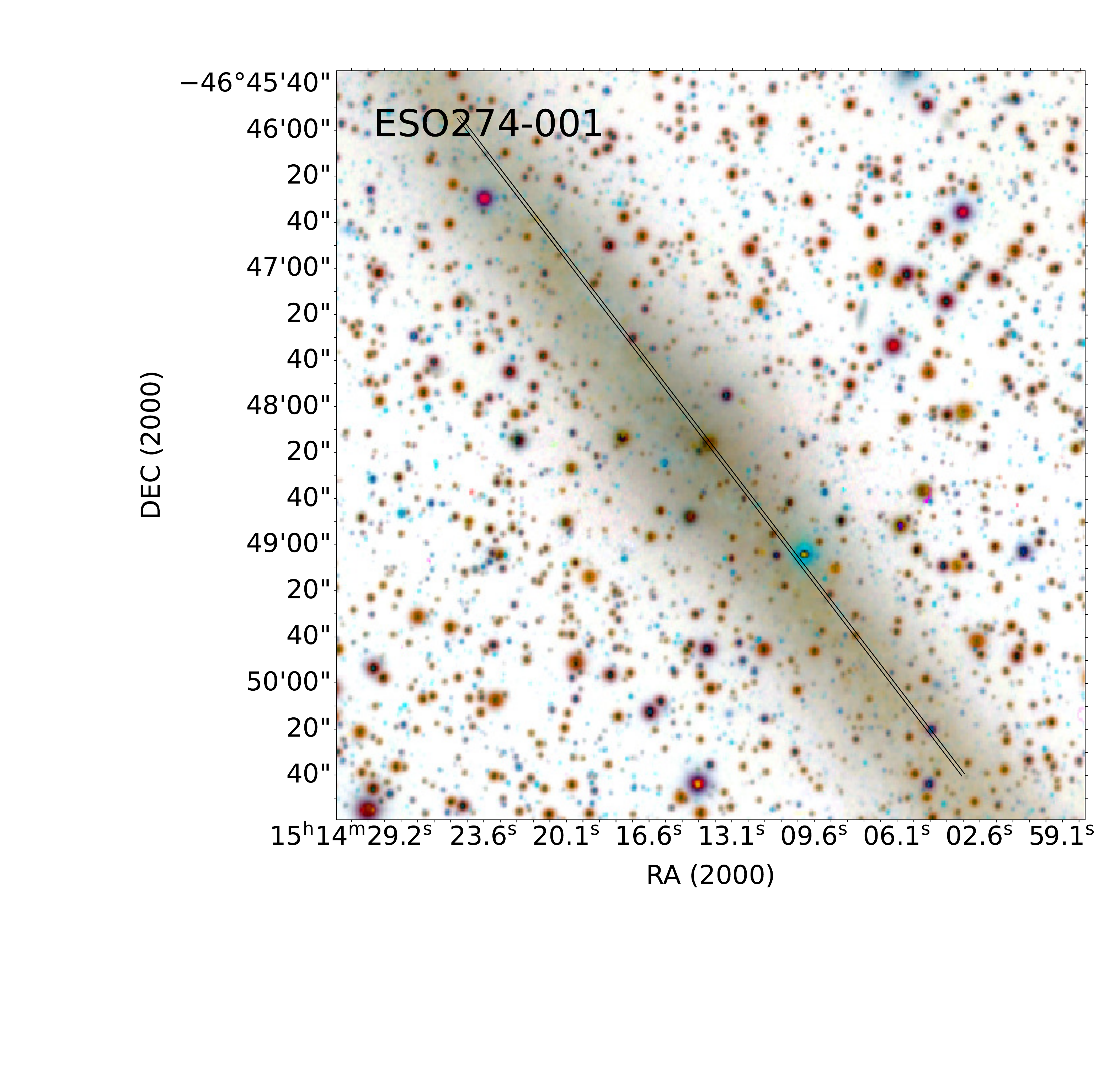}
\includegraphics[width=4.2cm,angle=-0,clip=]{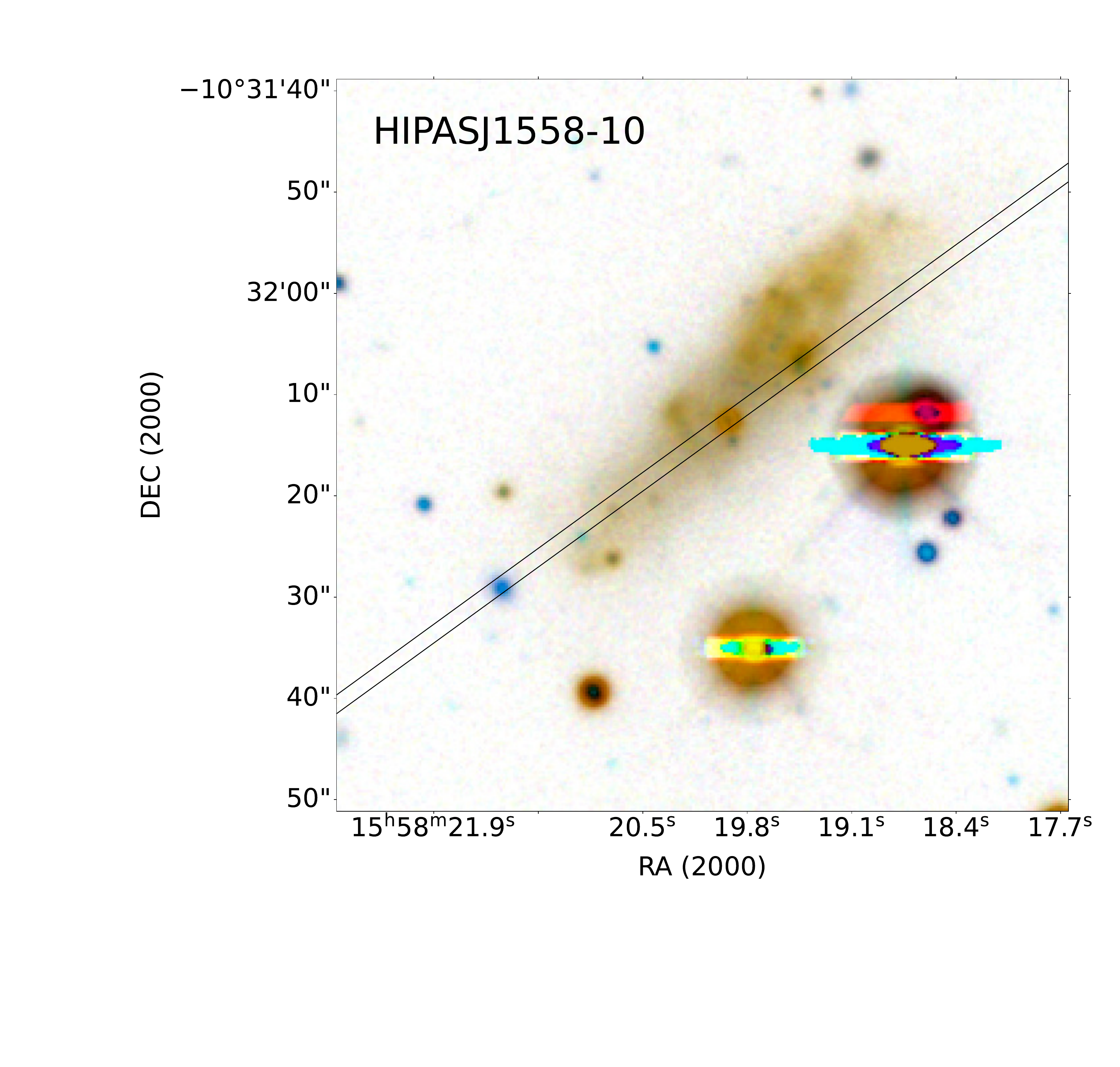}
\caption{Finding charts of the observed nearby void galaxies with the SALT RSS
long slit position superimposed. All charts are prepared from the Legacy survey images.
}
\label{fig:FCp1}
\end{figure*}

\begin{figure*}
\includegraphics[width=4.2cm,angle=-0,clip=]{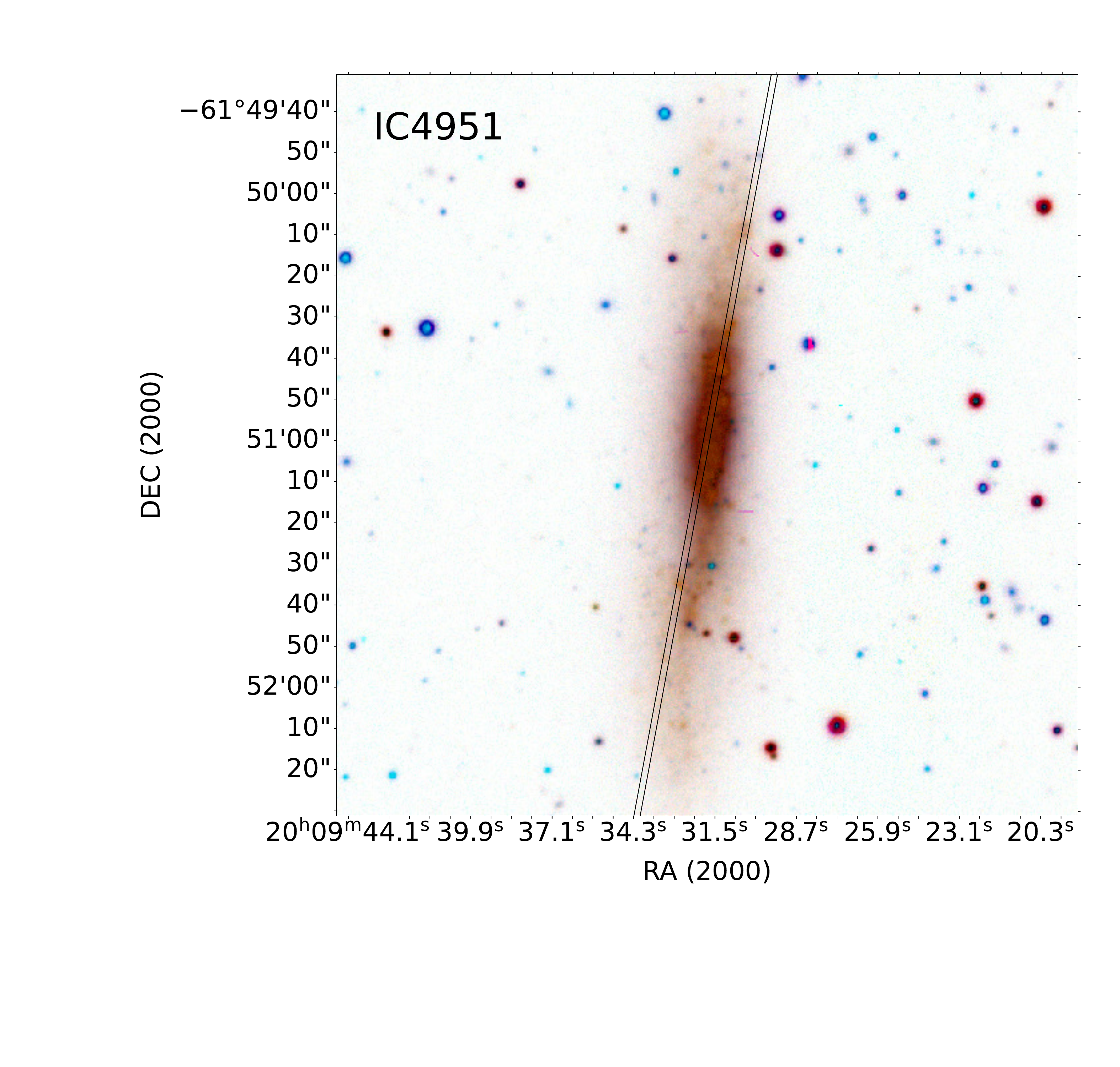}
\includegraphics[width=4.2cm,angle=-0,clip=]{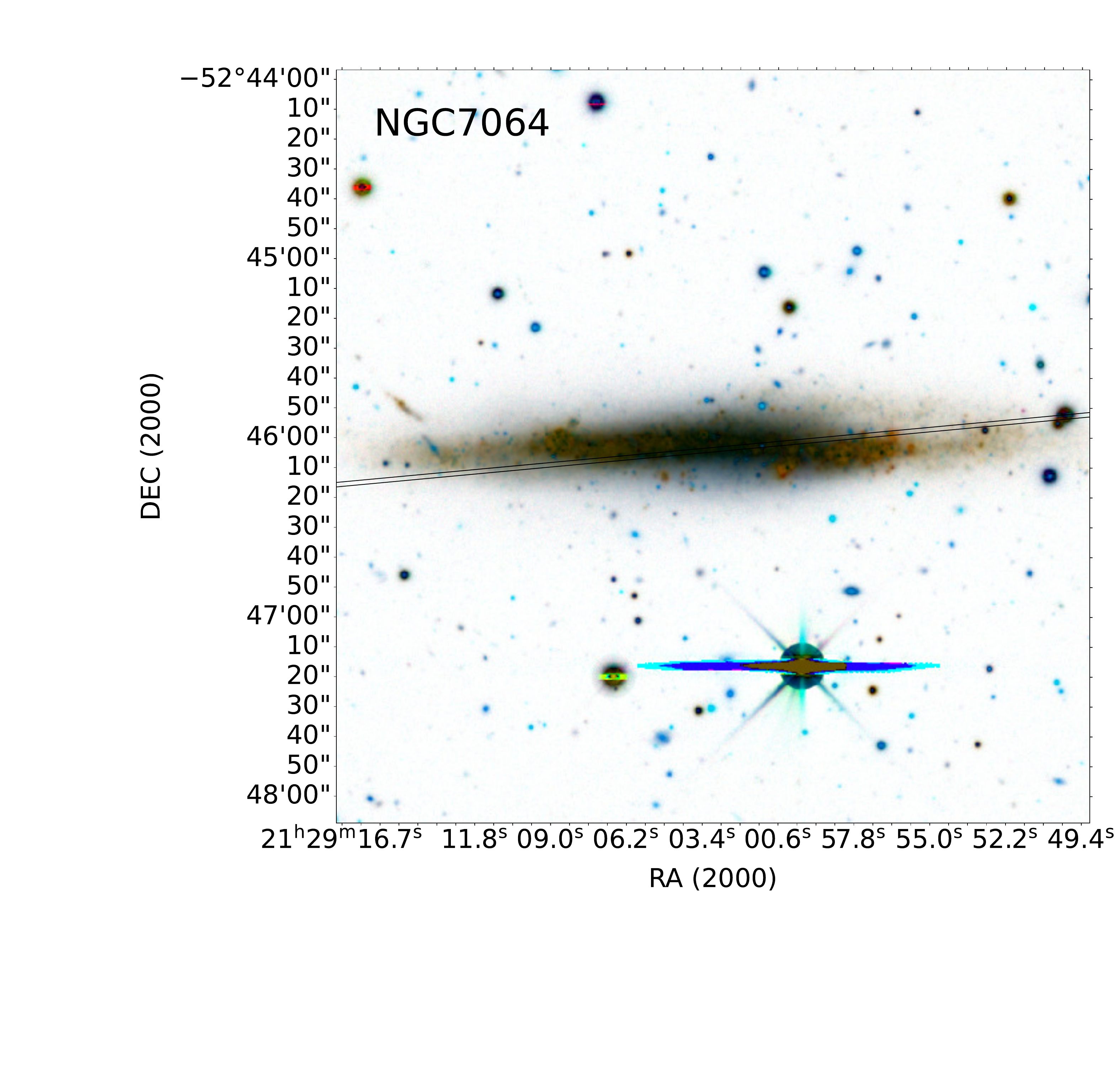}
\includegraphics[width=4.2cm,angle=-0,clip=]{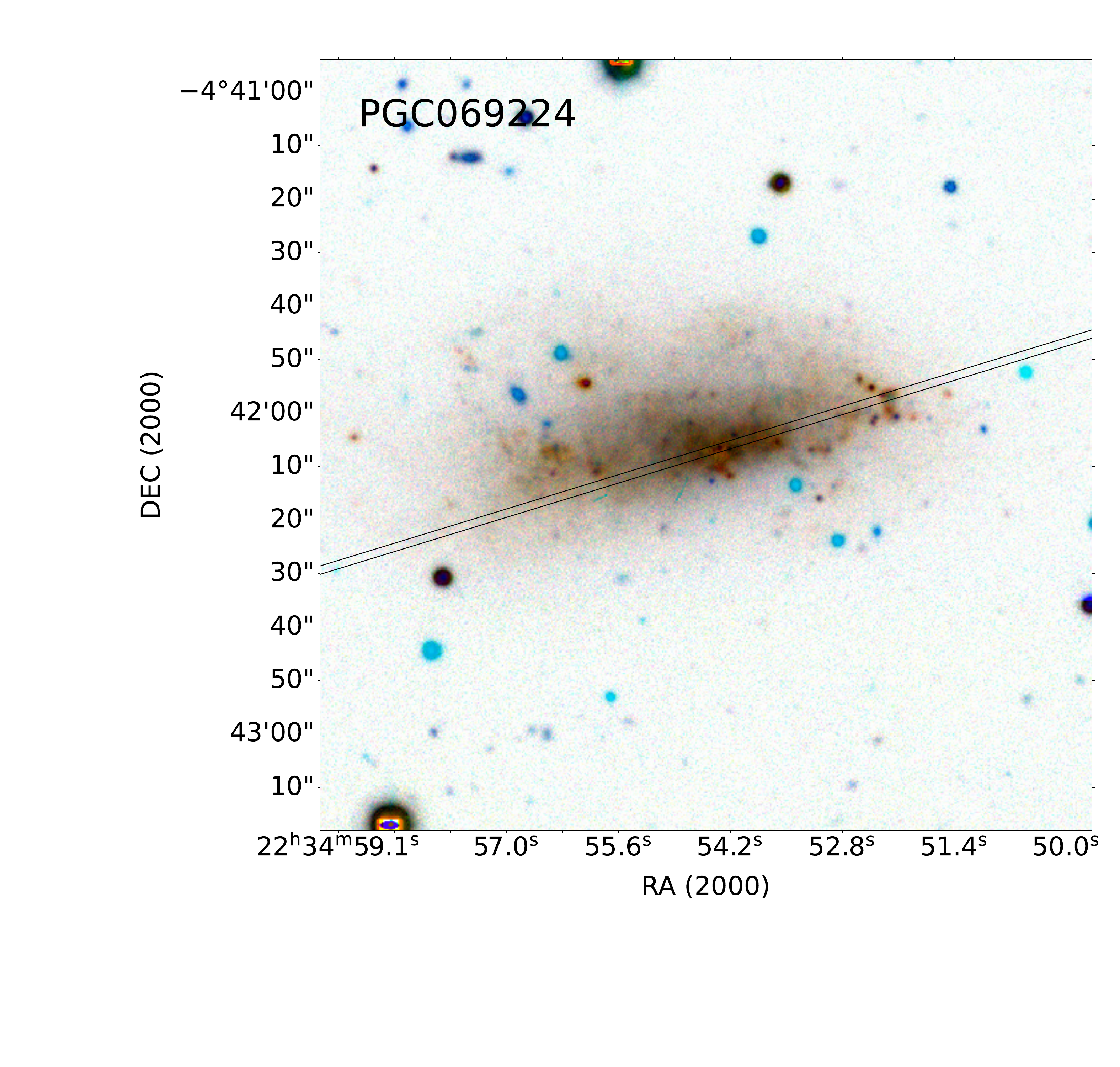}
\includegraphics[width=4.2cm,angle=-0,clip=]{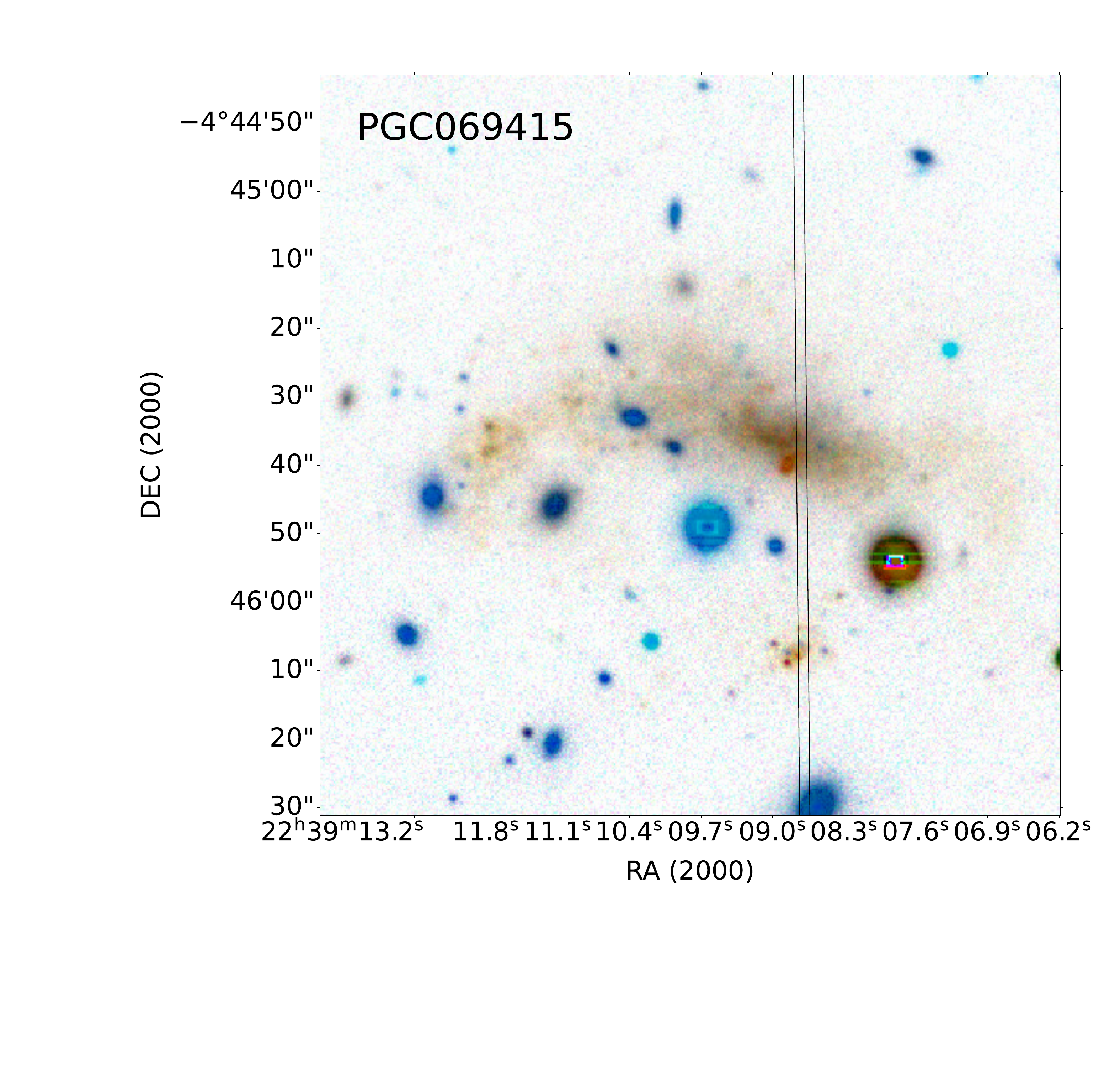}
\includegraphics[width=4.2cm,angle=-0,clip=]{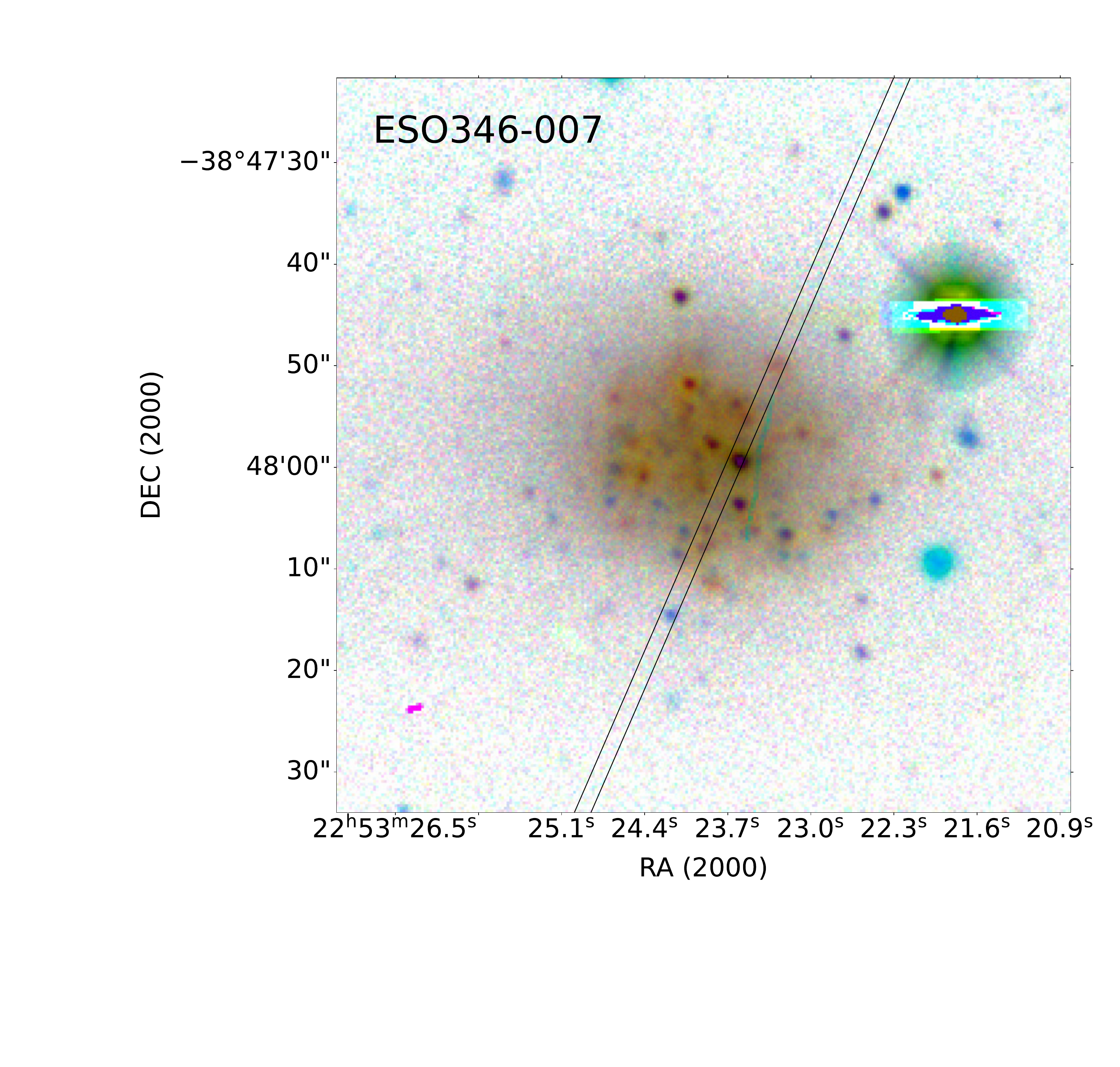}
\includegraphics[width=4.2cm,angle=-0,clip=]{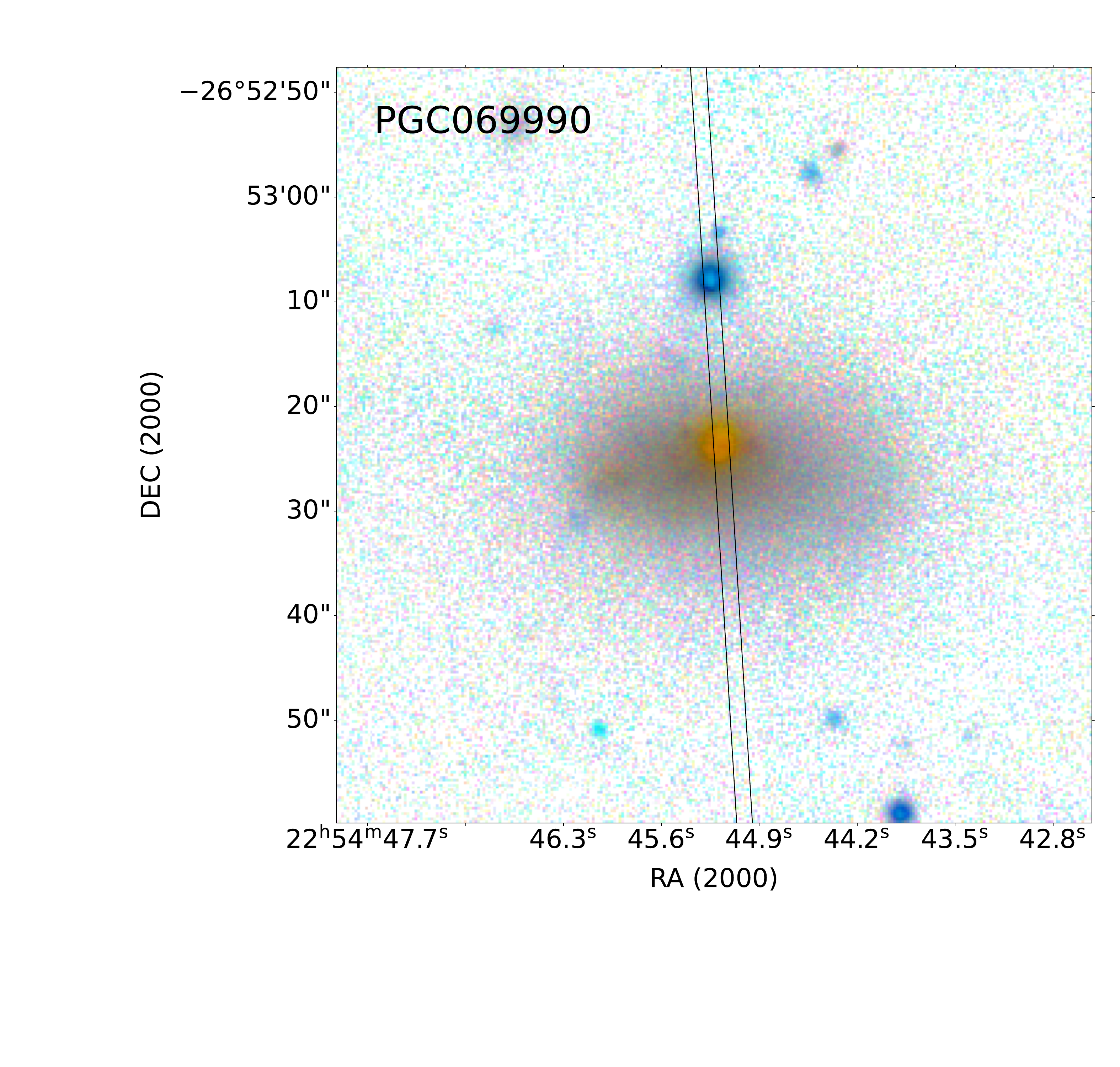}
\includegraphics[width=4.2cm,angle=-0,clip=]{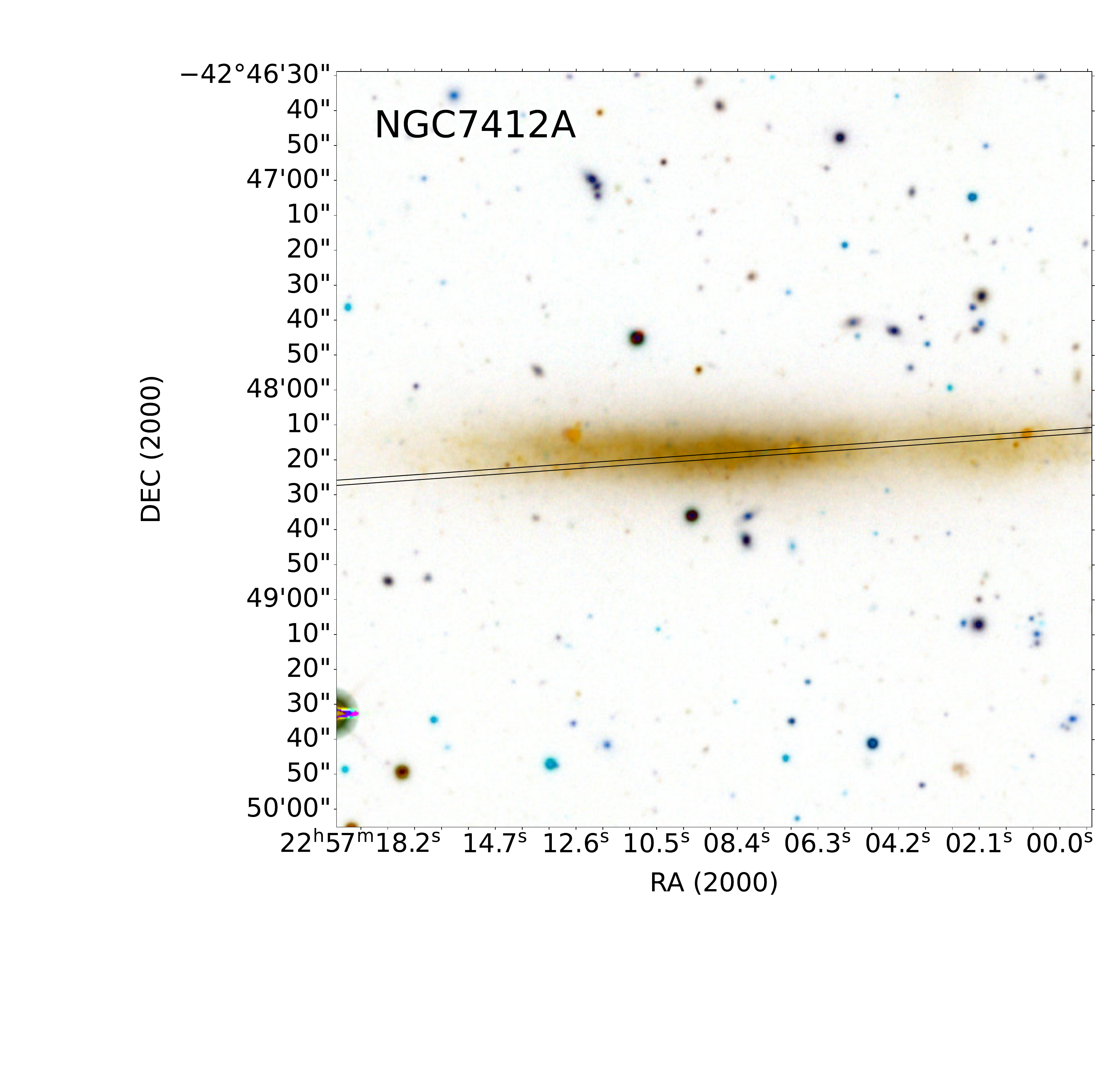}
\includegraphics[width=4.2cm,angle=-0,clip=]{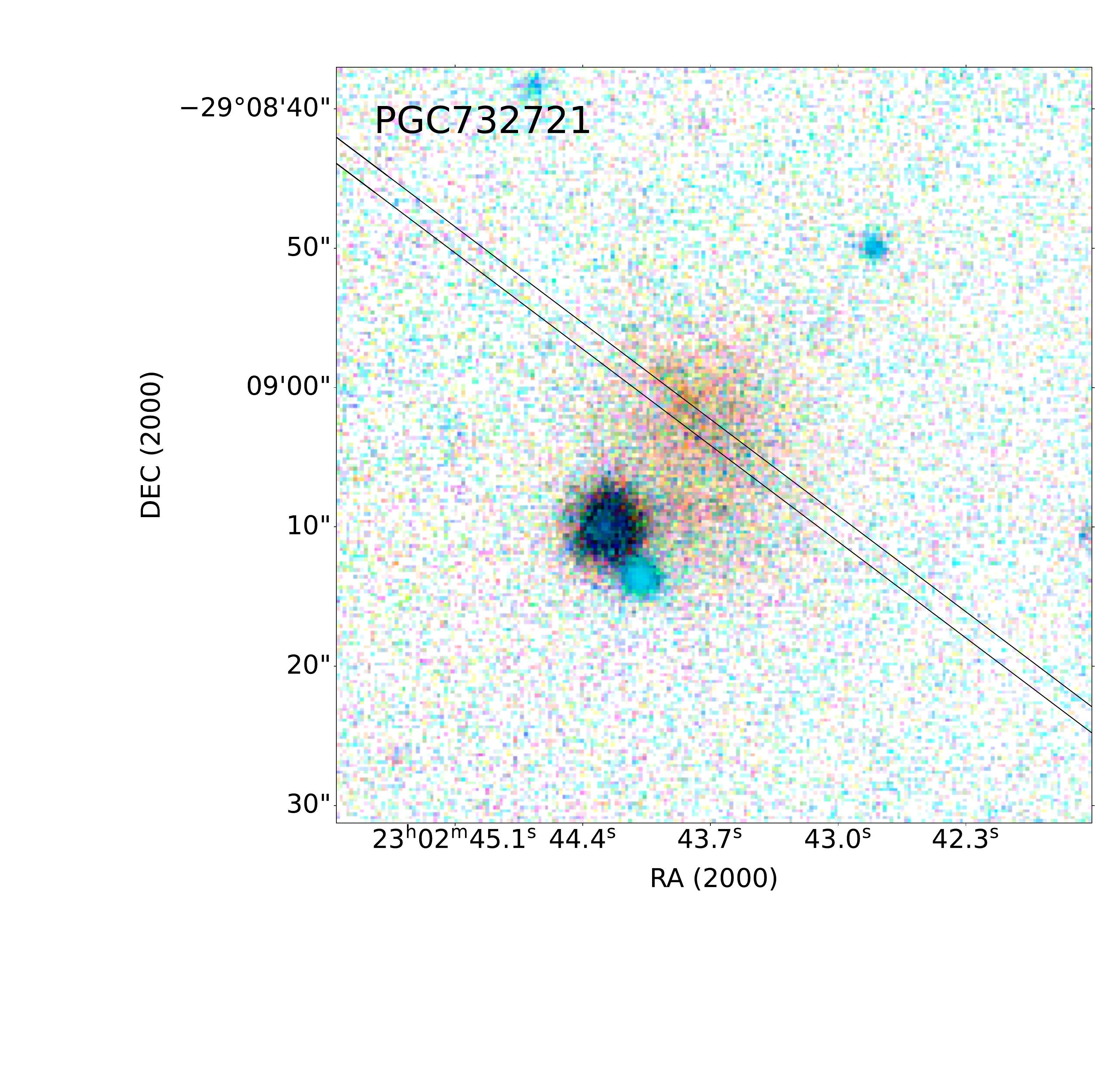}
\caption{Finding charts of the observed nearby void galaxies with the SALT RSS
long slit position superimposed. Continued.  All images but one are from the Legacy survey.
}
\label{fig:FCp2}
\end{figure*}

\begin{figure*}
\includegraphics[width=4.2cm,angle=-0,clip=]{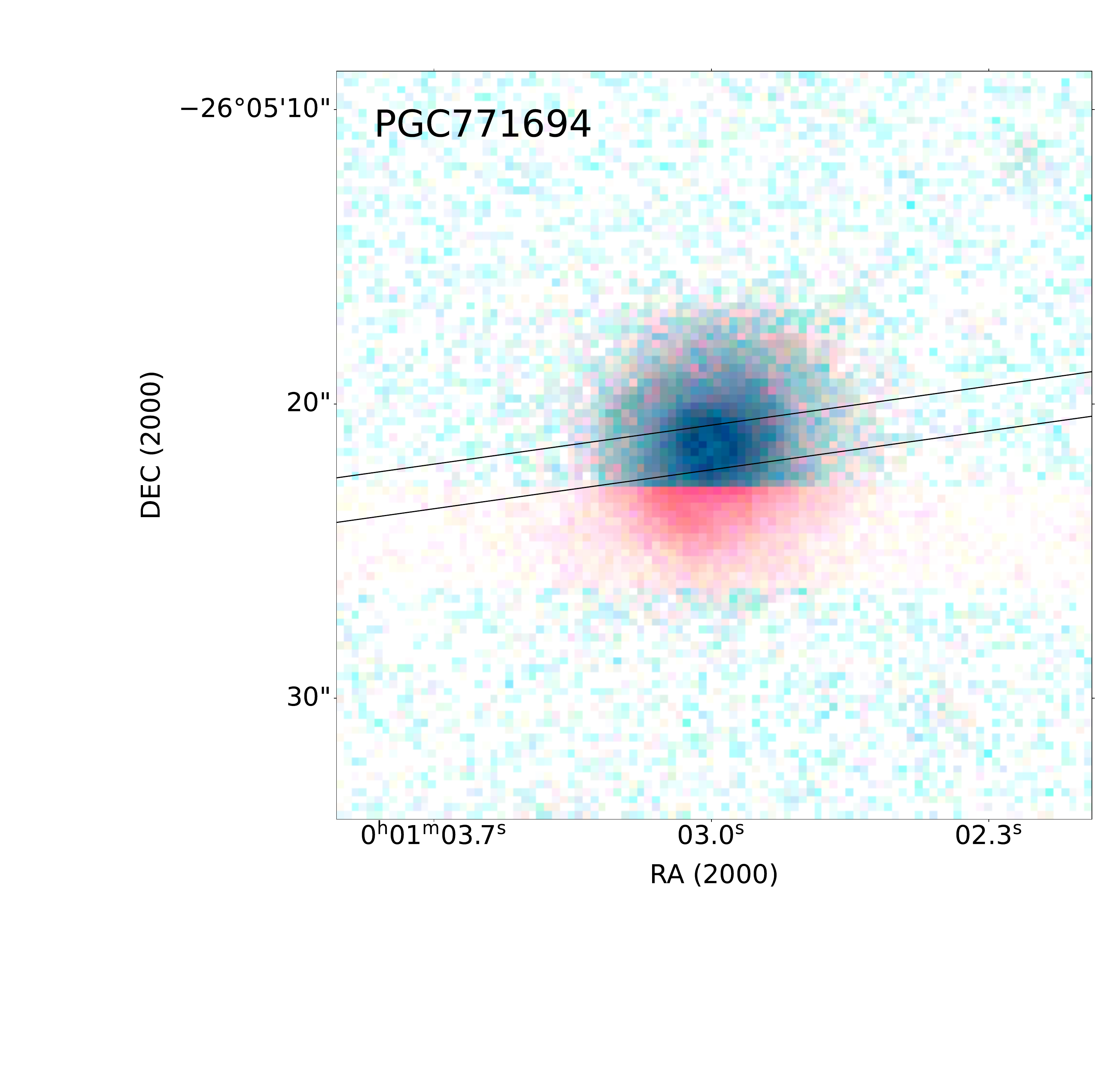}
\includegraphics[width=4.2cm,angle=-0,clip=]{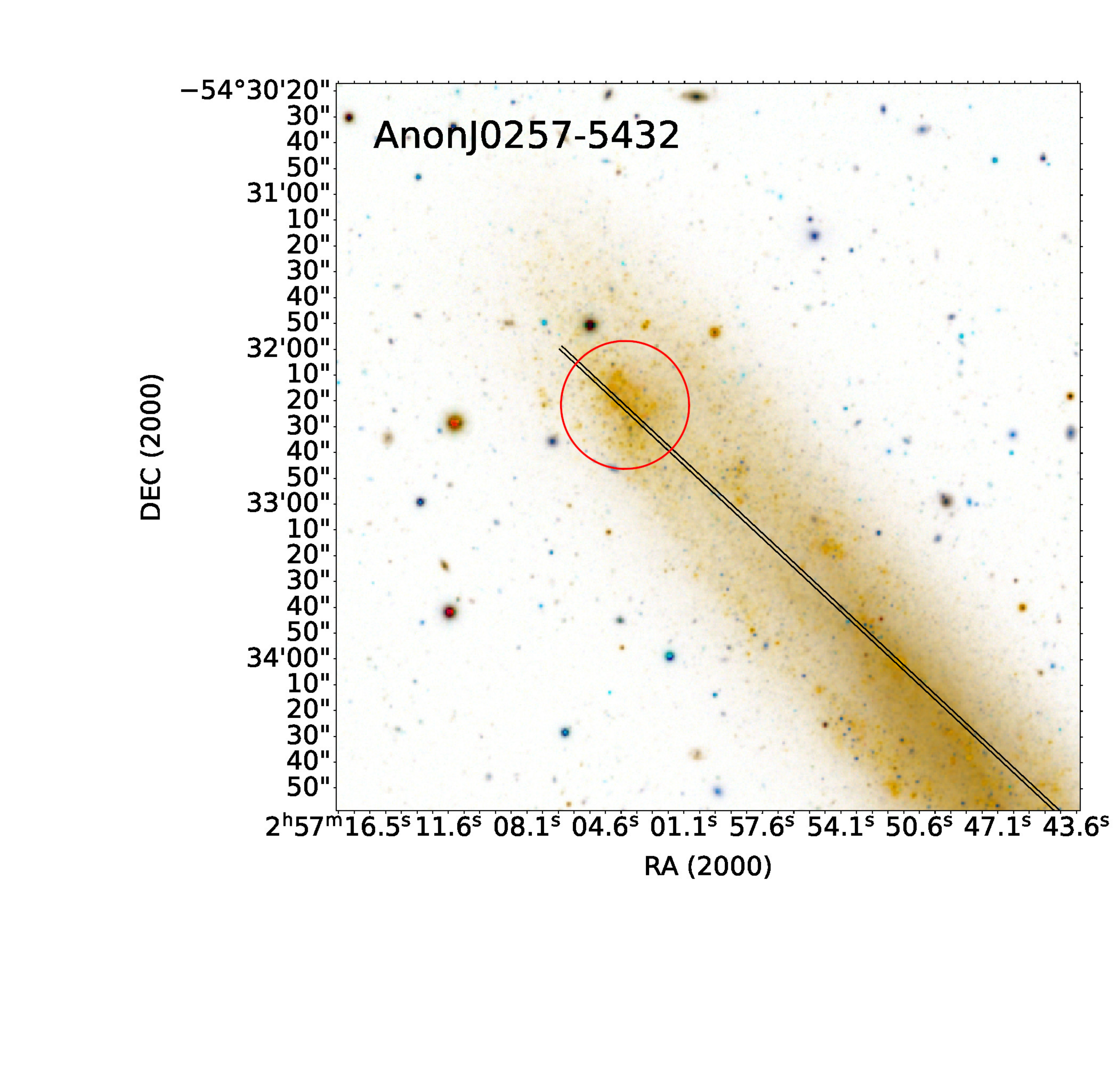}   
\includegraphics[width=4.2cm,angle=-0,clip=]{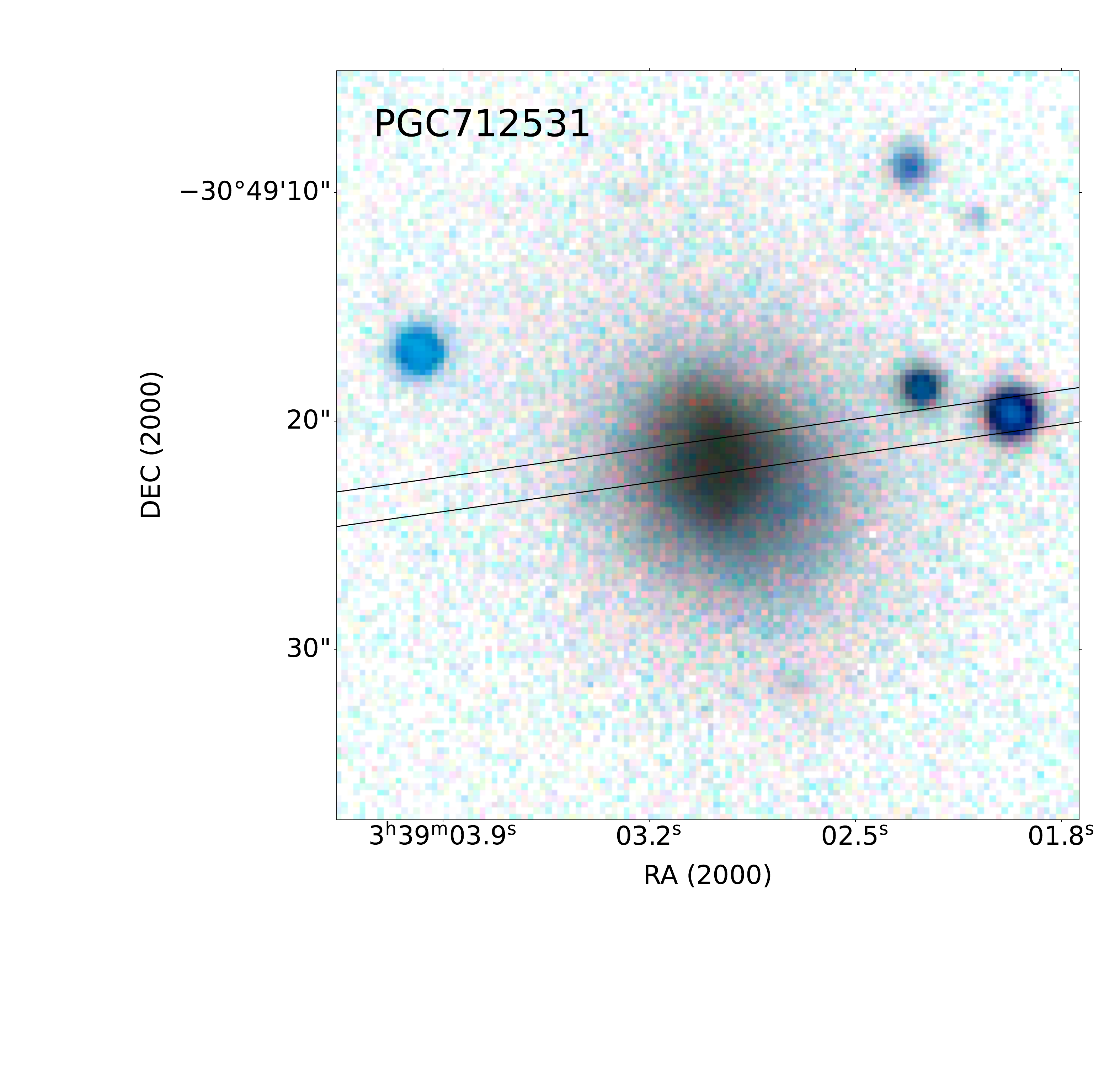}
\includegraphics[width=4.2cm,angle=-0,clip=]{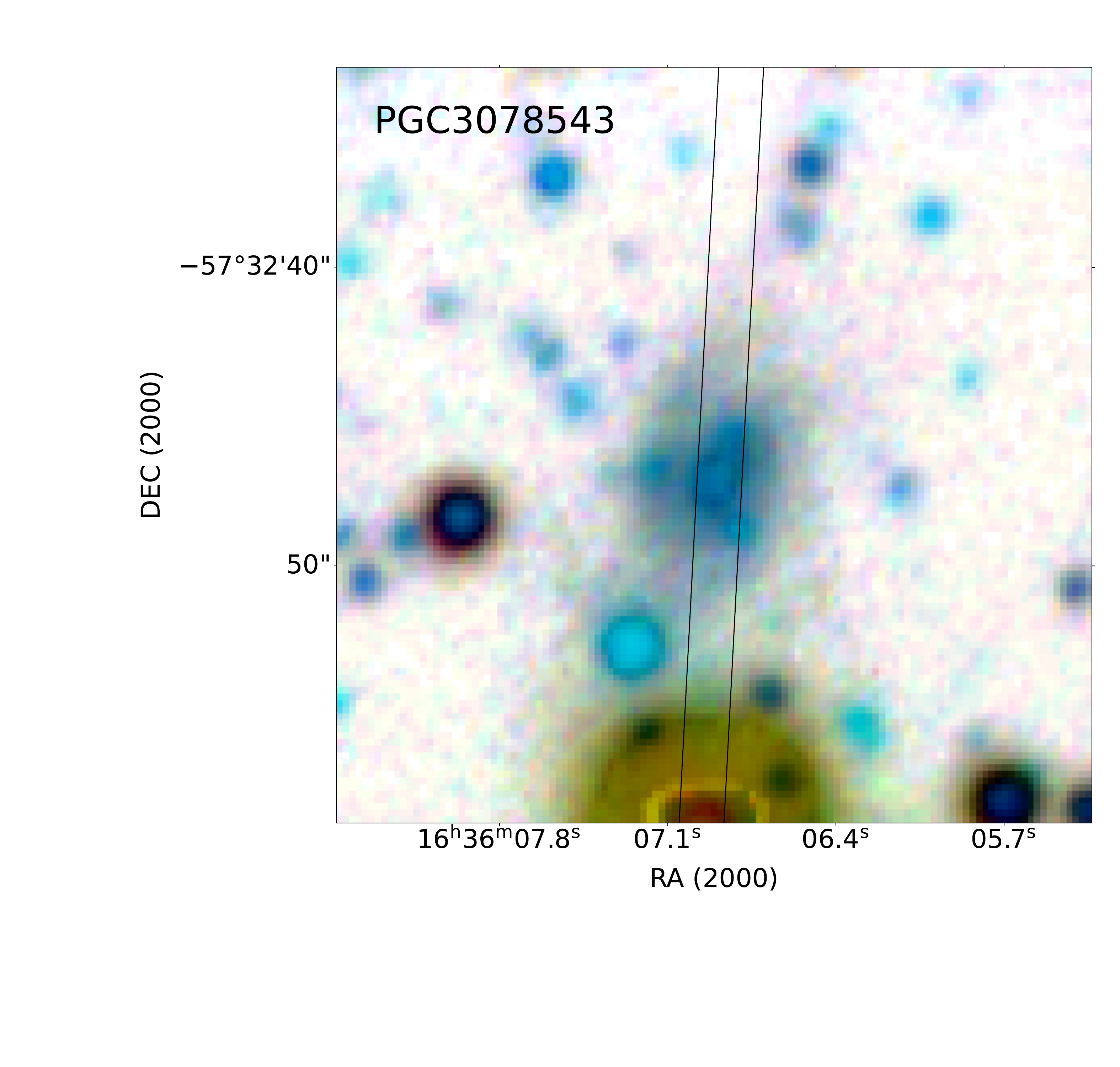}
\includegraphics[width=4.2cm,angle=-0,clip=]{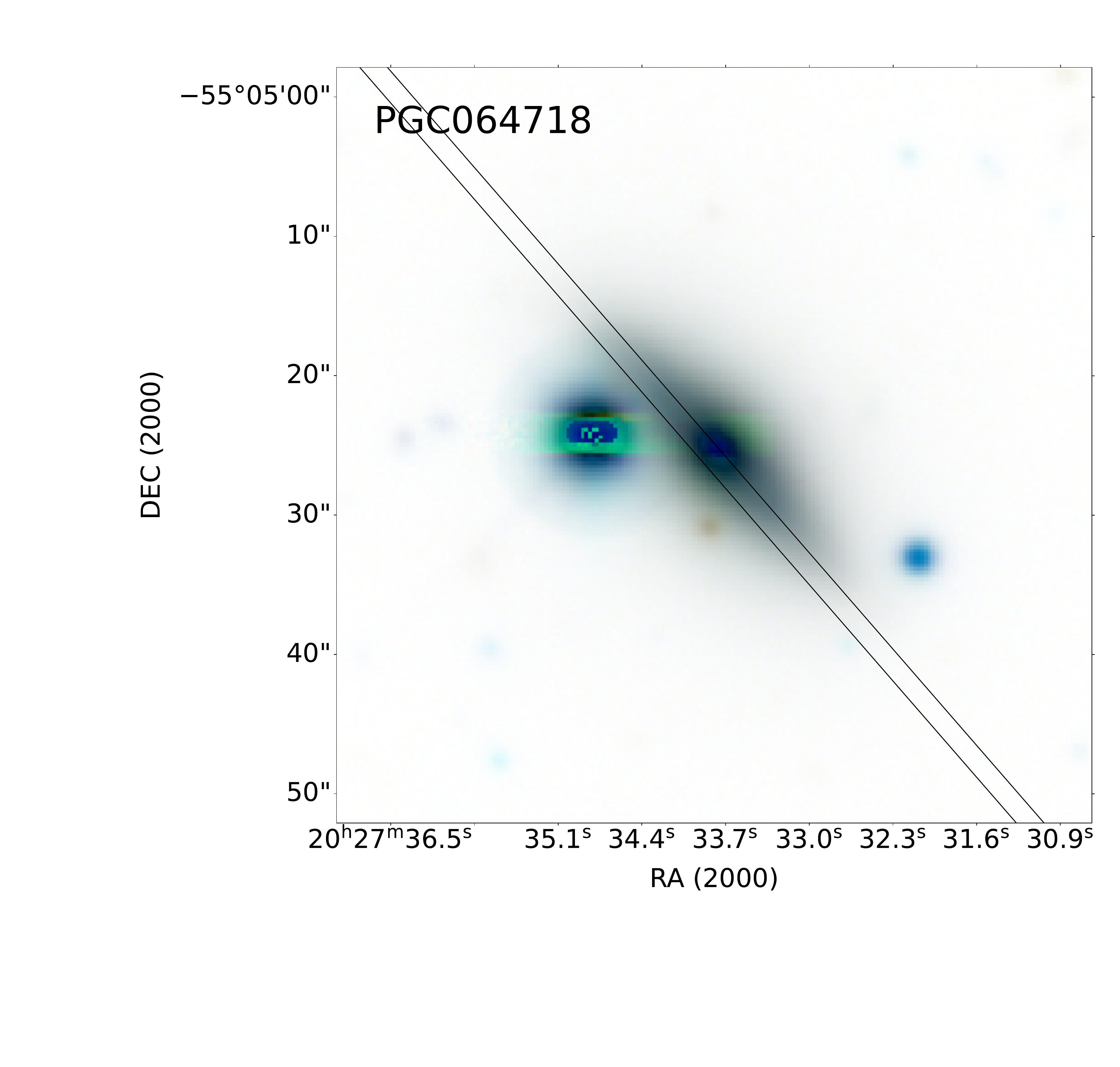}
\includegraphics[width=4.2cm,angle=-0,clip=]{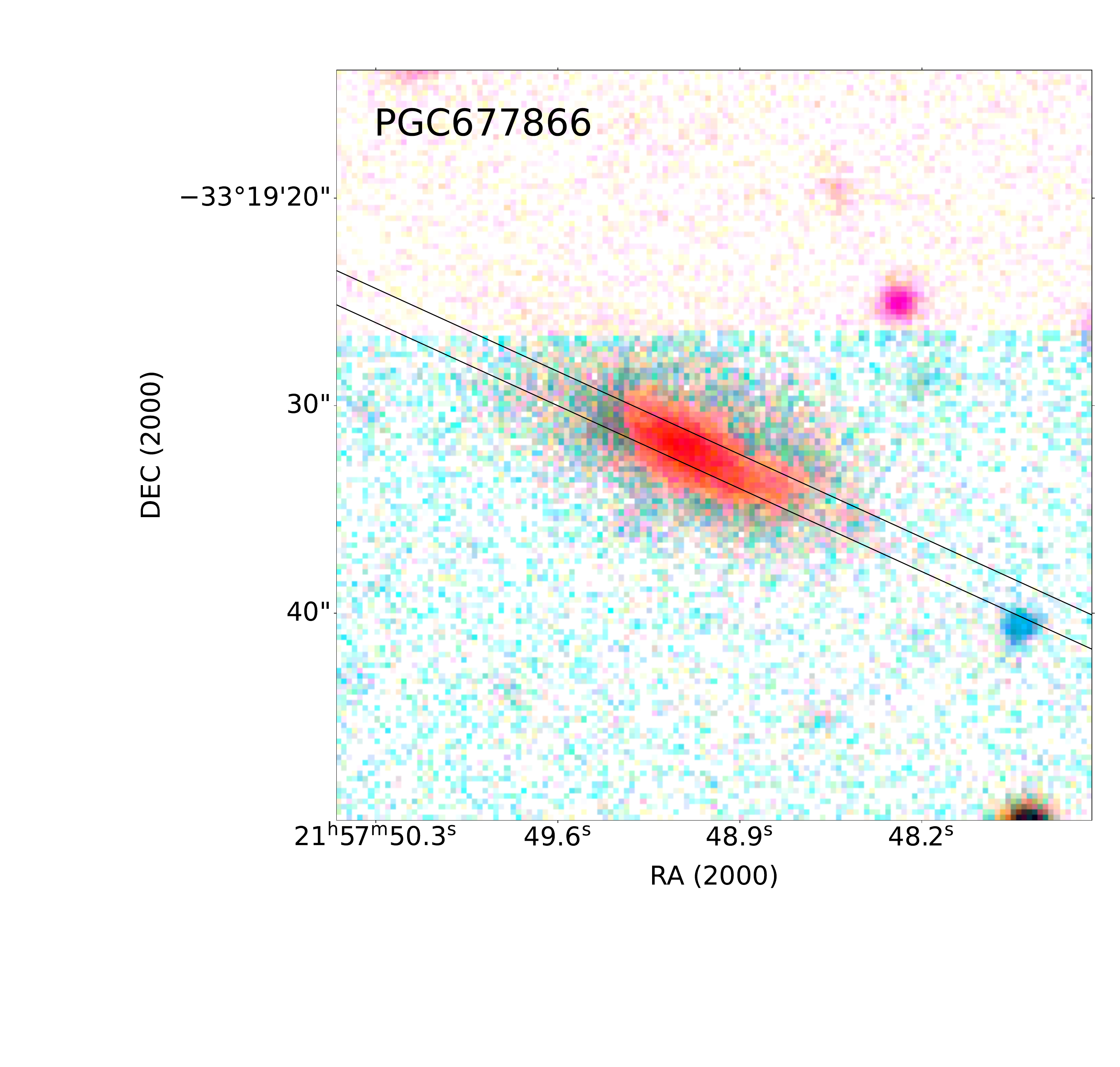}
\includegraphics[width=4.2cm,angle=-0,clip=]{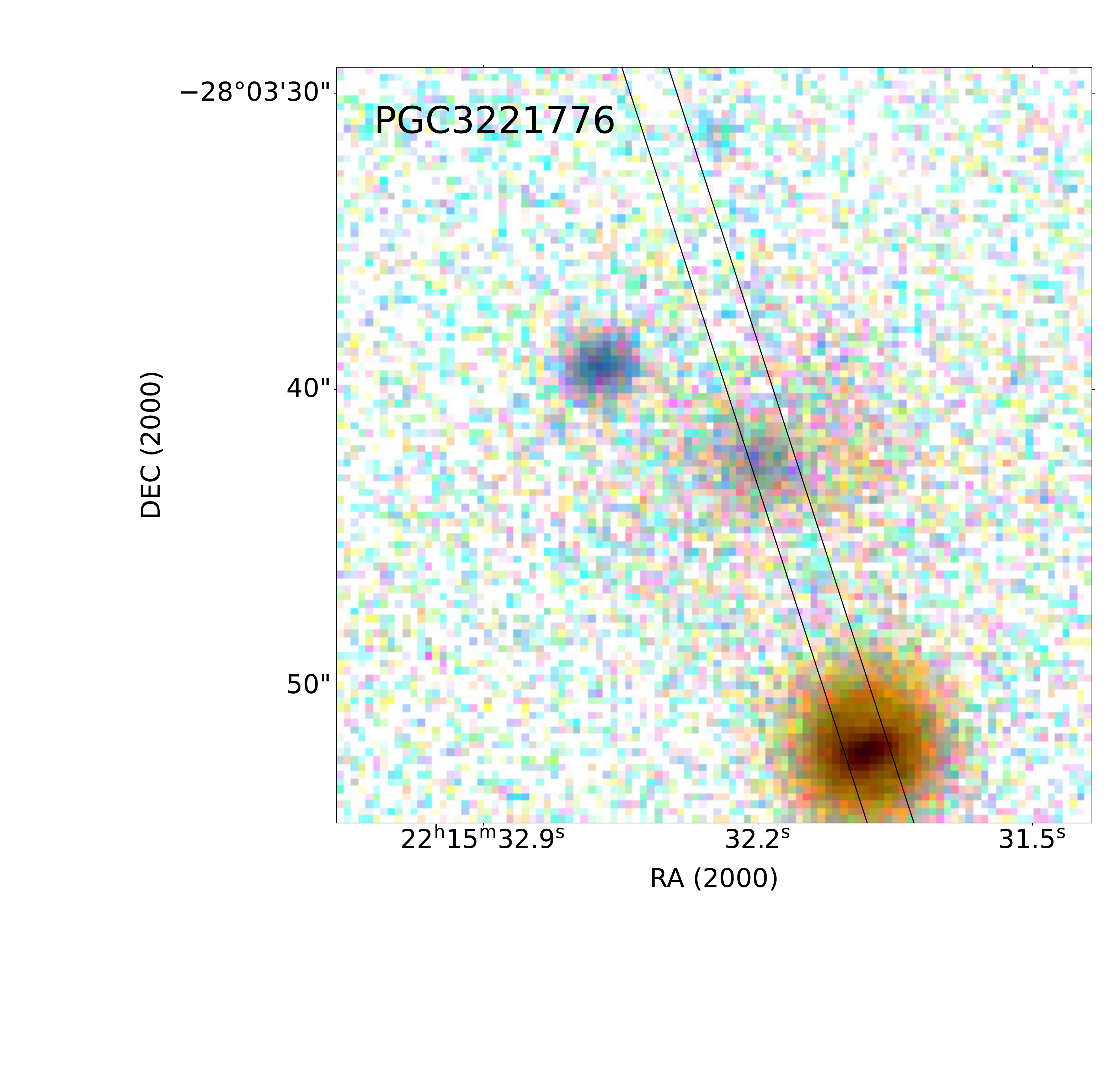}
\includegraphics[width=4.2cm,angle=-0,clip=]{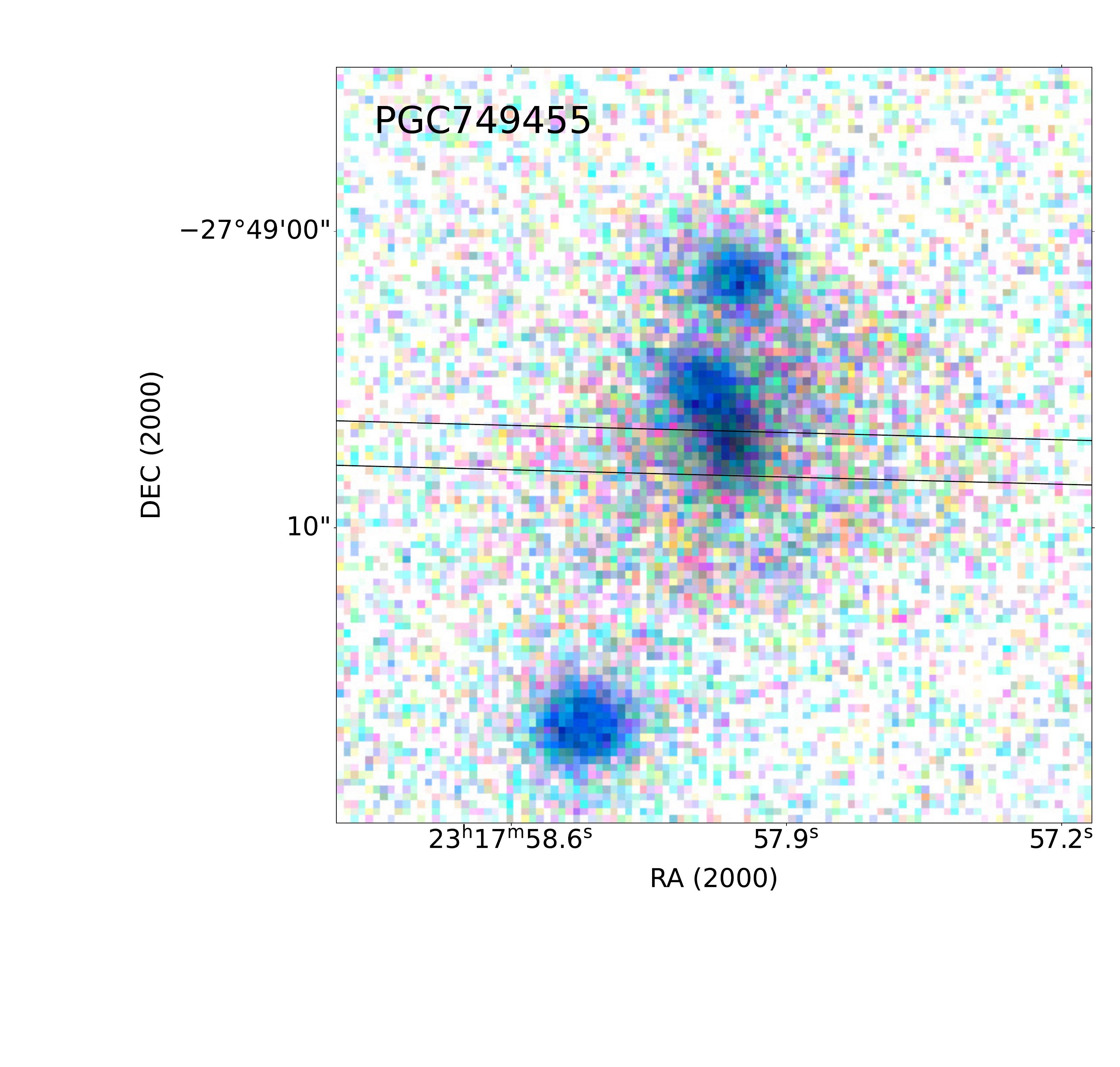}
\caption{Finding charts of the observed objects with wrong velocities with the SALT RSS
 long slit position superimposed. All images but one, are taken from the Legacy survey database,
  DR10 (where available) or DR9.} 
\label{fig:FCp4}
\end{figure*}

\section{1D spectra}
\label{sec:1dspectra}

In this Appendix we present plots of the 1D SALT spectra of all
observed galaxies discussed in this paper. The wavelengths on the $X$ axis
are observed, not in the rest-frame.

\begin{figure*}
\includegraphics[width=4.0cm,angle=-90,clip=]{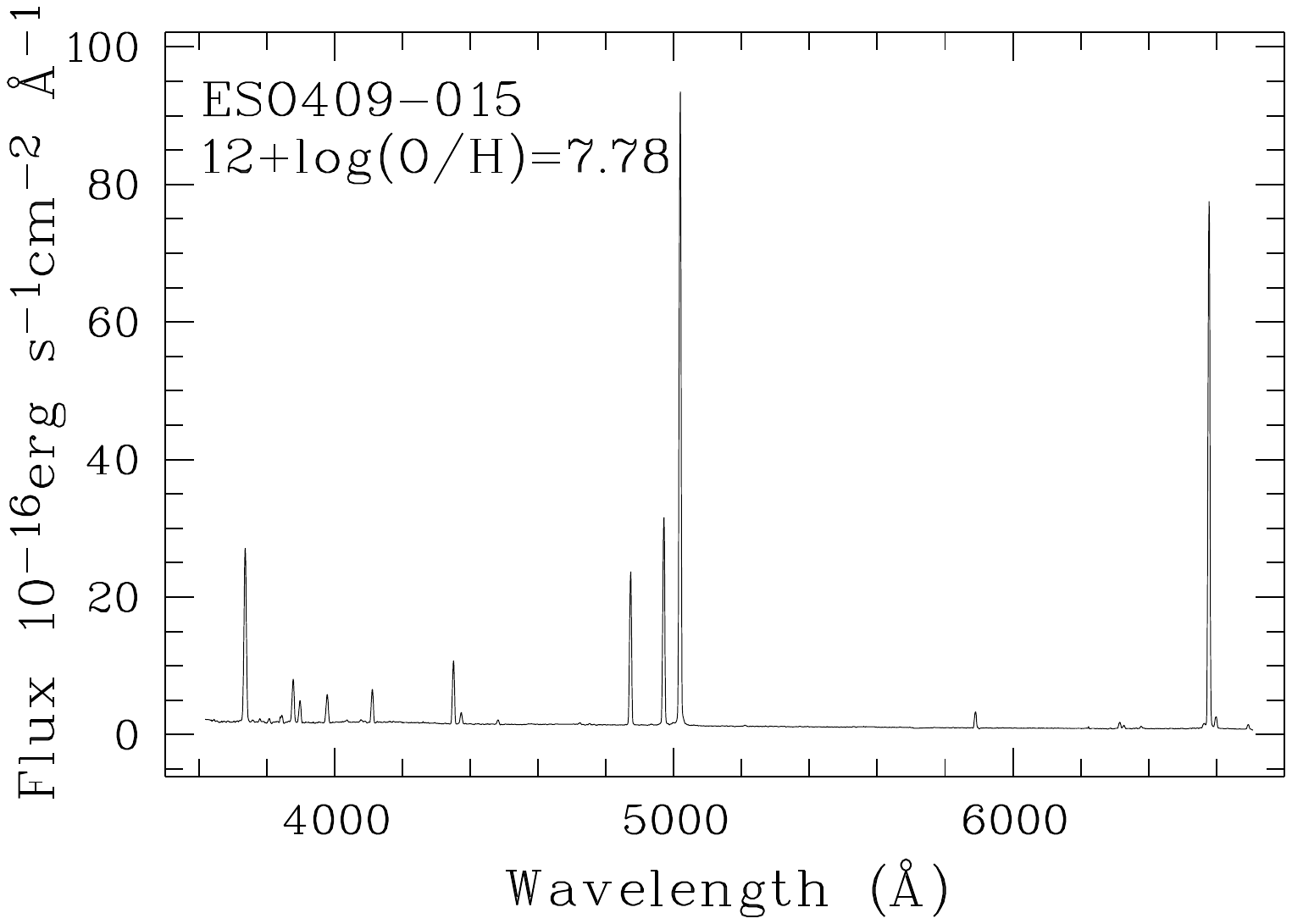}
\includegraphics[width=4.0cm,angle=-90,clip=]{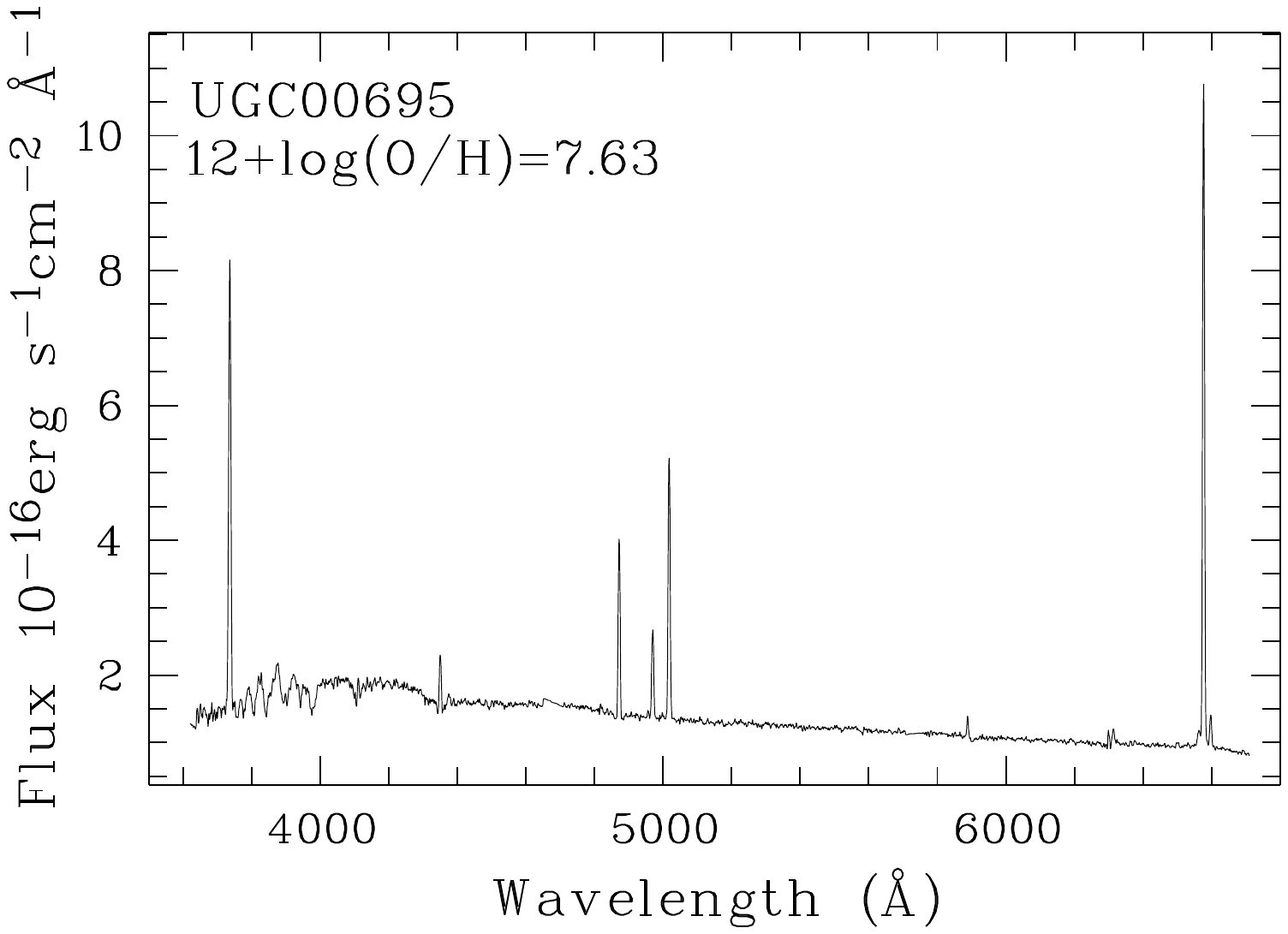}
\includegraphics[width=4.0cm,angle=-90,clip=]{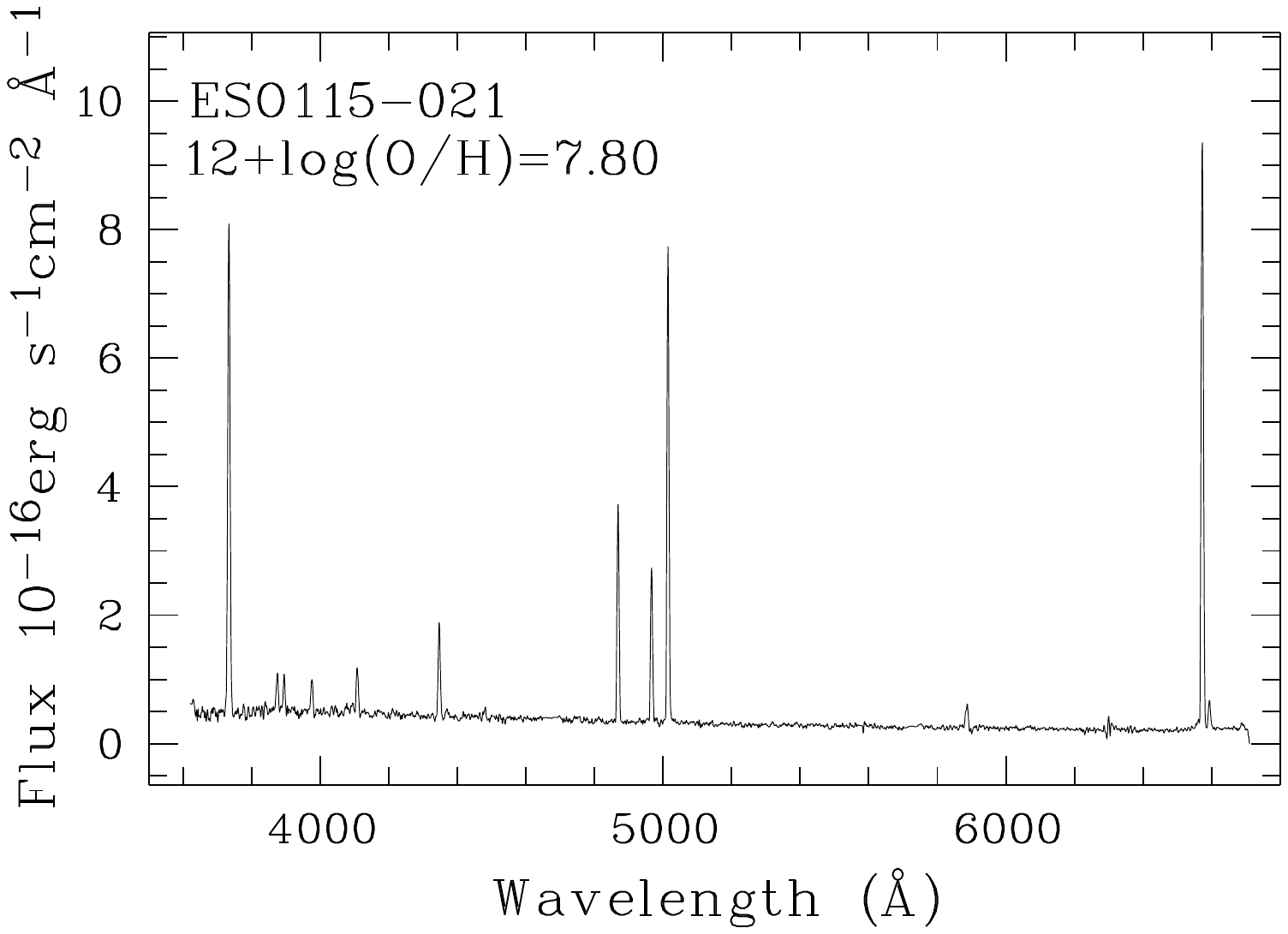}
\includegraphics[width=4.0cm,angle=-90,clip=]{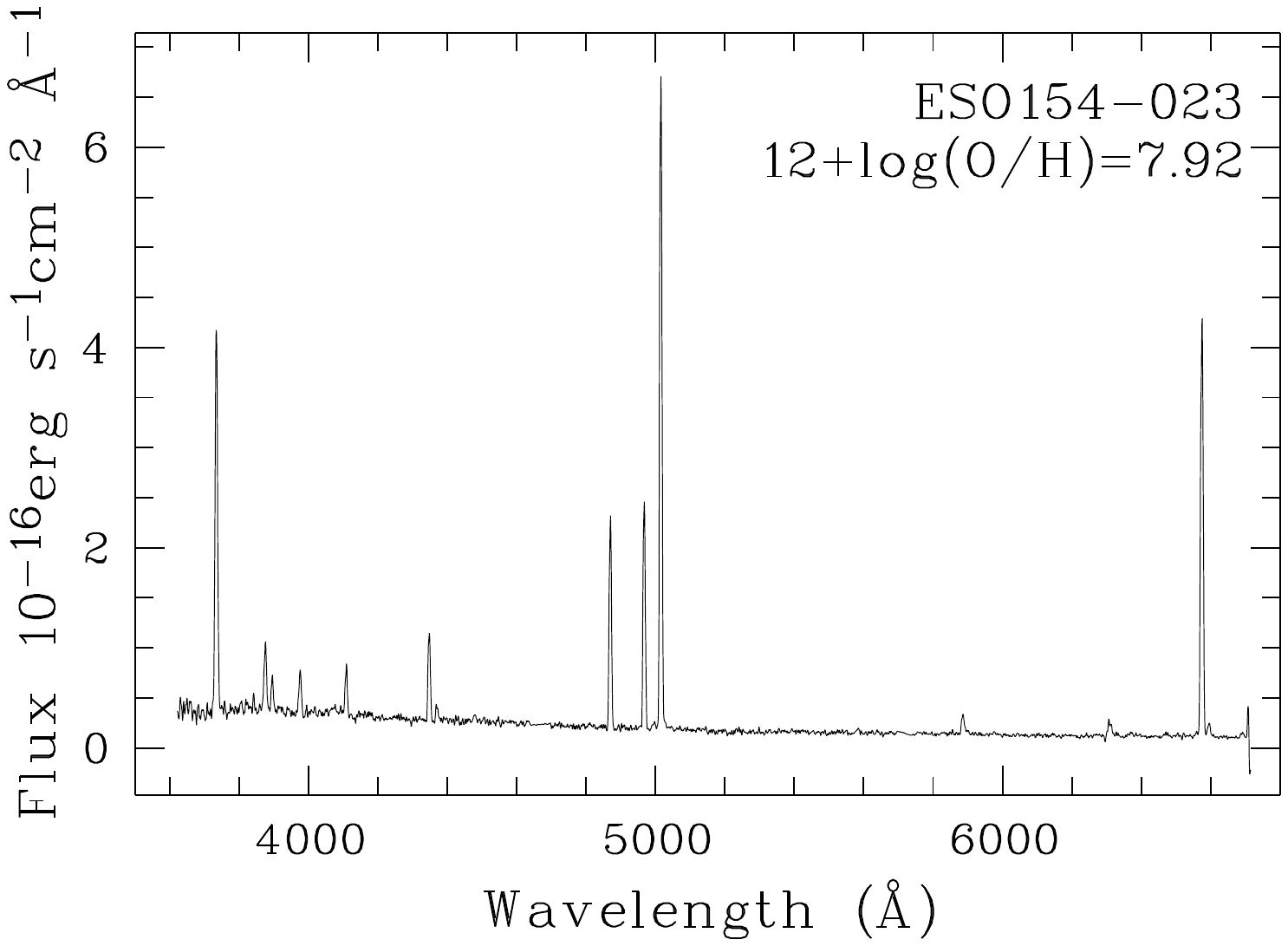}
\includegraphics[width=4.0cm,angle=-90,clip=]{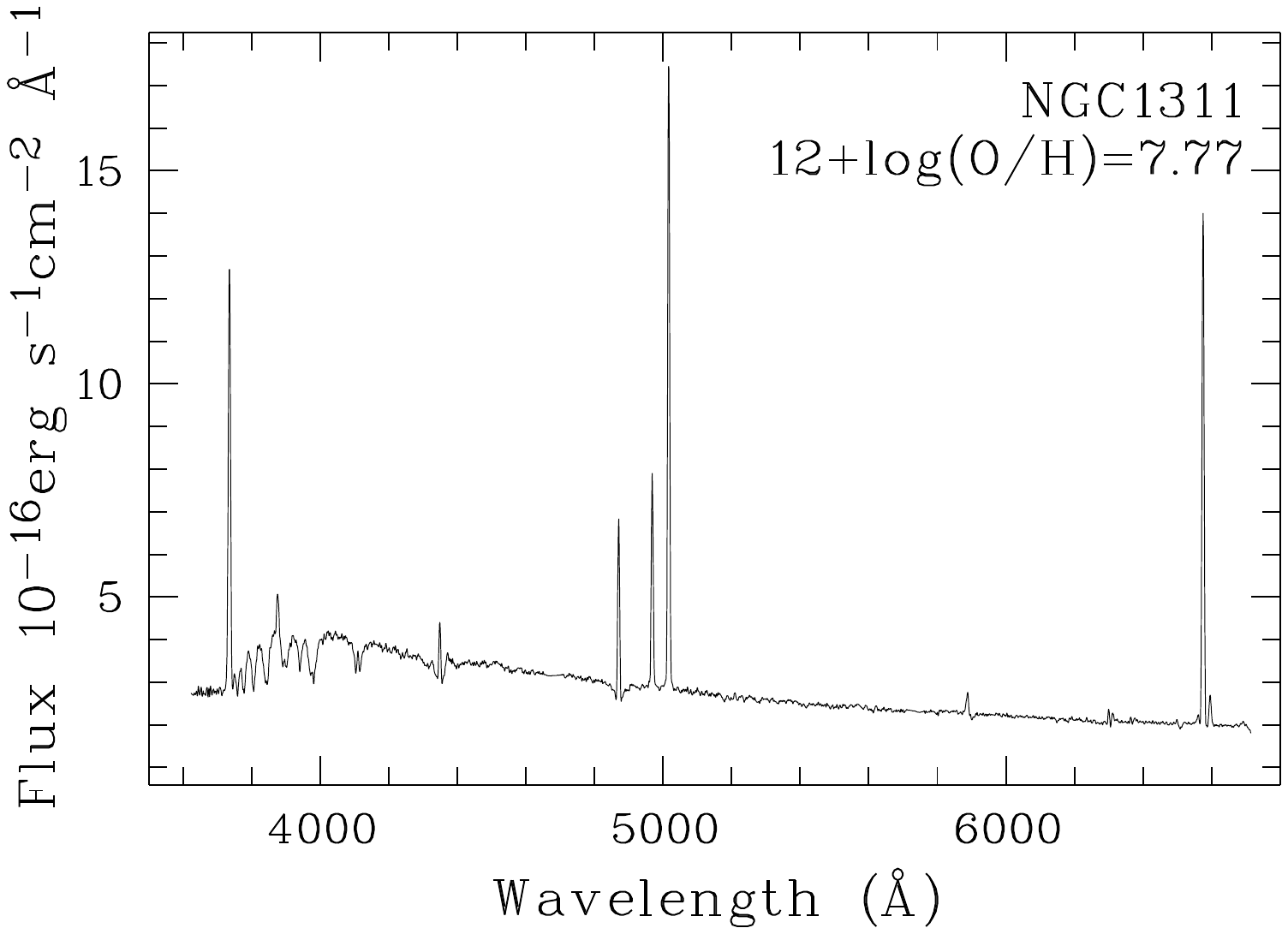}
\includegraphics[width=4.0cm,angle=-90,clip=]{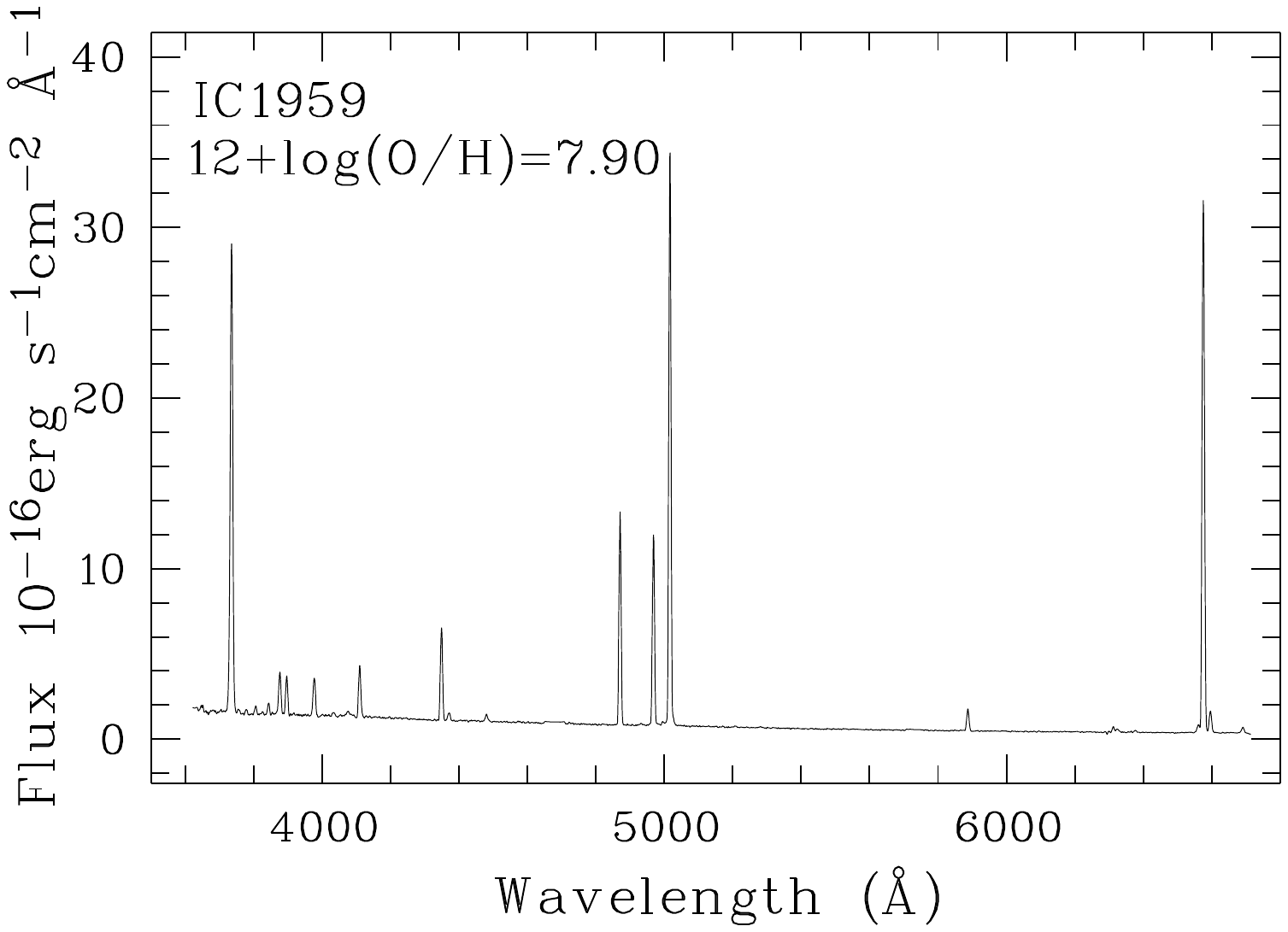}
\includegraphics[width=4.0cm,angle=-90,clip=]{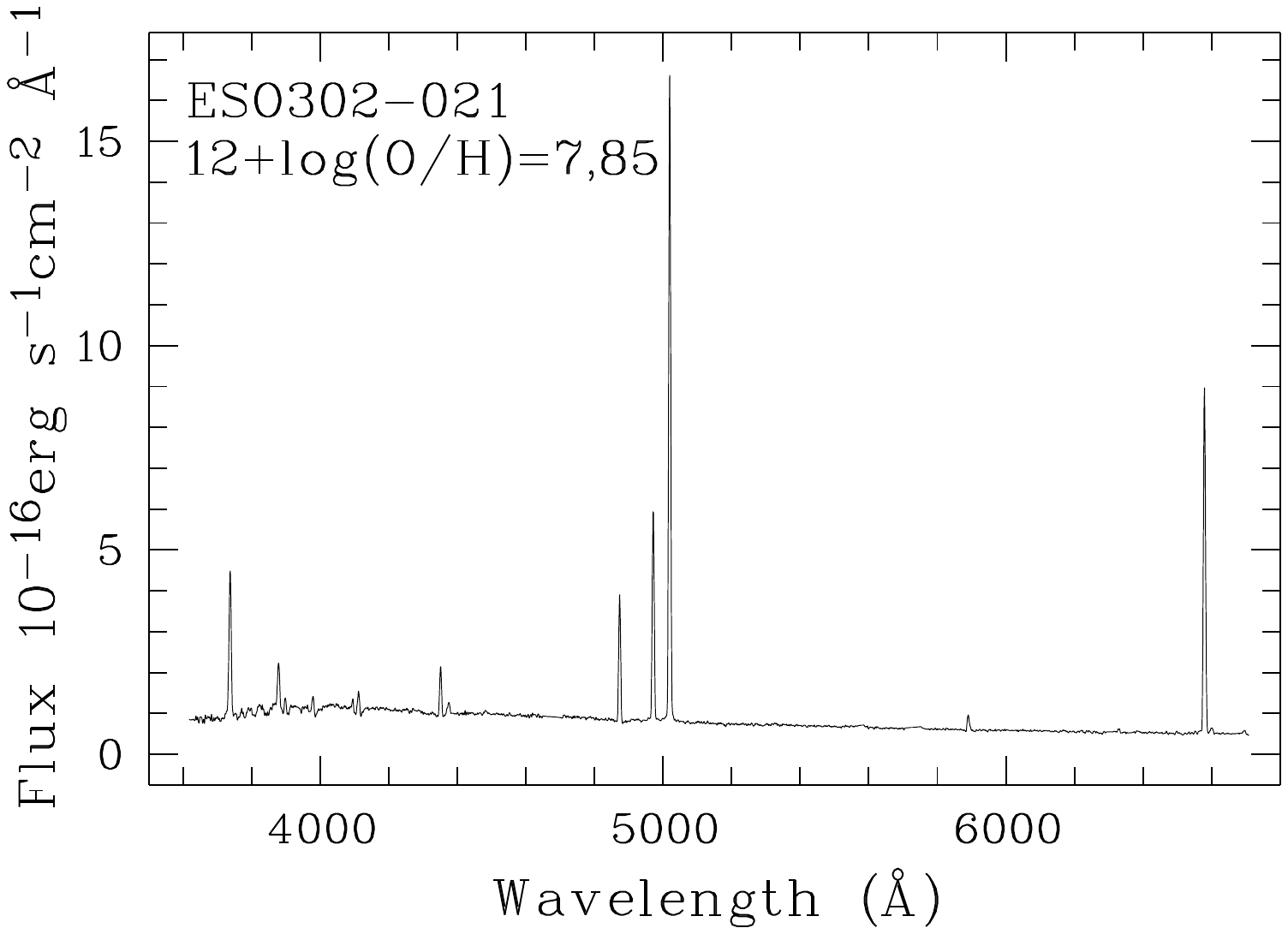}
\includegraphics[width=4.0cm,angle=-90,clip=]{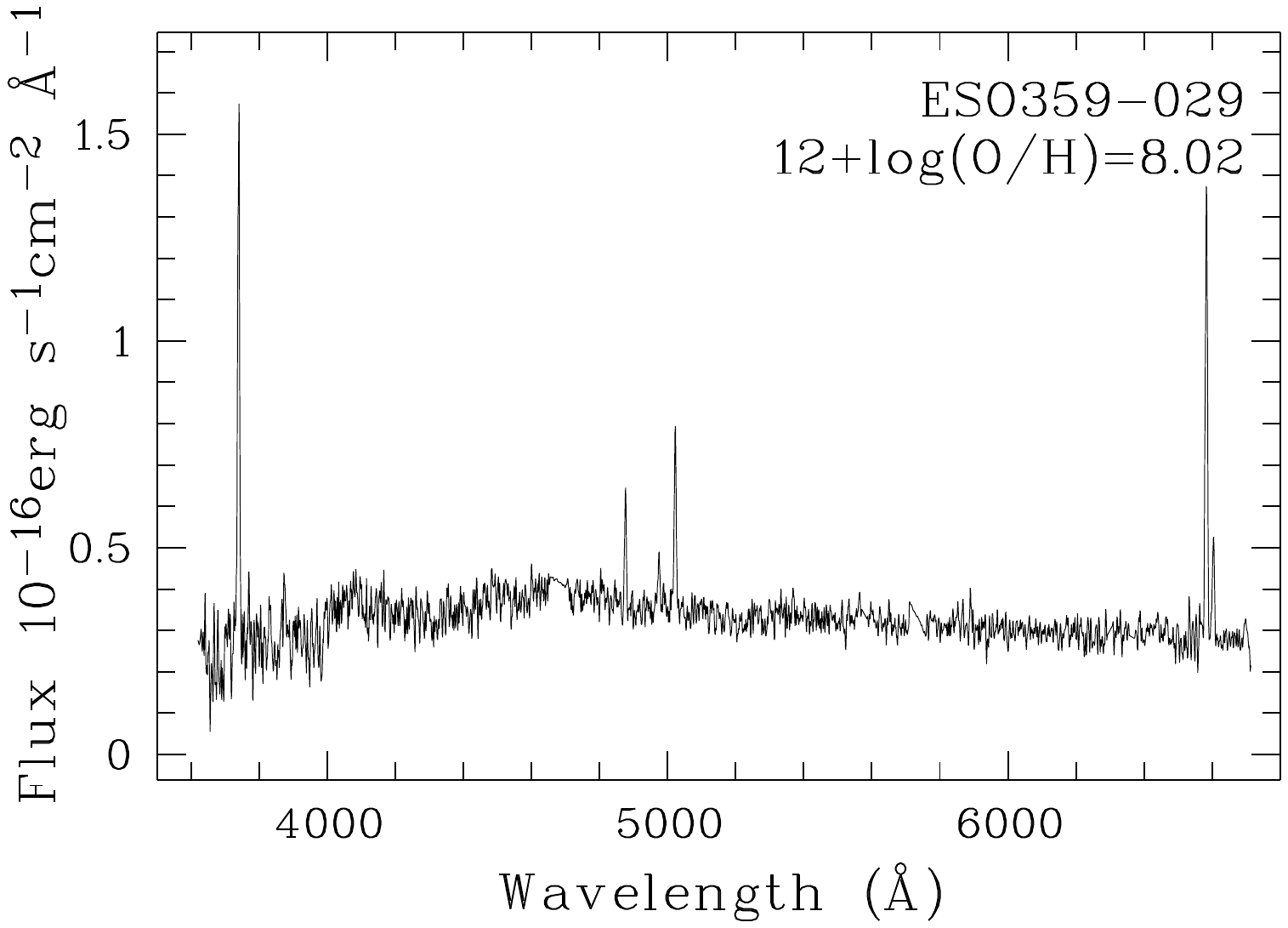}
\includegraphics[width=4.0cm,angle=-90,clip=]{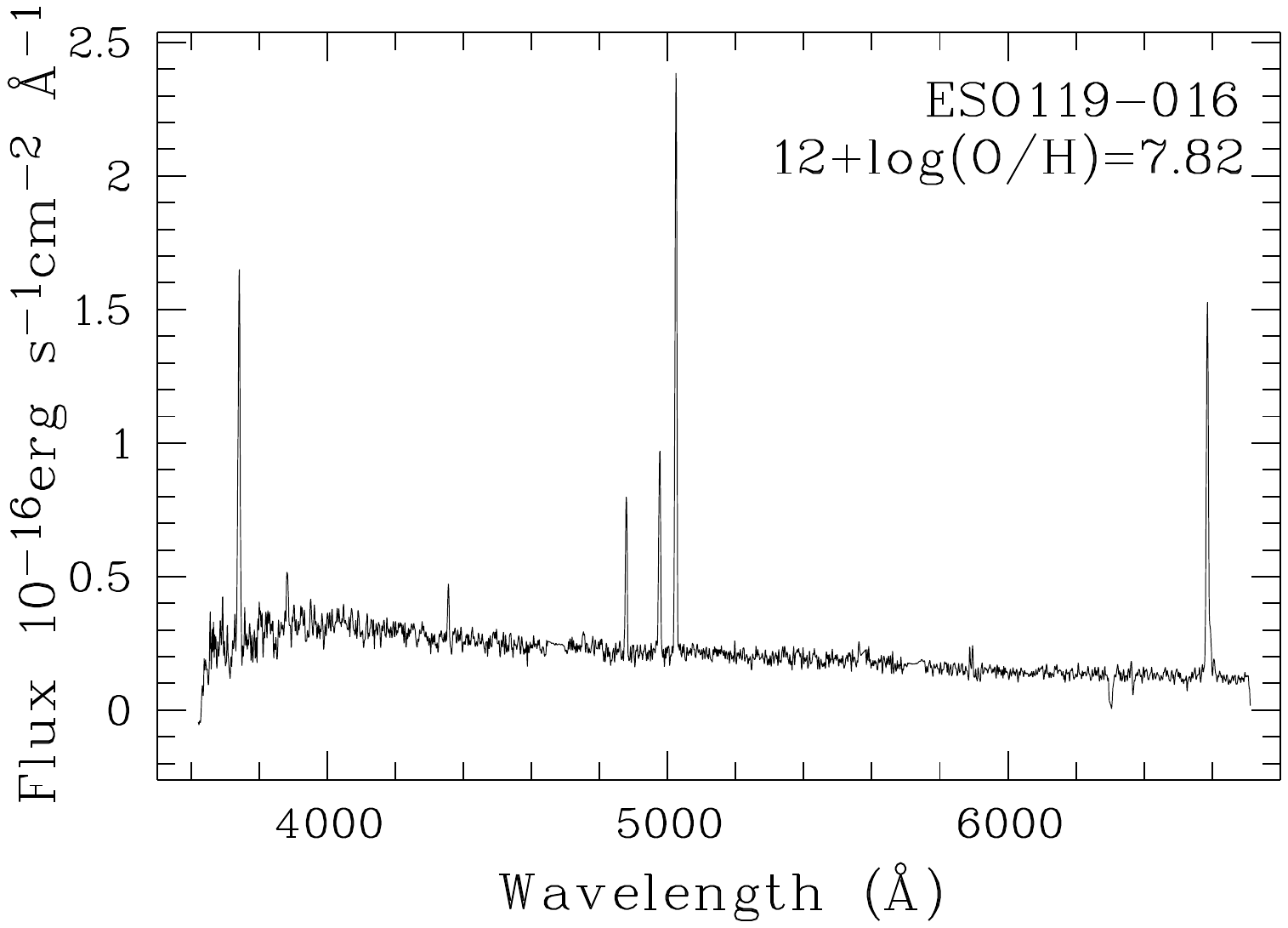}
\includegraphics[width=4.0cm,angle=-90,clip=]{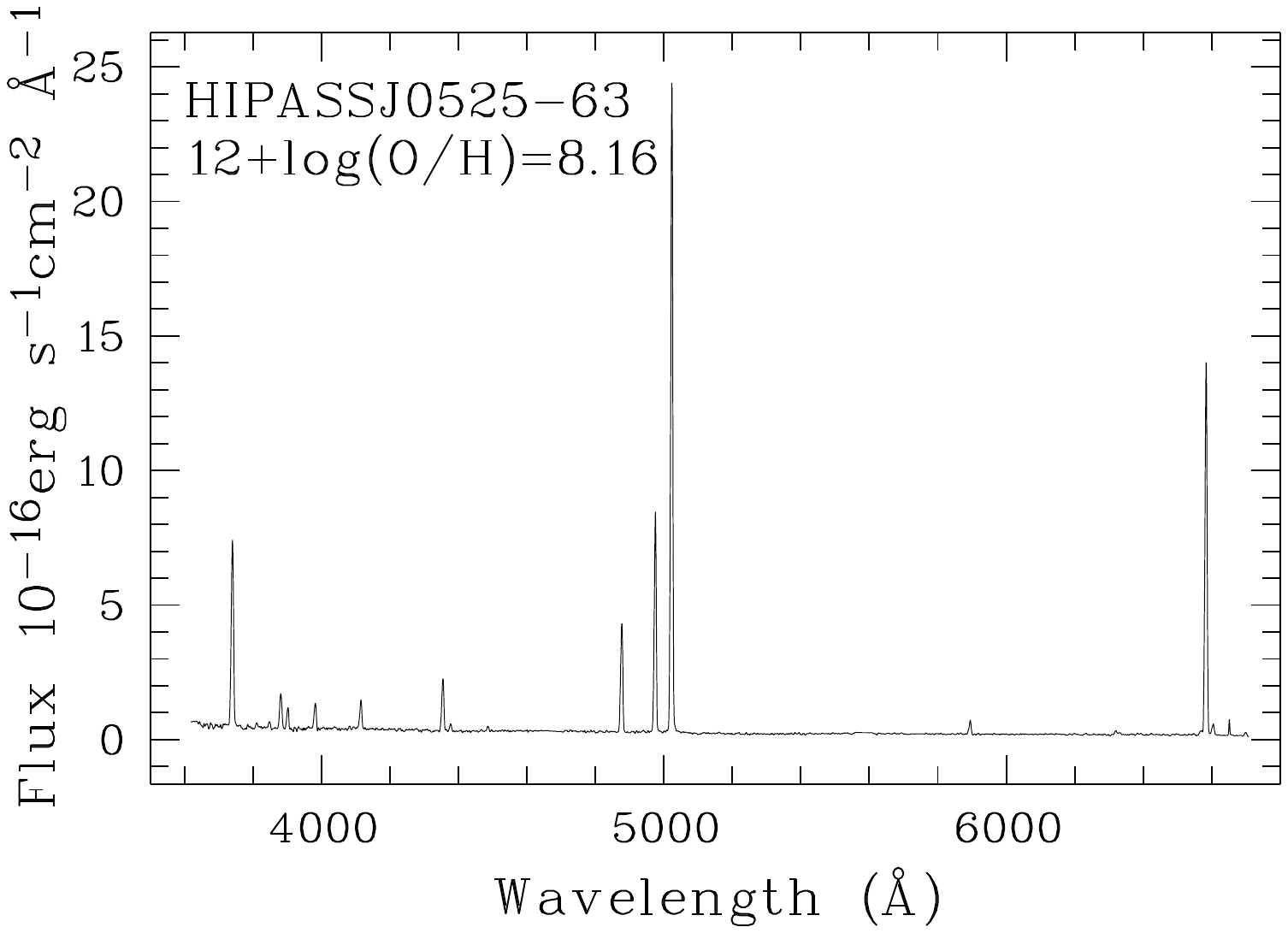}
\includegraphics[width=4.0cm,angle=-90,clip=]{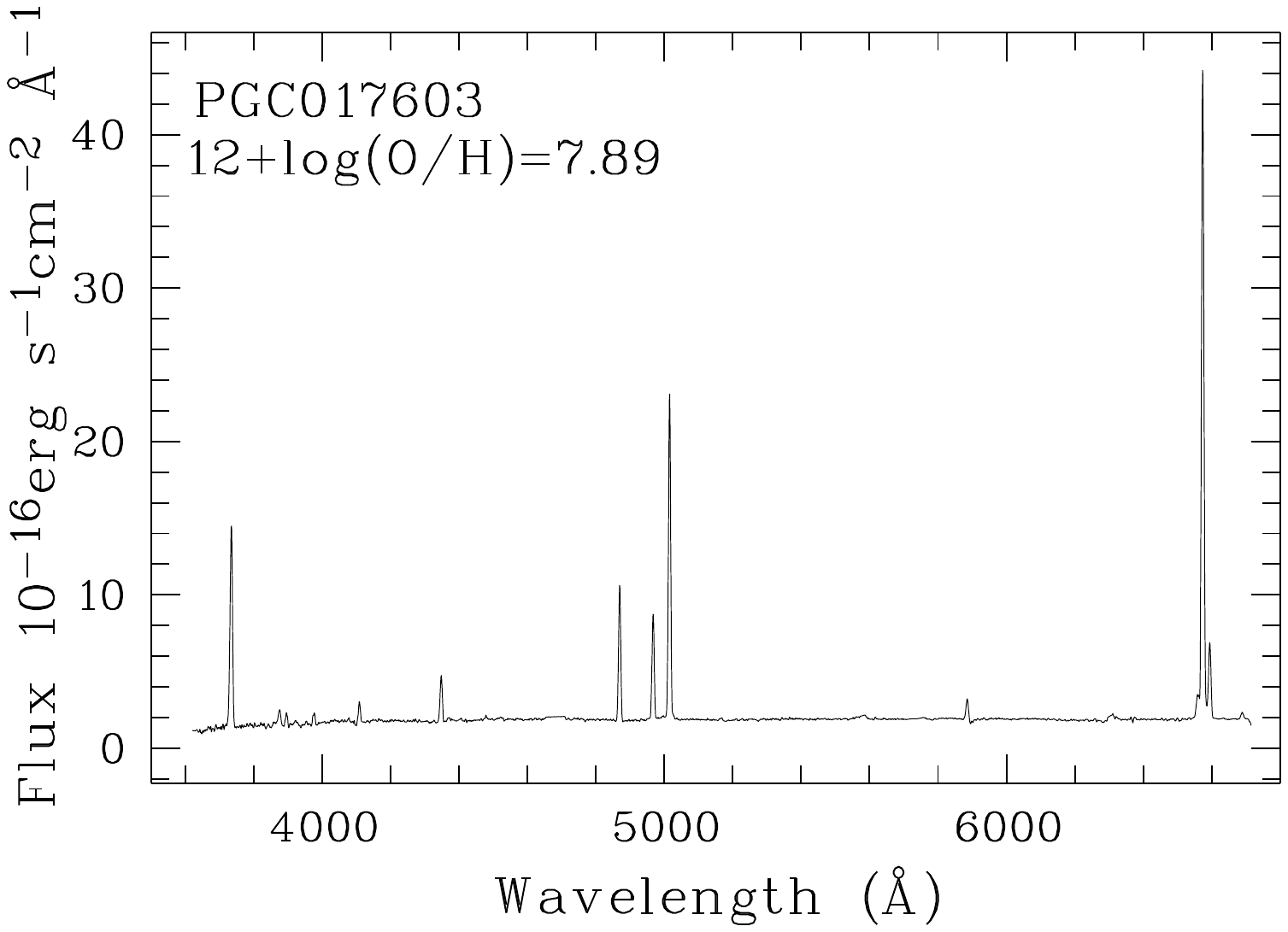}
\includegraphics[width=4.0cm,angle=-90,clip=]{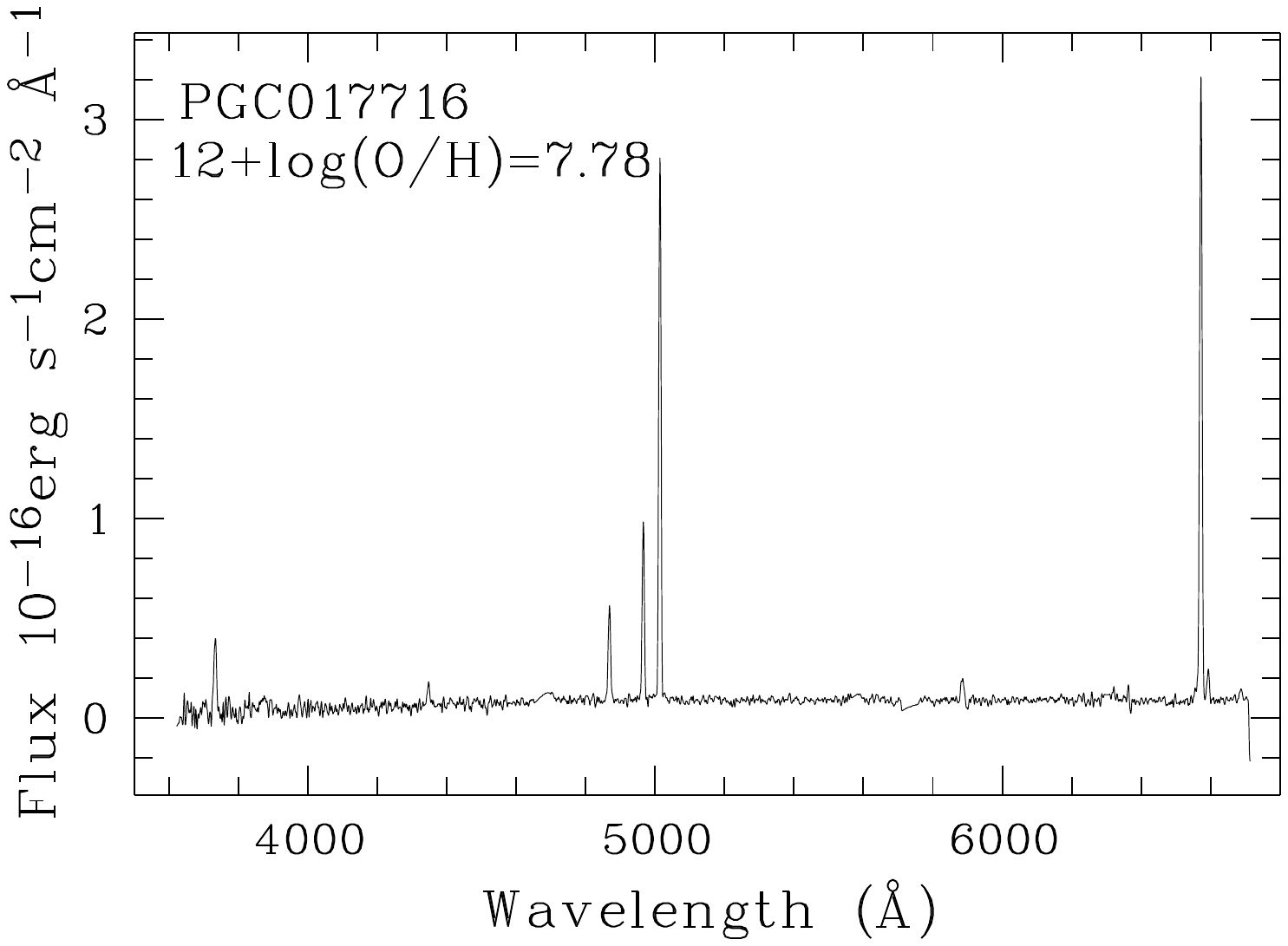}
\includegraphics[width=4.0cm,angle=-90,clip=]{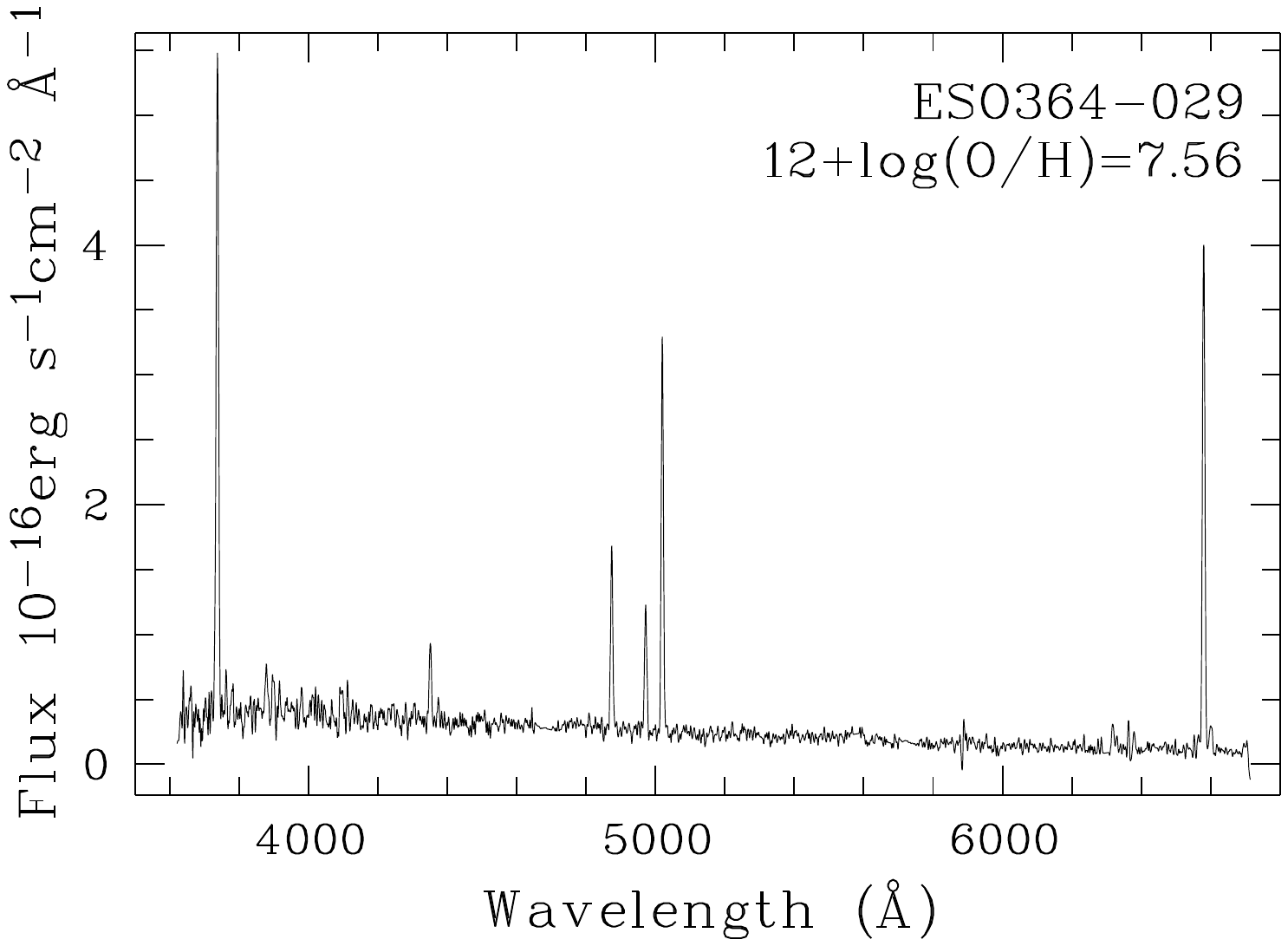}
\includegraphics[width=4.0cm,angle=-90,clip=]{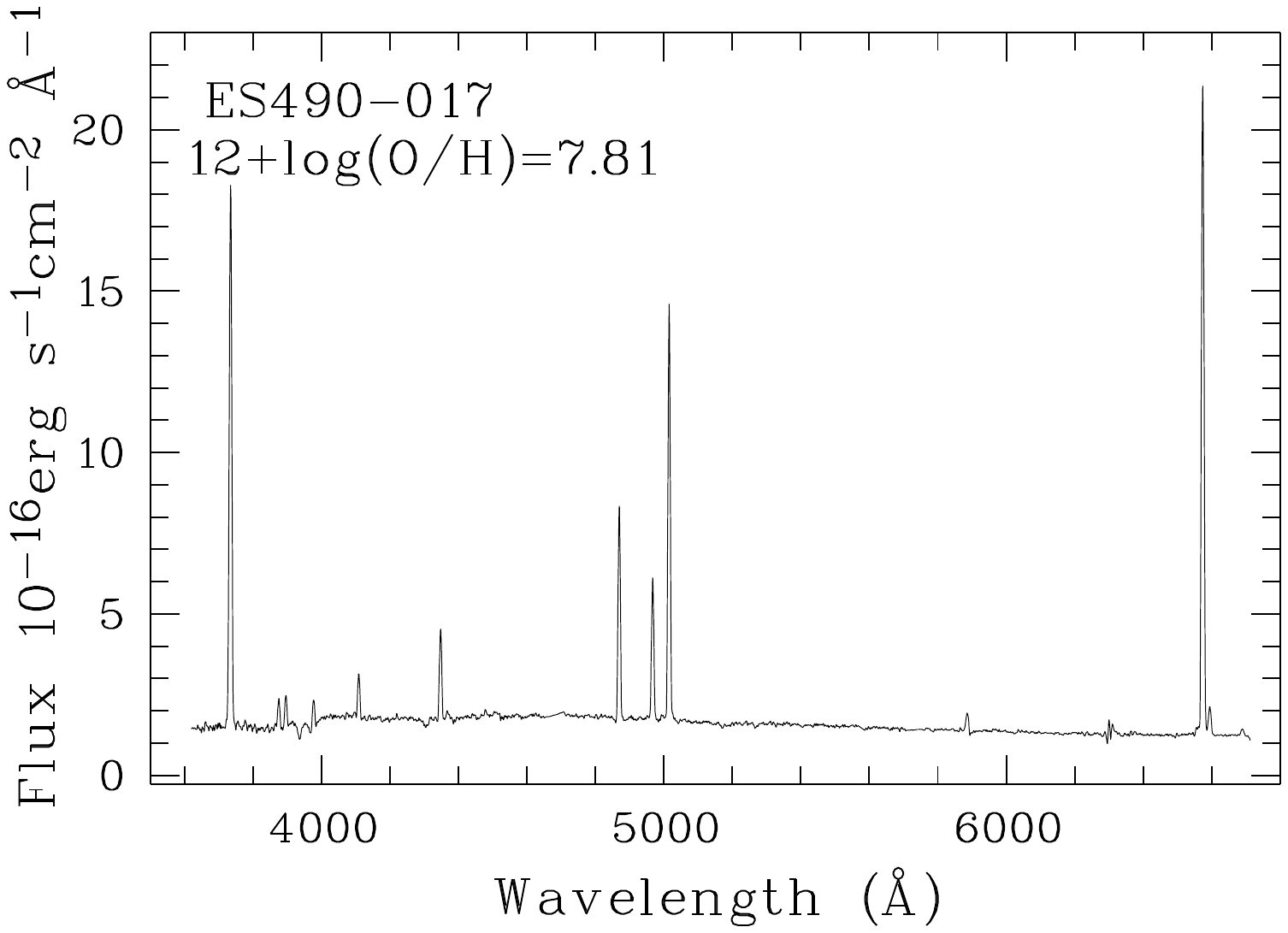}
\includegraphics[width=4.0cm,angle=-90,clip=]{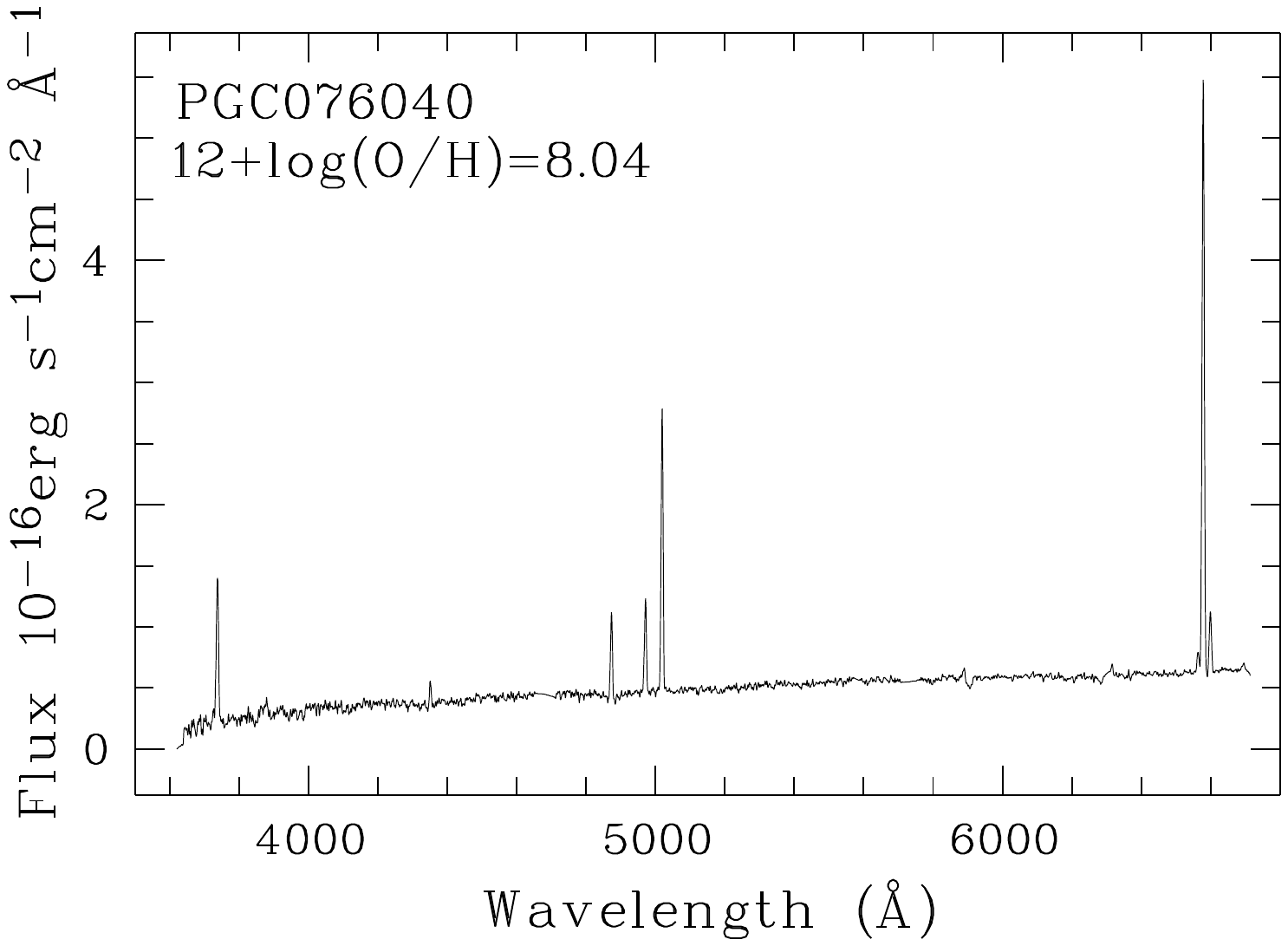}
\caption{SALT 1D spectra of the nearby void galaxies.
The galaxy name and derived value of 12+$\log$(O/H) are shown at the top of each box.
See the text for discussion of individual objects.
}
\label{fig:SALT_1Dp1}
\end{figure*}

\begin{figure*}
\includegraphics[width=4.0cm,angle=-90,clip=]{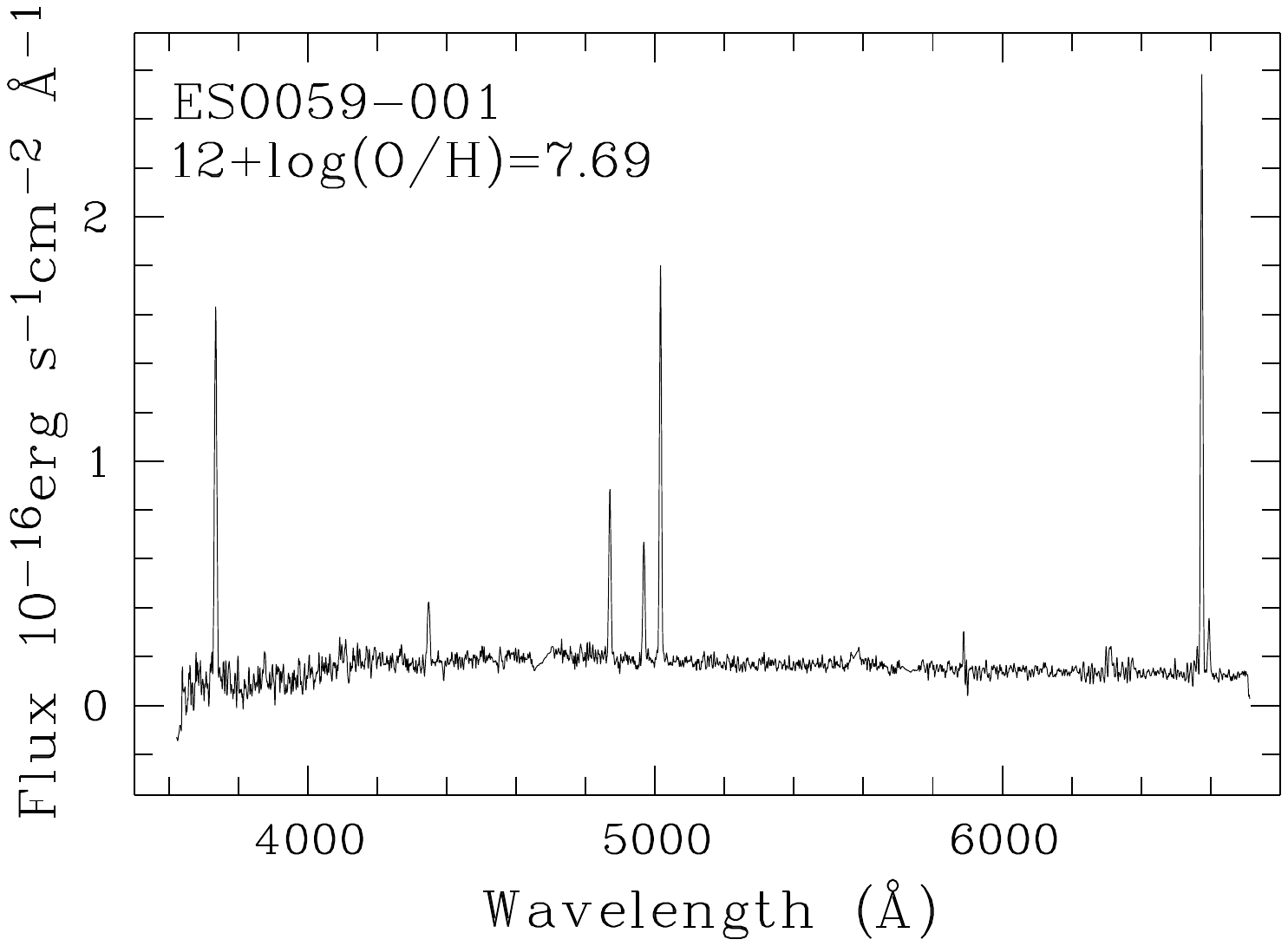}
\includegraphics[width=4.0cm,angle=-90,clip=]{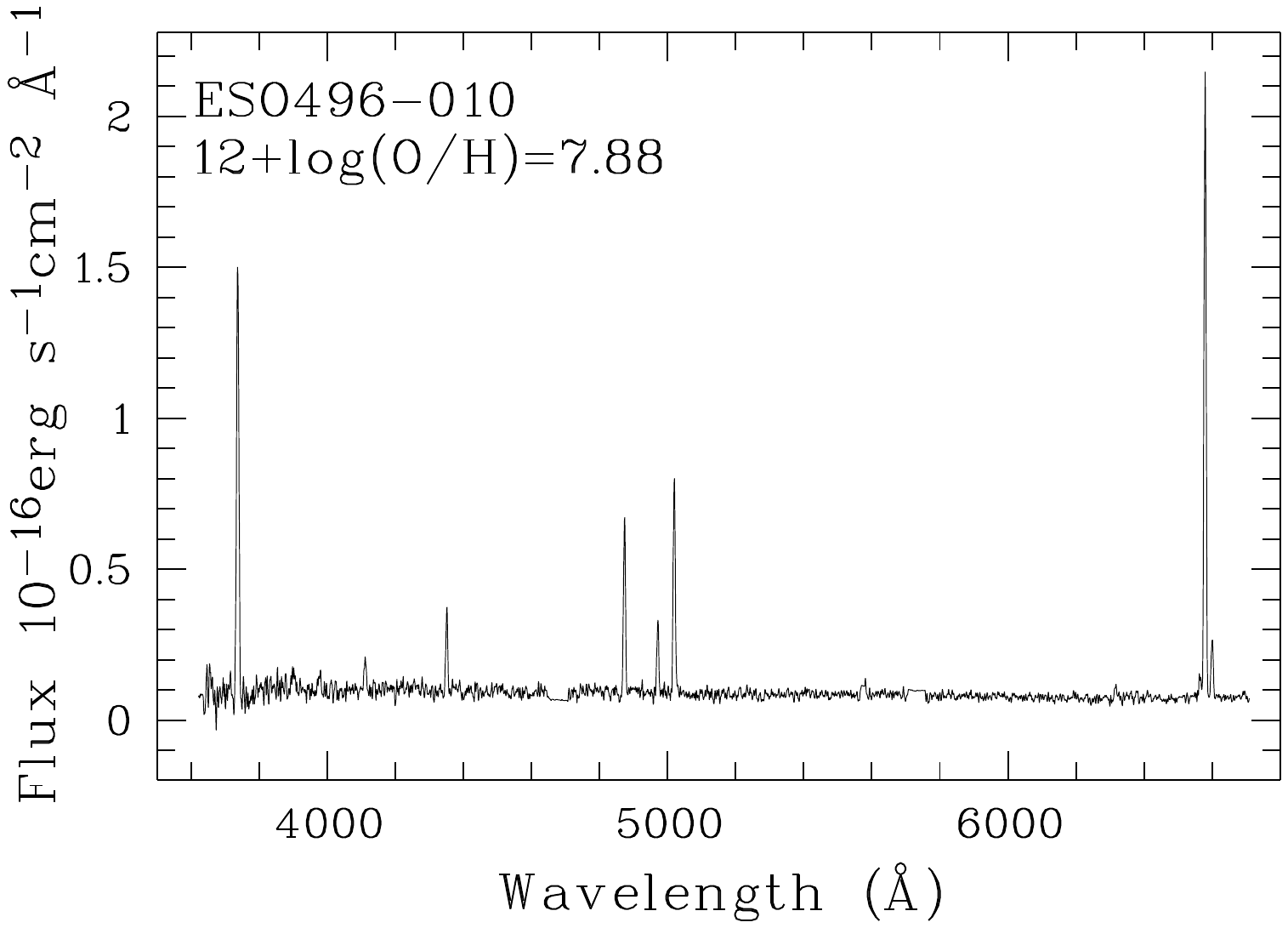}
\includegraphics[width=4.0cm,angle=-90,clip=]{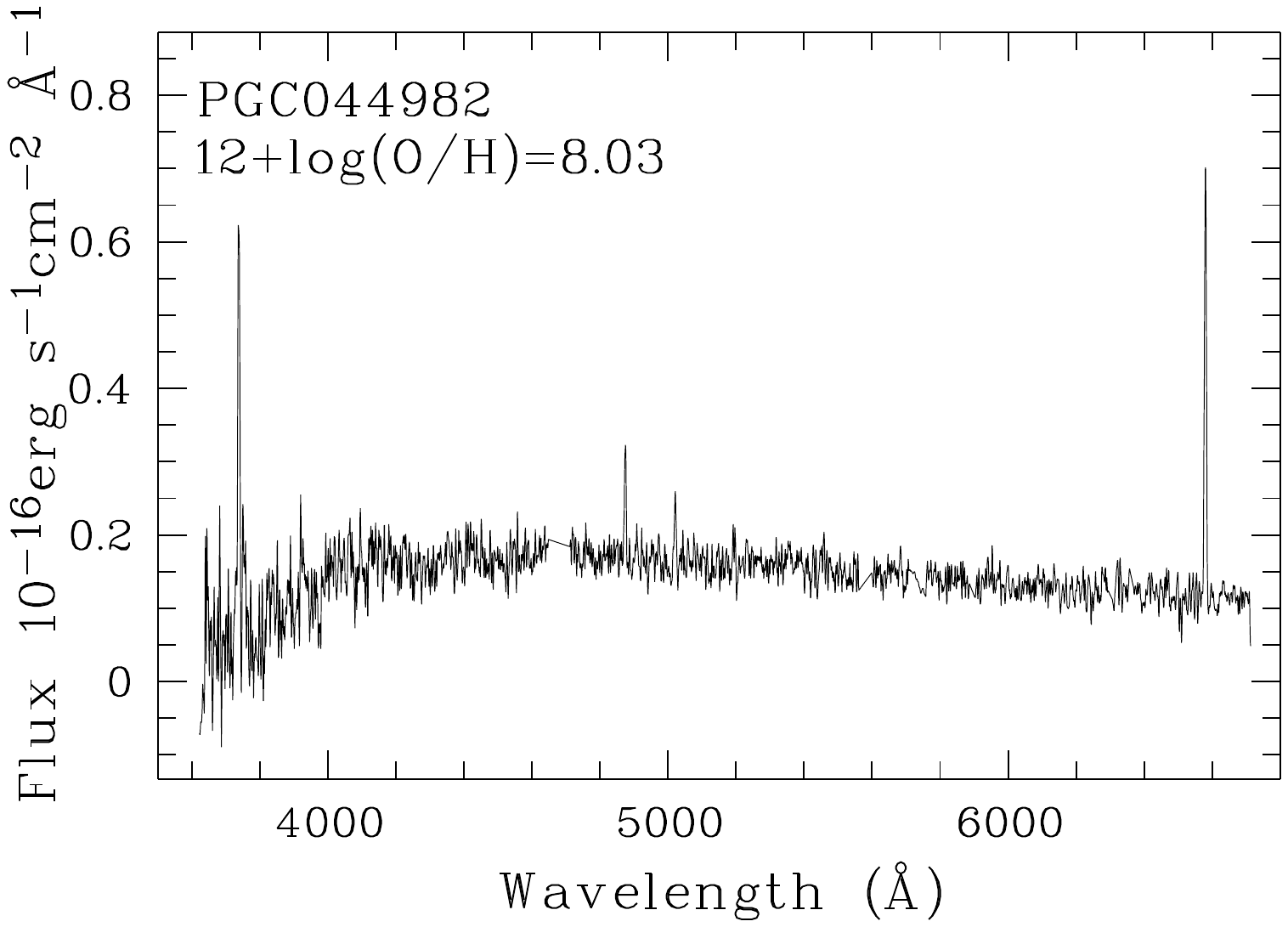}
\includegraphics[width=4.0cm,angle=-90,clip=]{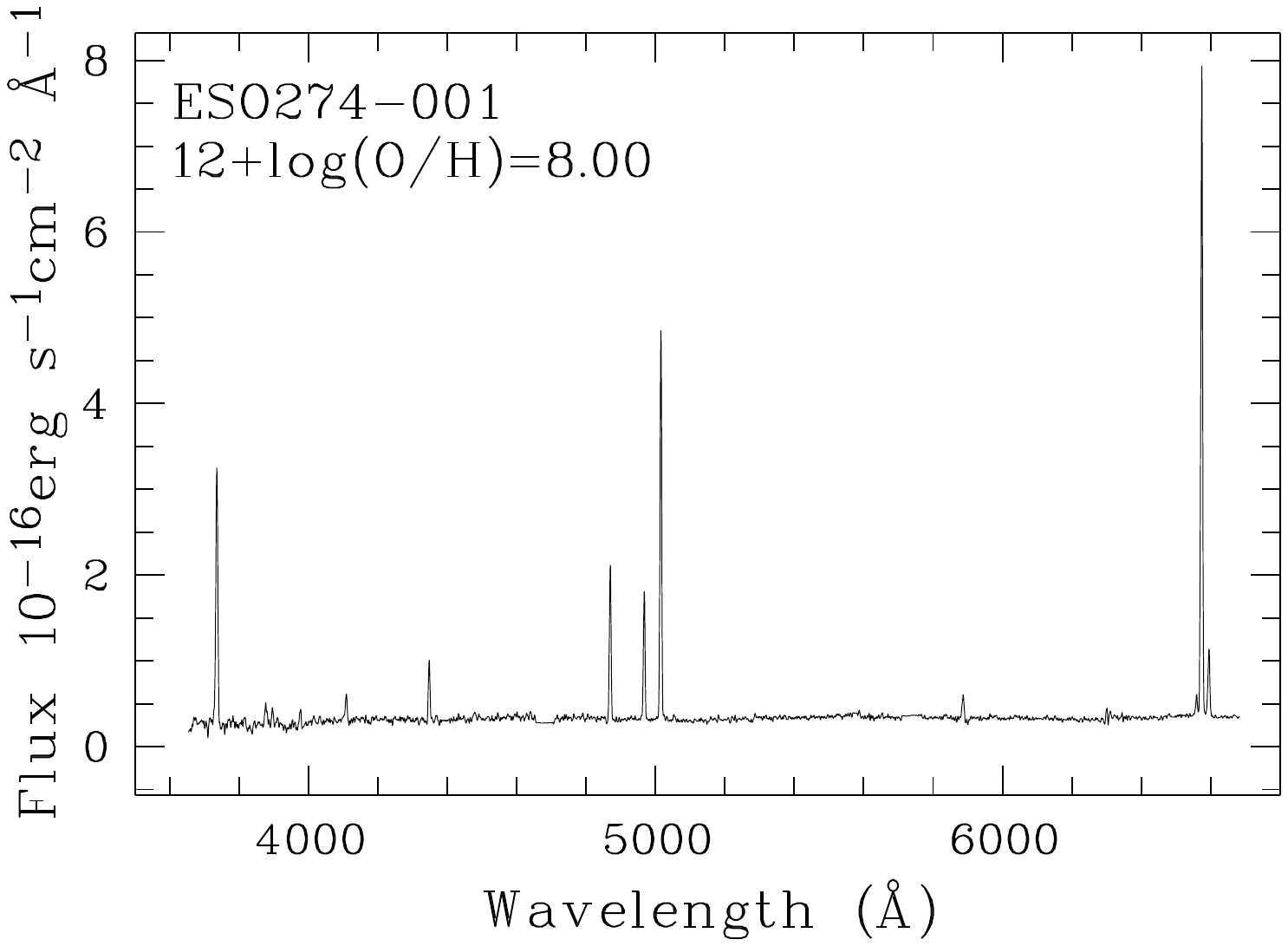}
\includegraphics[width=4.0cm,angle=-90,clip=]{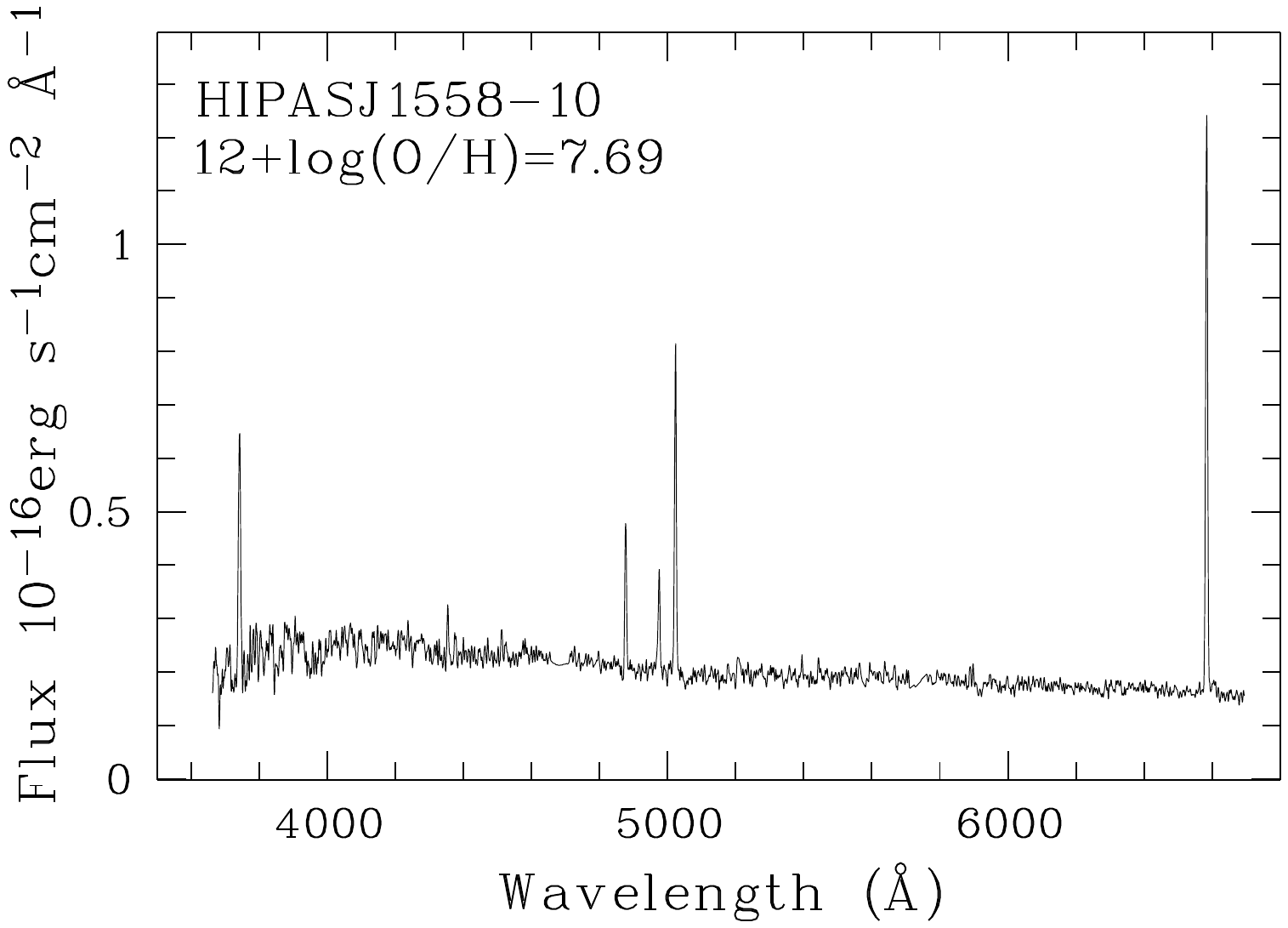}
\includegraphics[width=4.0cm,angle=-90,clip=]{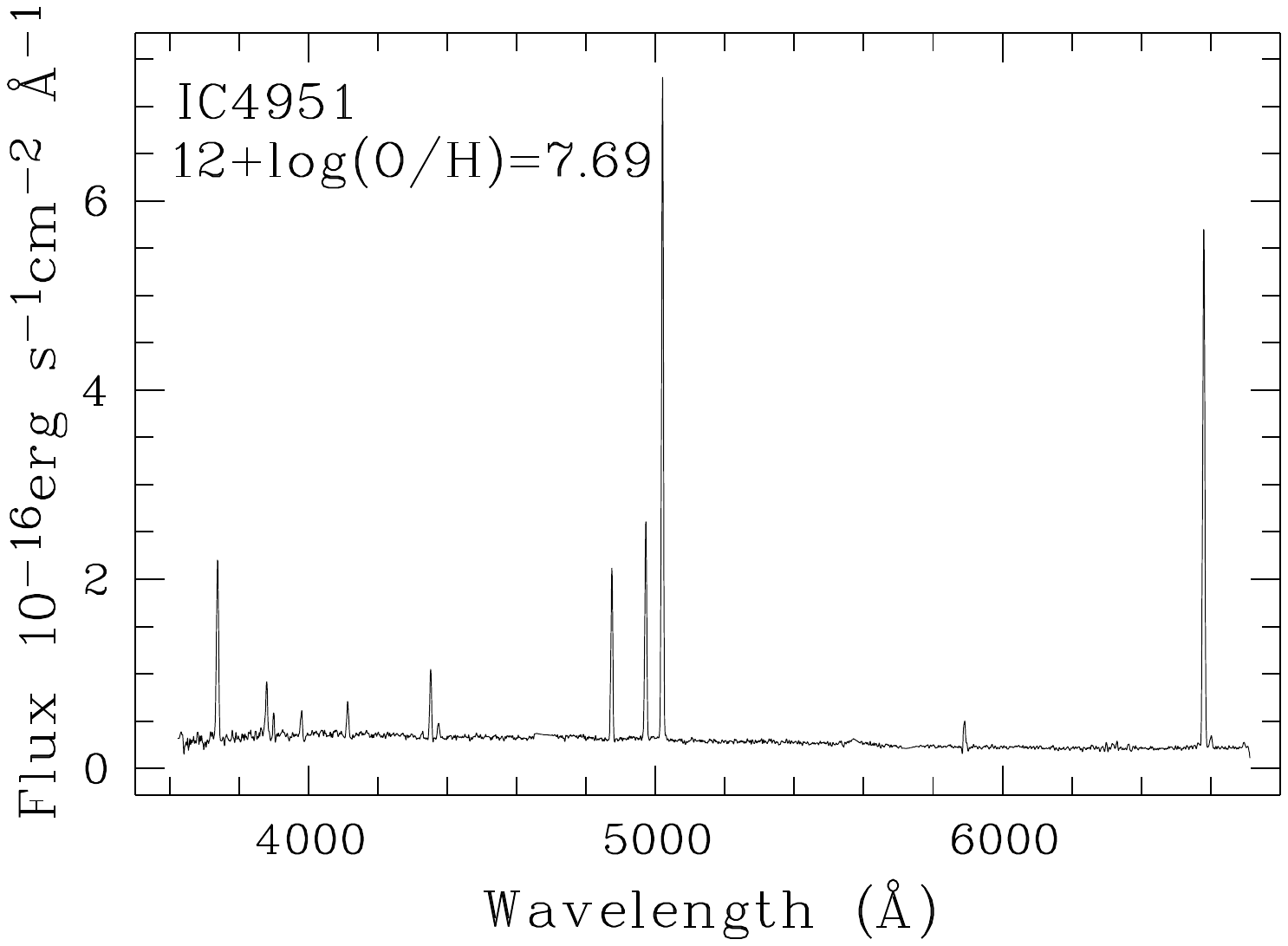}
\includegraphics[width=4.0cm,angle=-90,clip=]{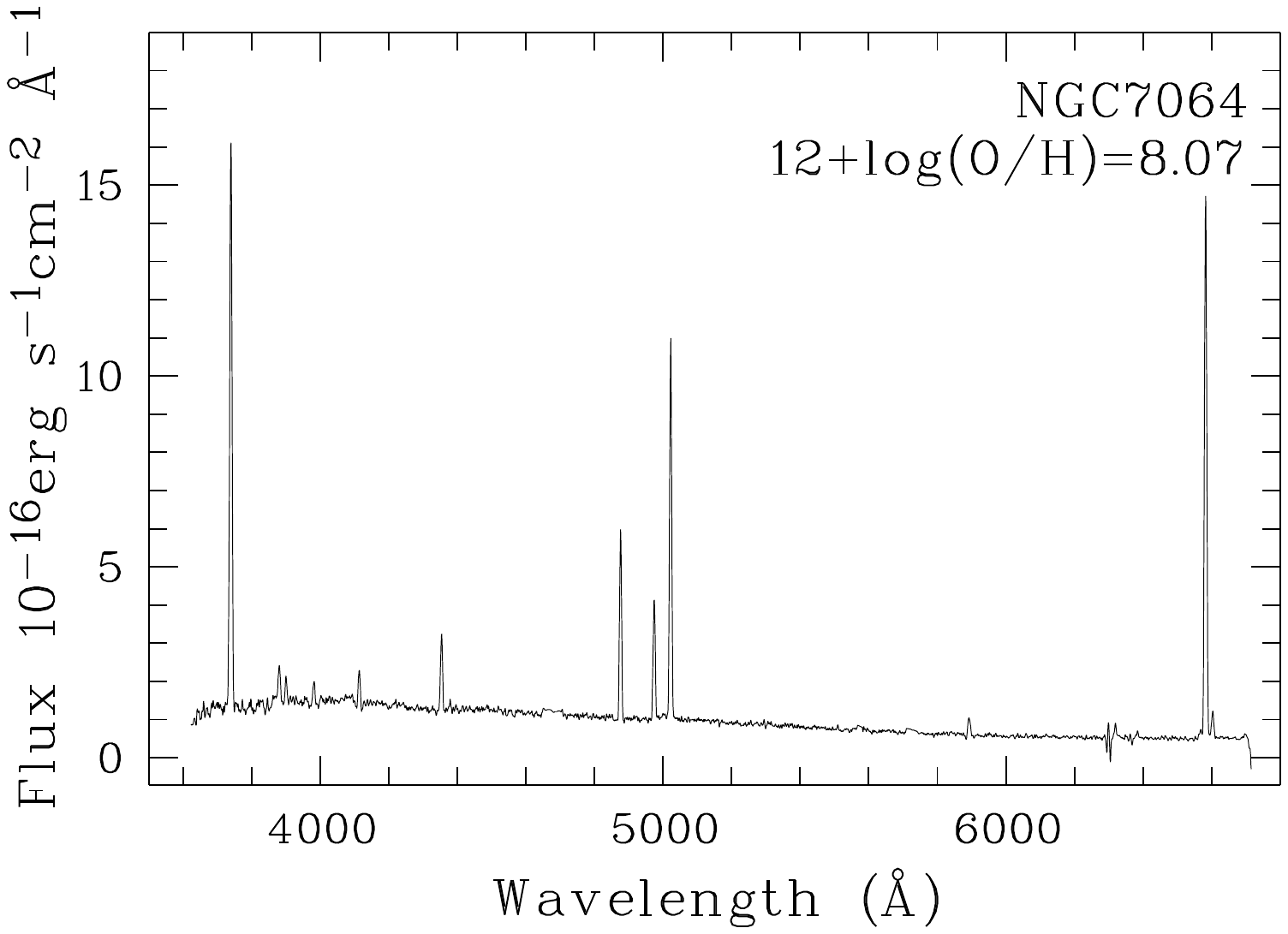}
\includegraphics[width=4.0cm,angle=-90,clip=]{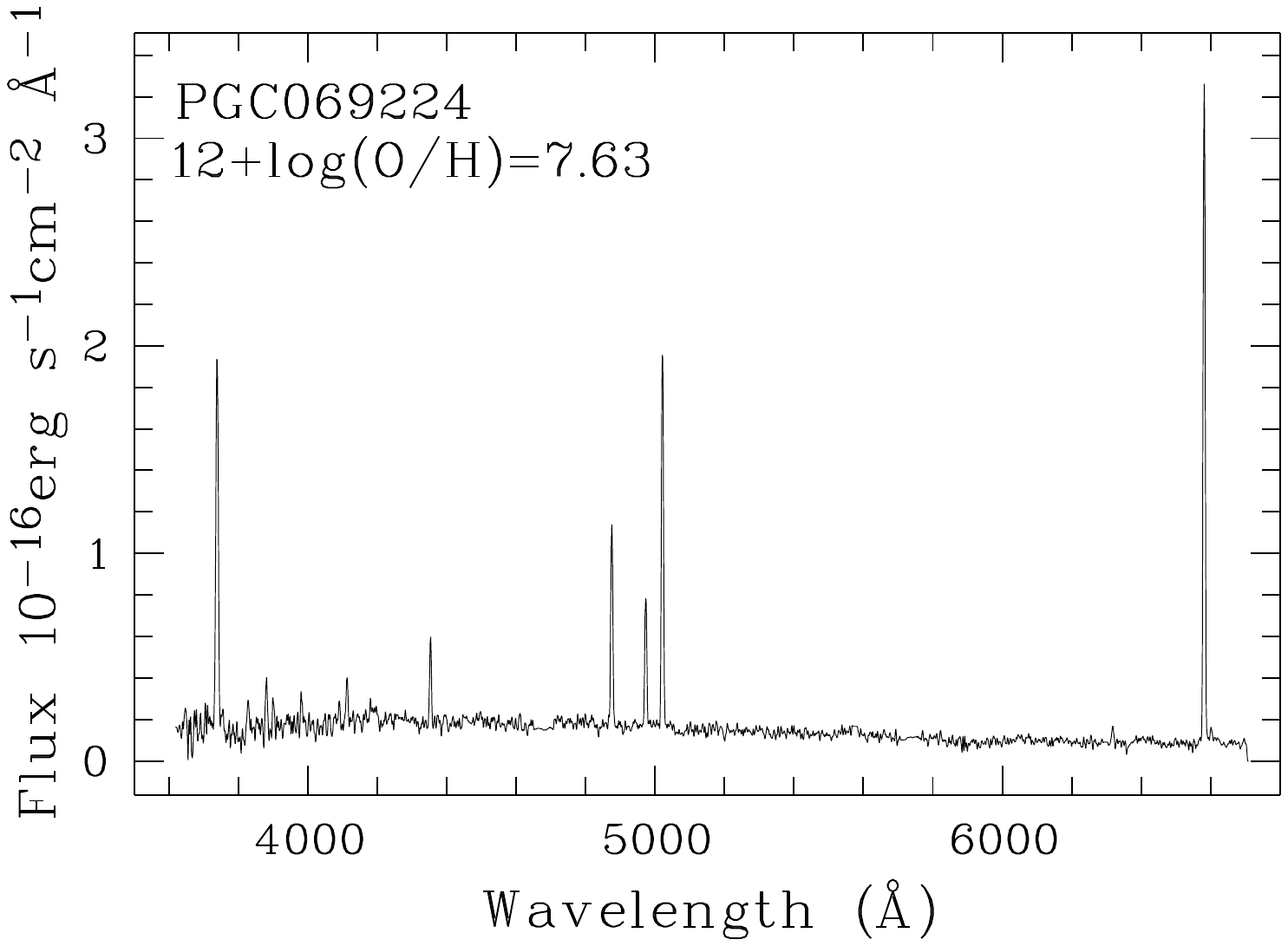}
\includegraphics[width=4.0cm,angle=-90,clip=]{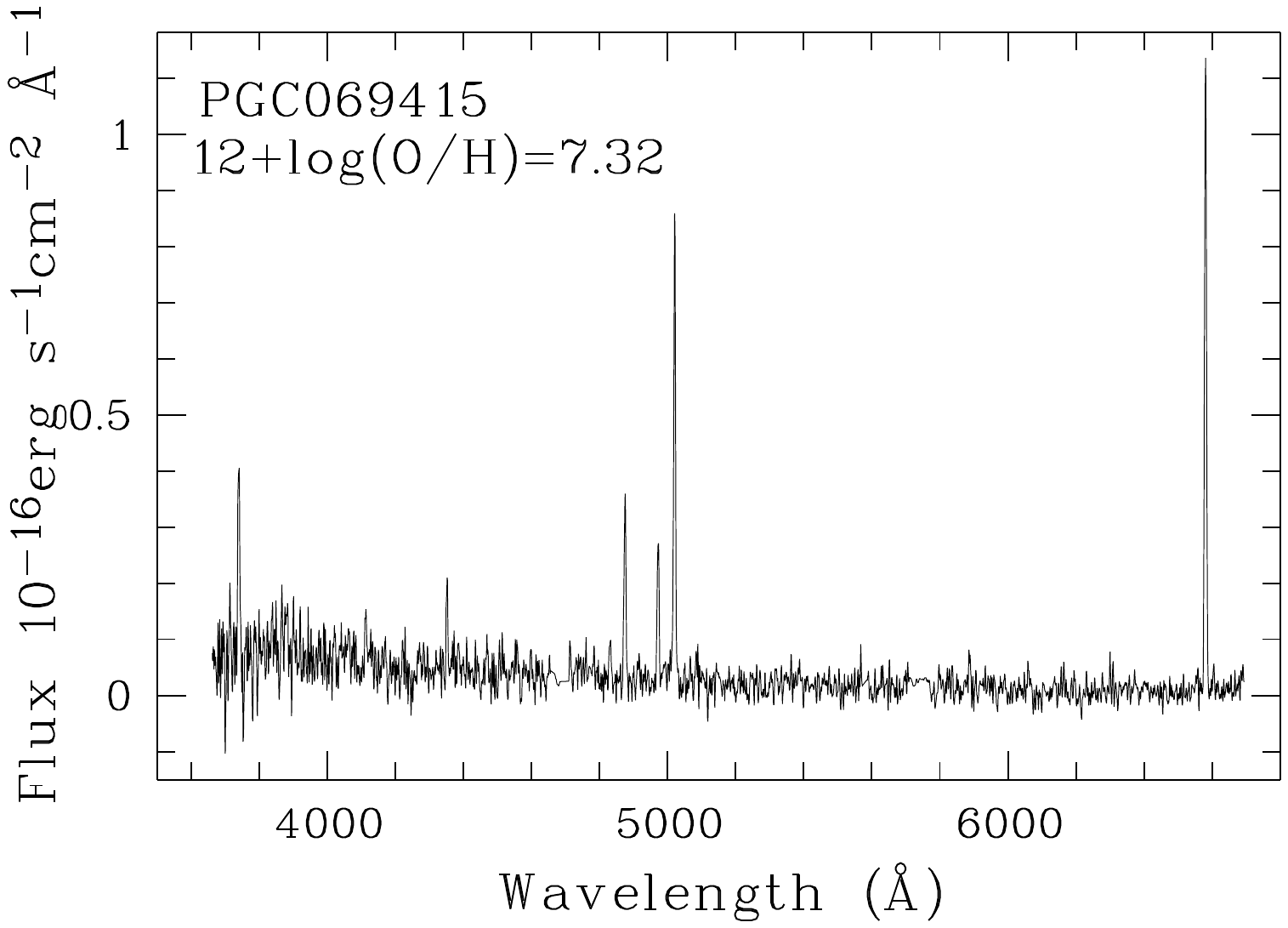}
\includegraphics[width=4.0cm,angle=-90,clip=]{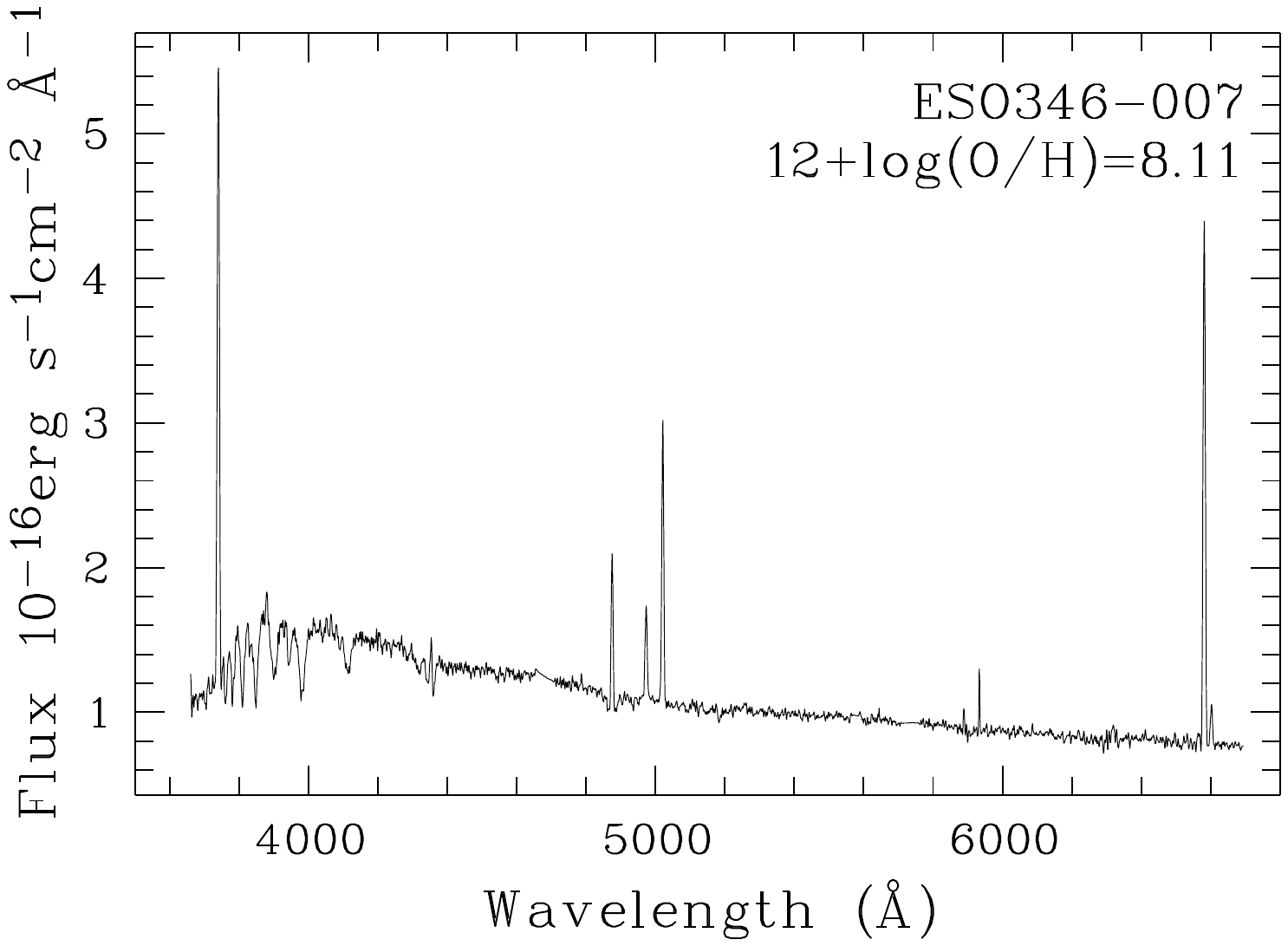}
\includegraphics[width=4.0cm,angle=-90,clip=]{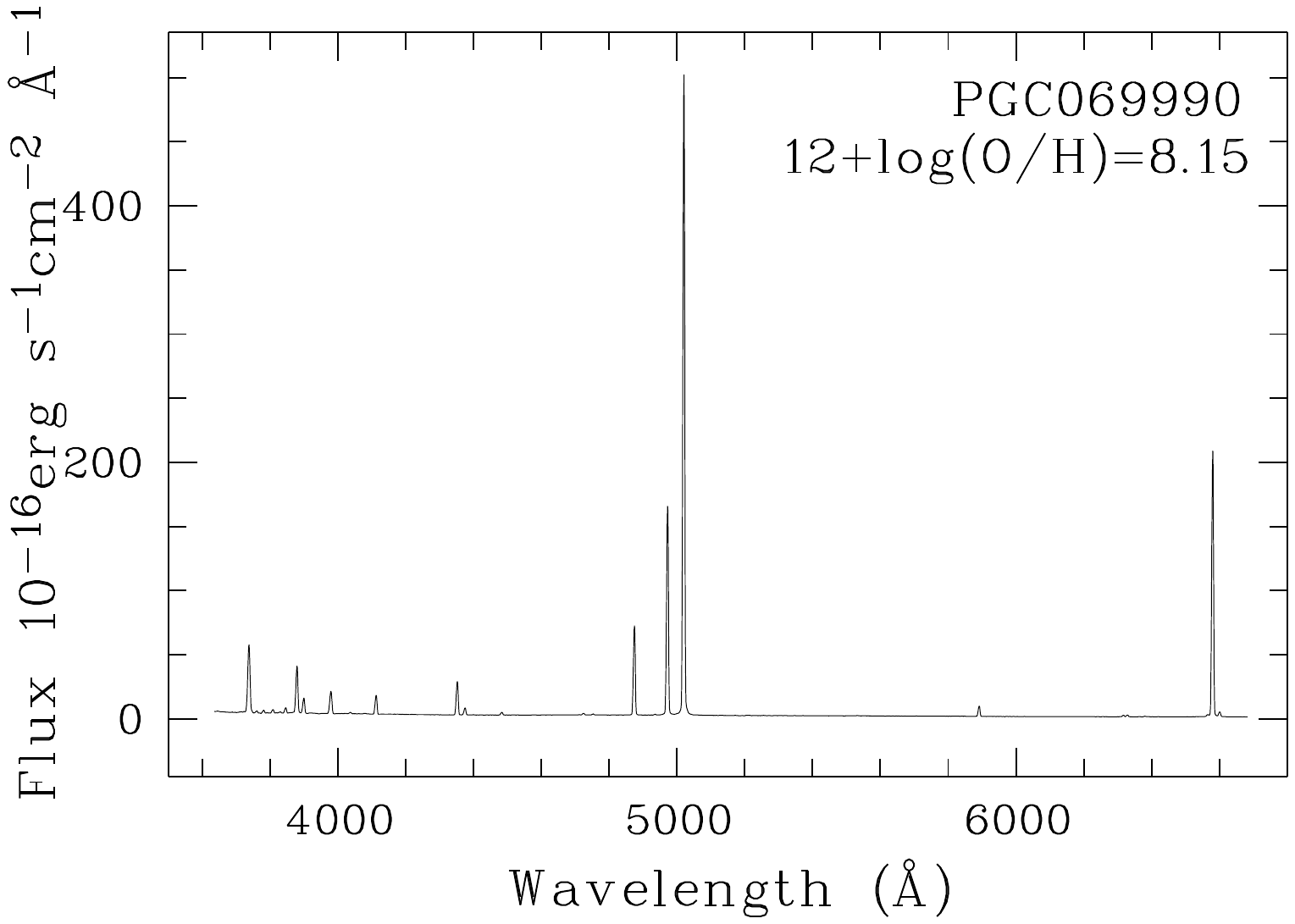}
\includegraphics[width=4.0cm,angle=-90,clip=]{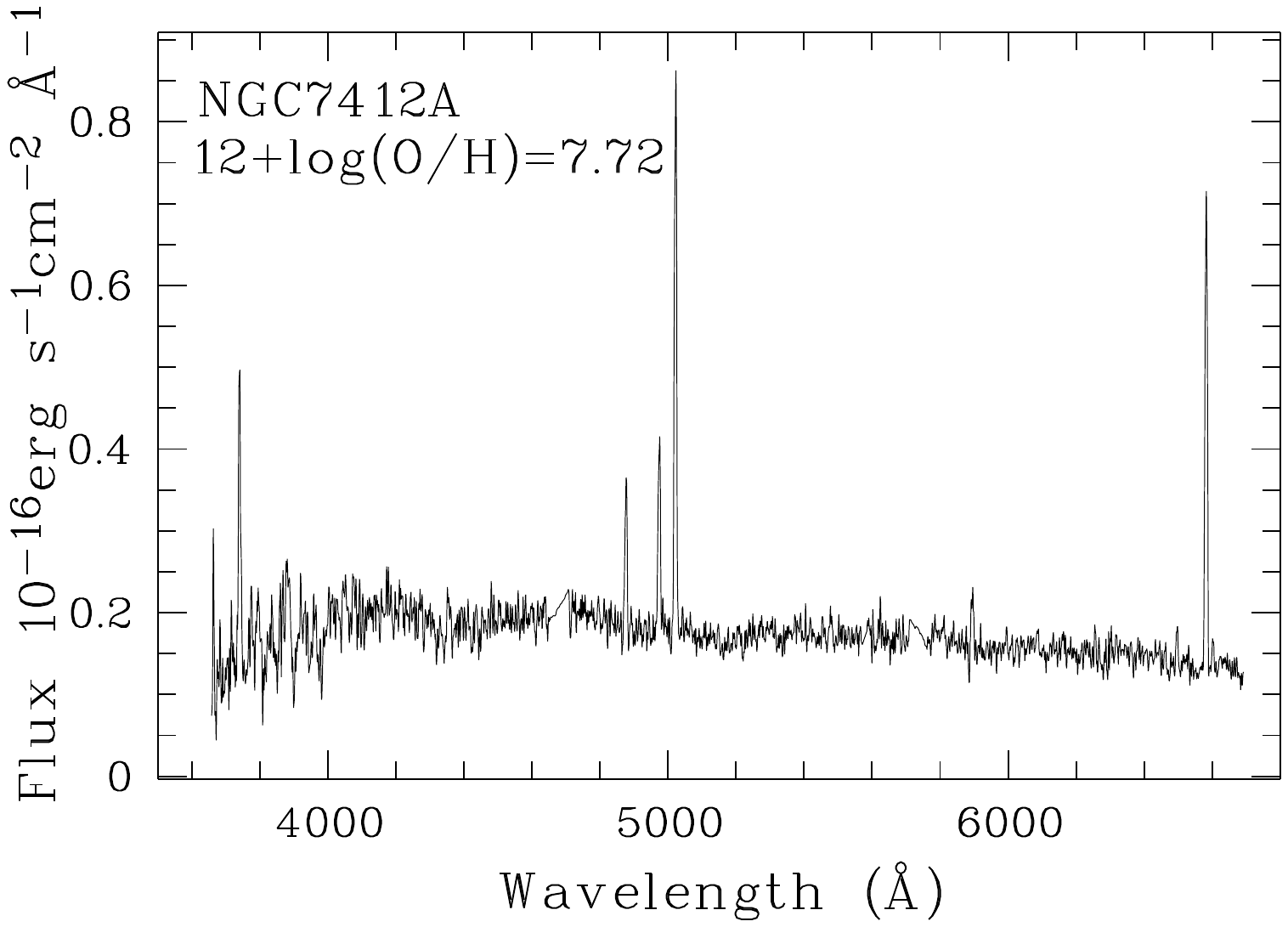}
\includegraphics[width=4.0cm,angle=-90,clip=]{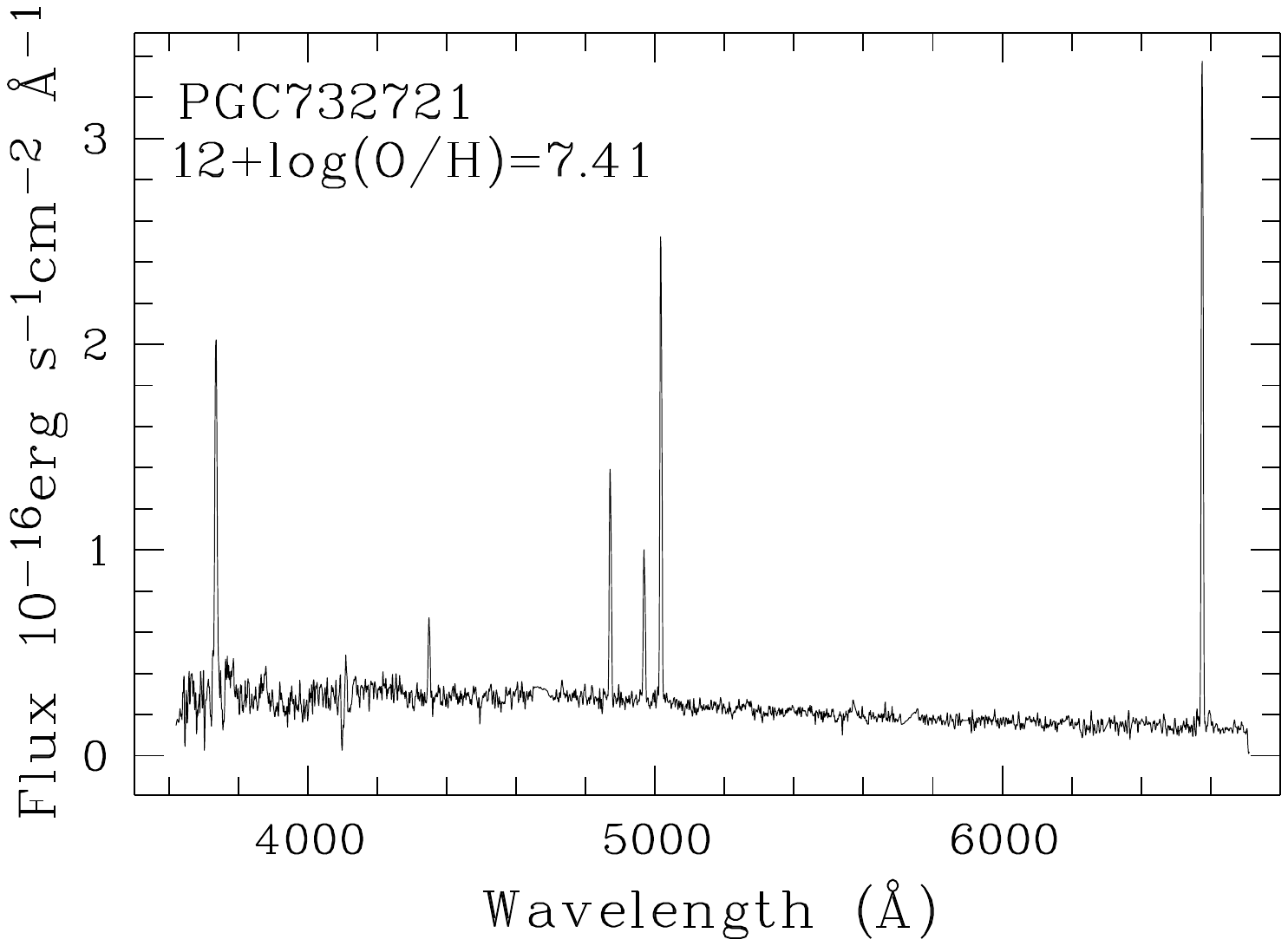}
\caption{SALT 1D spectra of the nearby void galaxies.
The galaxy name and derived value of 12+$\log$(O/H) are shown at the top of each box.
See the text for discussion of individual objects.
}
\label{fig:SALT_1Dp2}
\end{figure*}

\begin{figure*}
\includegraphics[width=4.0cm,angle=-90,clip=]{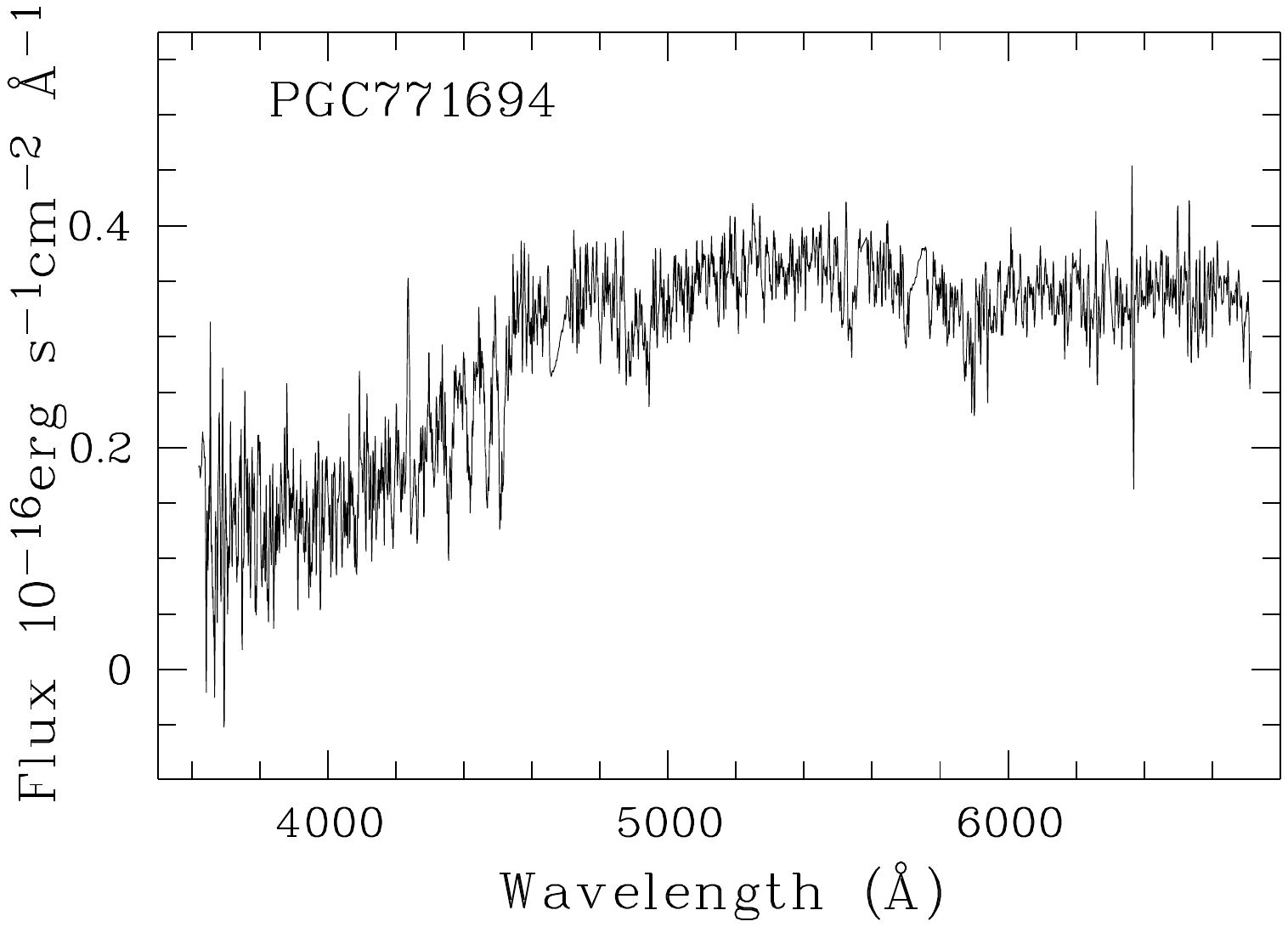}
\includegraphics[width=4.0cm,angle=-90,clip=]{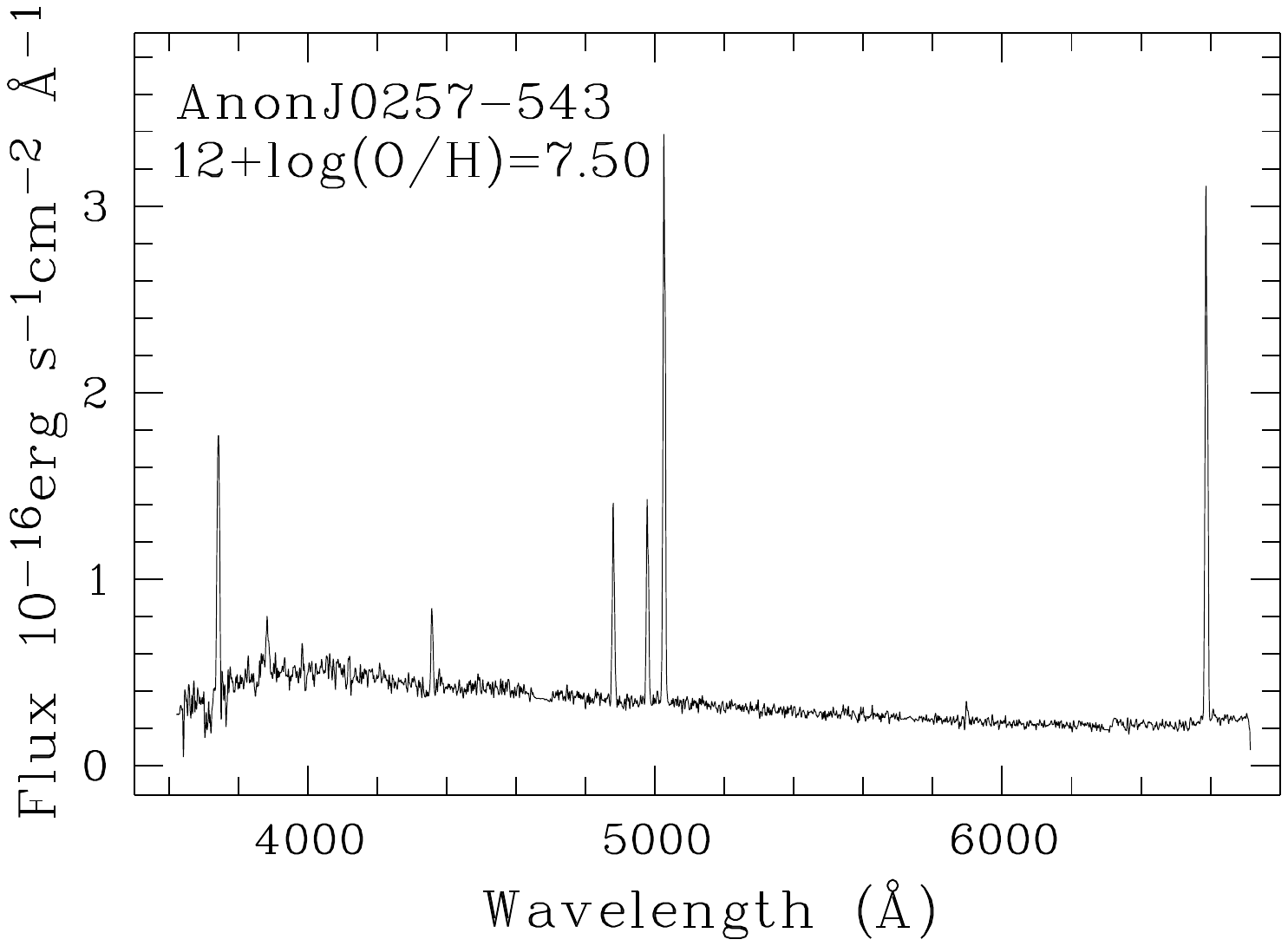}
\includegraphics[width=4.0cm,angle=-90,clip=]{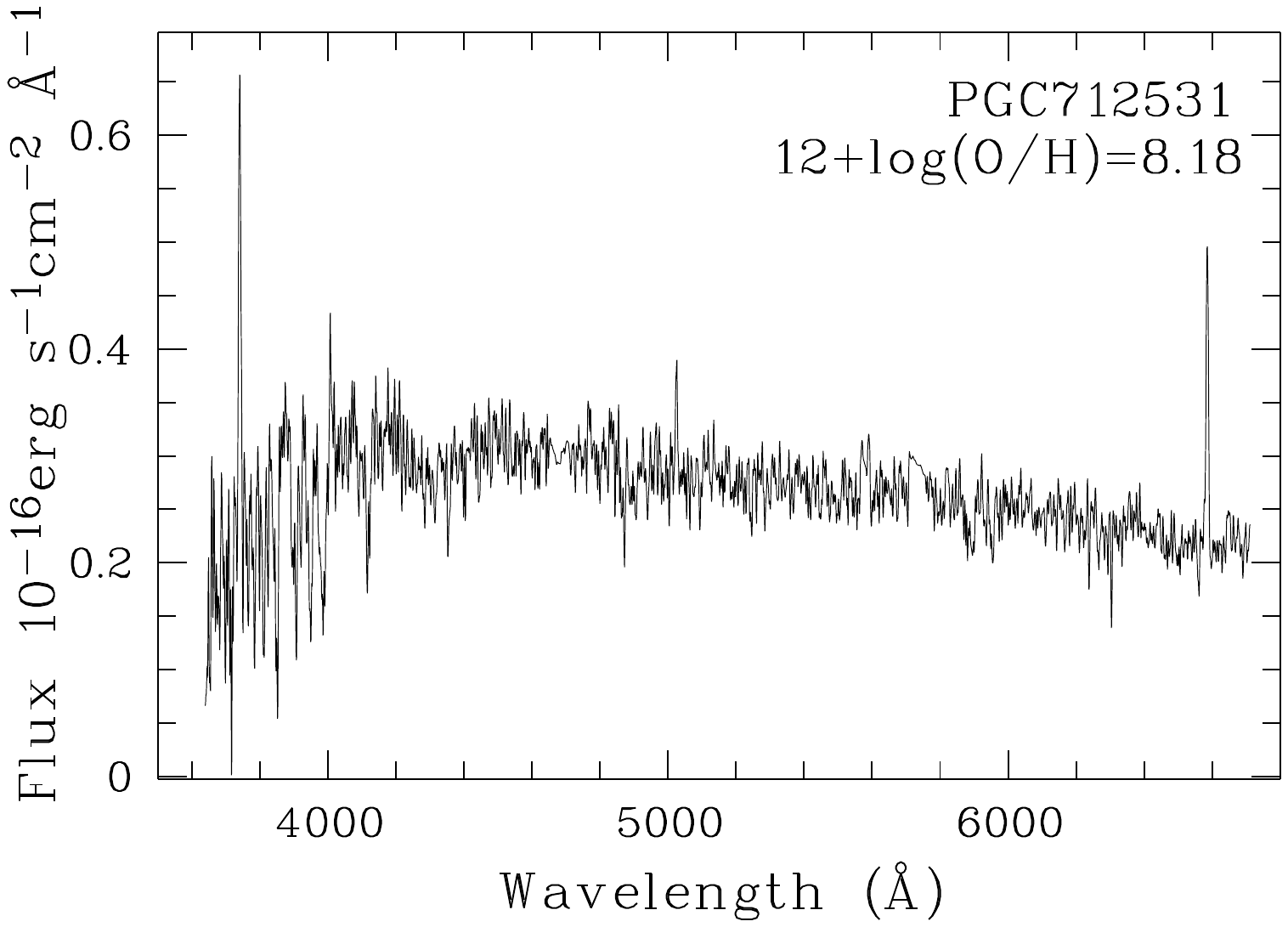}
\includegraphics[width=4.0cm,angle=-90,clip=]{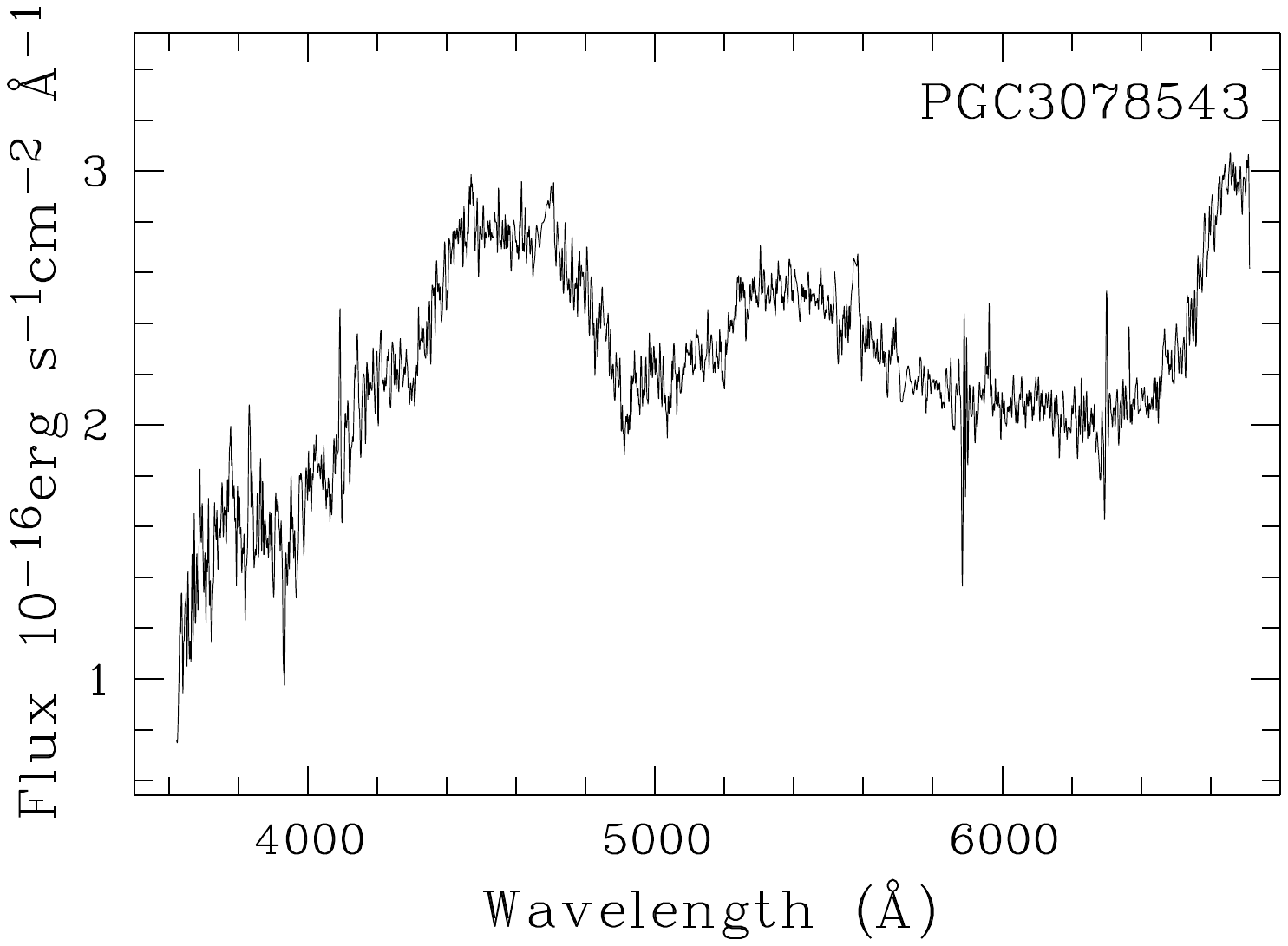}
\includegraphics[width=4.0cm,angle=-90,clip=]{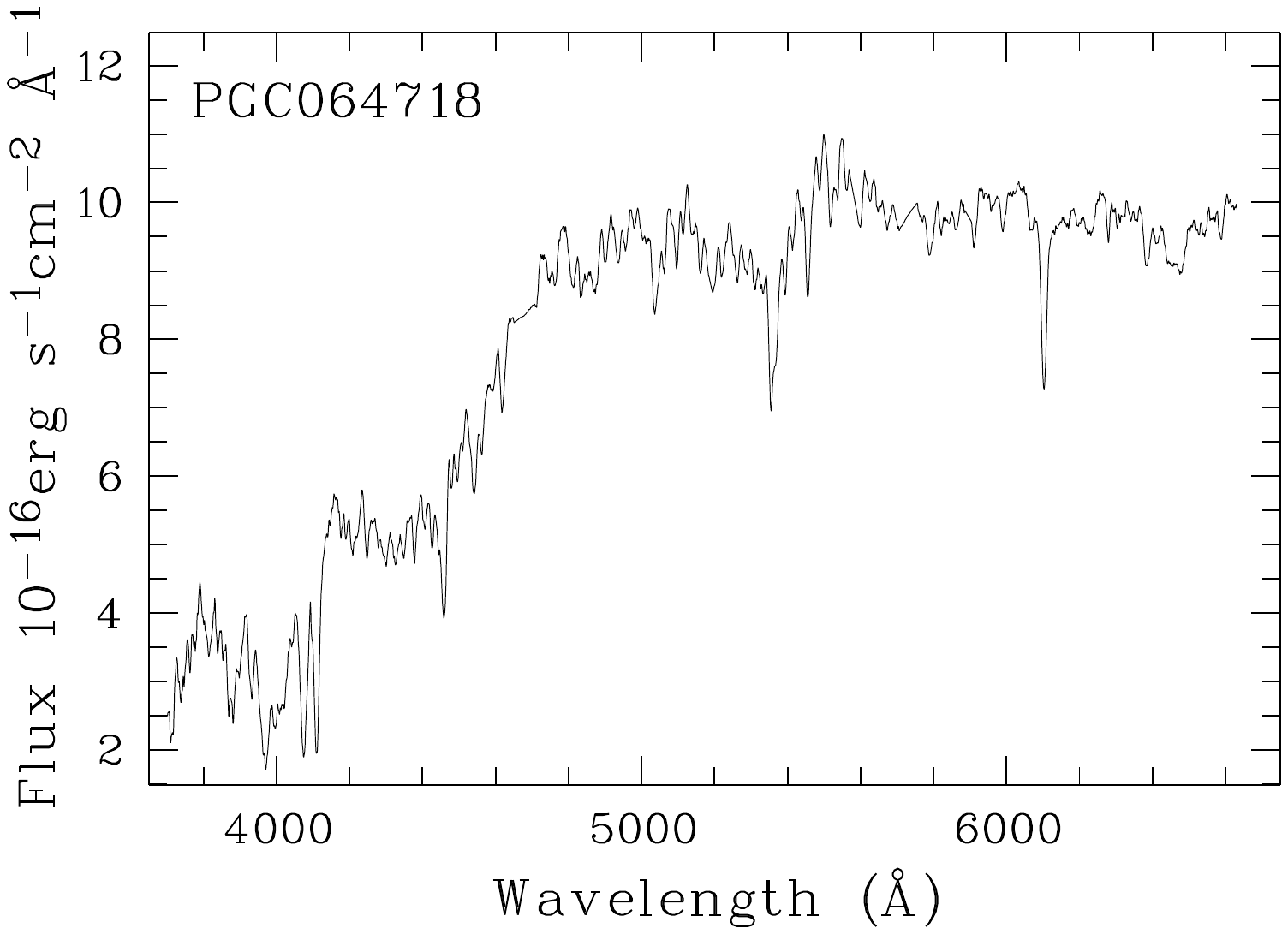}
\includegraphics[width=4.0cm,angle=-90,clip=]{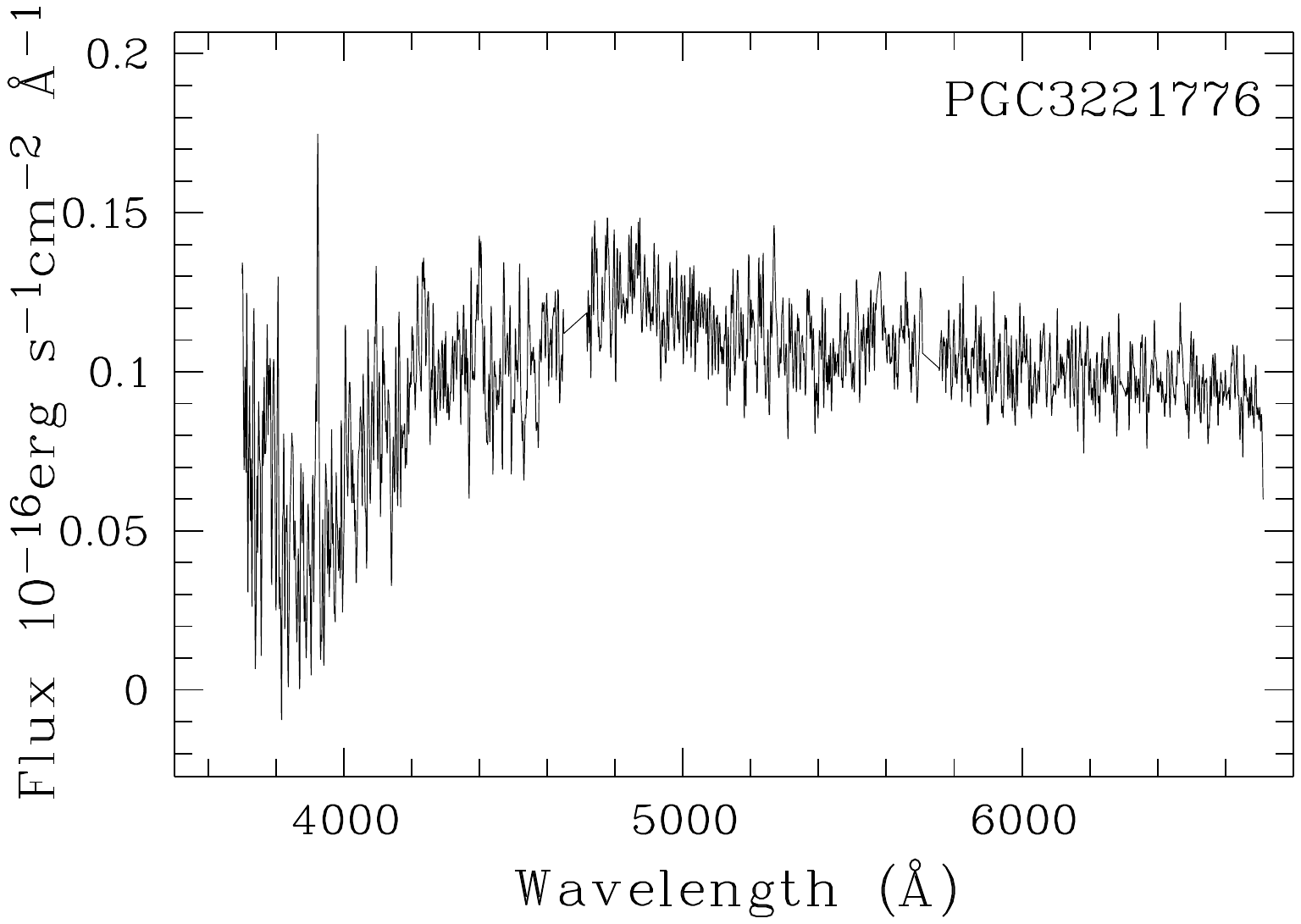}
\includegraphics[width=4.0cm,angle=-90,clip=]{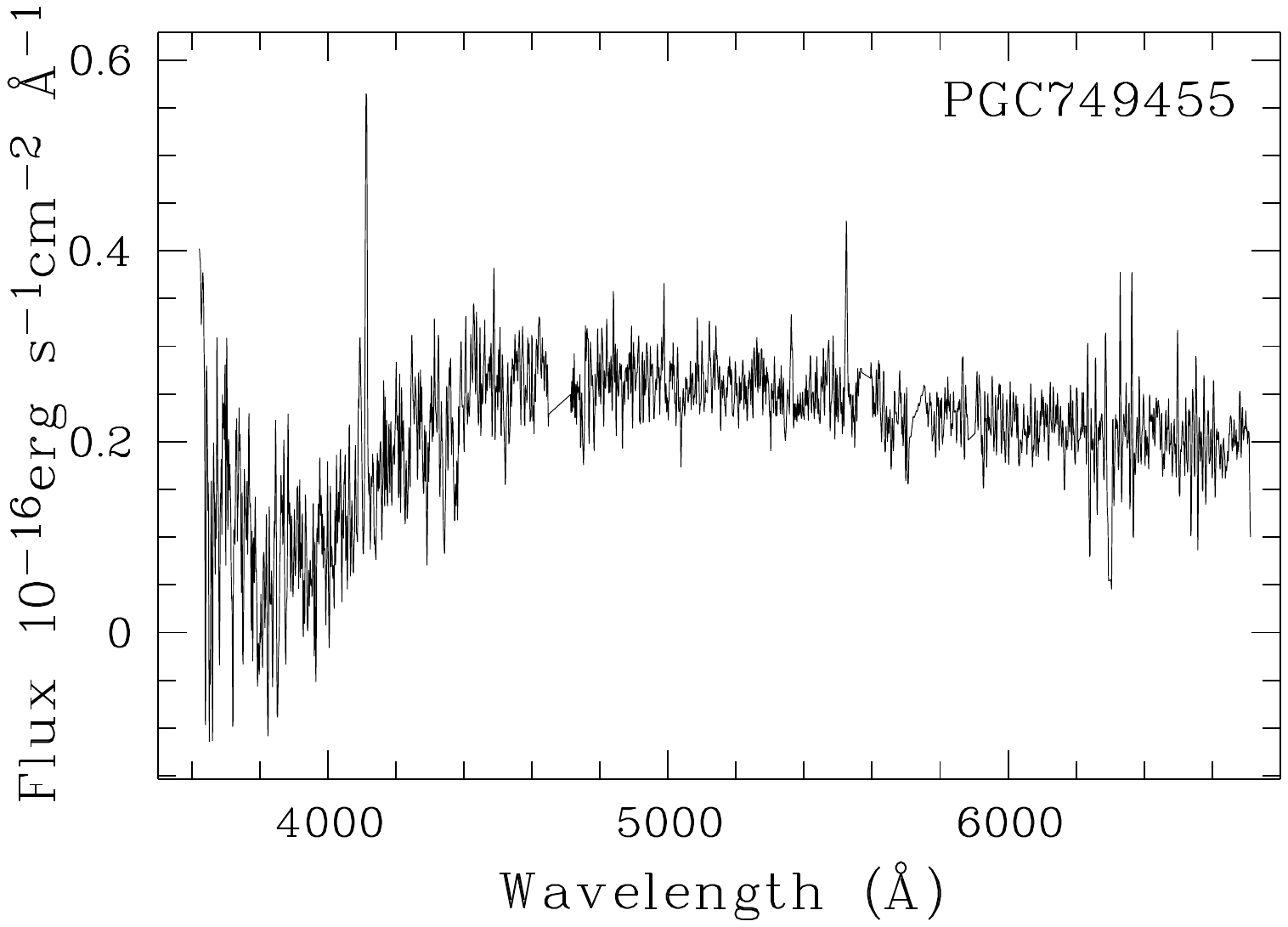}
\caption{SALT 1D spectra of galaxies with wrong velocities.
The galaxy names are shown at the top of each box.
See text for discussion of individual objects.
}
\label{fig:SALT_wrong_1D}
\end{figure*}

\section{Tables with line fluxes and derived parameters}

The tables in this Appendix include the measured line fluxes $F(\lambda)$
(divided by the flux of H$\beta$)  and the line fluxes $I(\lambda)$,
corrected for extinction and underlying stellar Balmer absorption,
with their errors. The error for $F(H\beta)$ reflects its
measurement uncertainty.
The tables also include the measured $EW$ of H$\beta$ emission
and the derived parameters: the extinction coefficient $C(H\beta)$,
the equivalent width of the underlying stellar Balmer absorptions $EW(abs)$,
the electron temperatures T$_{\rm e}$(OIII) and T$_{\rm e}$(OII) in two zones
of Oxygen ionisation. T$_{\rm e}$(OII) is calculated from T$_{\rm e}$(OIII)
with the empirical relation mentioned in Section~3   
(formula 2).

In the case of the auroral line [O{\sc iii}]$\lambda$4363~\AA\
is detected,  T$_{\rm e}$(OIII) is calculated via the standard formula for the direct method
from Alller (1984). 
See formula (1) in Izotov et al. (2006). 
In the opposite case, T$_{\rm e}$(OIII) is estimated via the formulae of the mse method
(the modified 'semi-empirical' method of  Izotov and Thuan (2007). 
These formulae are presented in the Appendix of Pustilnik et al. (2021). 
The latter formulae include also the dependence of T$_{\rm e}$(OIII)
on the excitation parameter O$_{\mathrm {32}}$.

We also present the derived Oxygen abundances in two stages of ionisation,
derived with formulae (3) and (5) from Izotov et al. (2006). 
and the total value of O/H, including its value in units of 12+$\log$(O/H).
Electron densities $n_{\rm e}$ in \HII-regions could not be estimated
because the doublet [S{\sc ii}]$\lambda\lambda$6716,6730~\AA\
was outside the observed wavelength range. In this case we adopted
$n_{\rm e}$ =  10~cm$^{-3}$, typical of \HII-regions in dIrr galaxies.

When the faint auroral line [O{\sc iii}]$\lambda$4363~\AA\ was found
in the spectra, O/H was estimated via the direct method and marked as 12+$\log$(O/H) (d).
Otherwise, we used two methods described in Section 4. 
In the first variant, the
O/H values are derived via the so-called modified semi-empirical method with
the internal rms scatter of 0.09~dex. This method is described in Pustilnik et al. (2021). 
and in turn, is based on the semi-empirical method of Izotov and Thuan (2007). 
These results are marked as (mse,c) (see more details in Section~4.  
This means that the small correction of 0.03~dex (for the lowest O/H) to 0.0~dex
(for the largest O/H) was applied to put this way derived O/H to the same zero-point
as for the direct method, in order to analyse objects with O/H, derived via different
methods, in the common samples.

For the lowest O/H objects (12+log(O/H) $\lesssim$ 7.5~dex), we employed
the empirical estimator by Izotov et al. (2019)     
based on the relative fluxes of strong Oxygen lines.
Besides the commonly-used parameter R$_{\mathrm 23}$, it also includes the excitation
parameter O$_{\mathrm 32}$ (I([O{\sc iii}]5007)/I([O{\sc ii}]3727). The authors estimated
the internal rms scatter of this estimator on the level of $\sim$0.05~ex.
Our additional check of this estimator (Pustilnik et al. 2021)  
on a substantially larger sample
of \HII-regions with the direct values of very low O/H and a wide range of O$_{\mathrm 32}$,
resulted in even smaller rms scatter of $\sim$0.04~dex.

The values of O/H, estimated by this empirical estimator are marked (s).
For these estimates, we also apply  a small correction (--0.01 dex)
to the original method value, which puts them
on the zero-point of the direct method as shown in Pustilnik et al. (2021). 


\begin{table*}
\centering{
\caption{Line intensities and derived parameters of ESO409-015, UGC00695 and ESO115-021}
\label{t:Intens1}
\begin{tabular}{lcccccc} \hline
\rule{0pt}{10pt}
& \MC{2}{c}{ESO409-015=J0005--2805}      
& \MC{2}{c}{UGC00695=J0107+0103}         
& \MC{2}{c}{ESO115-021=J0237--6120}        \\ \hline  
\rule{0pt}{10pt}                  
$\lambda_{0}$(\AA) Ion   & F($\lambda$)/F(H$\beta$)&I($\lambda$)/I(H$\beta$) & F($\lambda$)/F(H$\beta$)&I($\lambda$)/I(H$\beta$) & F($\lambda$)/F(H$\beta$)&I($\lambda$)/I(H$\beta$)  \\ \hline
3727\ [O\ {\sc ii}]\                   &   1.338$\pm$ 0.024 &  1.516$\pm$ 0.031  &  2.846$\pm$ 0.067 &  3.016$\pm$ 0.090  &  2.527$\pm$ 0.041 &  2.539$\pm$ 0.048         \\
3868\ [Ne\ {\sc iii}]\                 &   0.294$\pm$ 0.007 &  0.326$\pm$ 0.008  &        ...        &        ...         &  0.156$\pm$ 0.012  &  0.155$\pm$ 0.012        \\
3889\ He\ {\sc i}\ +\ H8\              &   0.139$\pm$ 0.004 &  0.199$\pm$ 0.007  &        ...        &        ...         &  0.133$\pm$ 0.011  &  0.204$\pm$ 0.021        \\
3967\ [Ne\ {\sc iii}]\ +\ H7\          &   0.200$\pm$ 0.004 &  0.262$\pm$ 0.006  &        ...        &        ...         &  0.140$\pm$ 0.008  &  0.208$\pm$ 0.017        \\
4026\ He\ {\sc i}\                     &   0.016$\pm$ 0.002 &  0.017$\pm$ 0.002  &        ...        &        ...         &        ...        &        ...               \\
4101\ H$\delta$\                       &   0.215$\pm$ 0.005 &  0.274$\pm$ 0.007  &  0.094$\pm$ 0.014 &  0.293$\pm$ 0.063  &  0.198$\pm$ 0.009 &  0.263$\pm$ 0.016        \\
\end{tabular}
 }
\end{table*}

\begin{table*}
\centering{
\caption{Line intensities and derived parameters of ESO154-023, NGC1311 and IC1959}
\label{t:Intens2}
\begin{tabular}{lcccccc} \hline
\rule{0pt}{10pt}
& \MC{2}{c}{ESO154-023=J0256--5434}   
& \MC{2}{c}{NGC1311=J0320--5211}      
& \MC{2}{c}{IC1959=J0333--5024}        \\ \hline  
\rule{0pt}{10pt}                  
$\lambda_{0}$(\AA) Ion   & F($\lambda$)/F(H$\beta$)&I($\lambda$)/I(H$\beta$) & F($\lambda$)/F(H$\beta$)&I($\lambda$)/I(H$\beta$) & F($\lambda$)/F(H$\beta$)&I($\lambda$)/I(H$\beta$)  \\ \hline
3727\ [O\ {\sc ii}]\                    &  2.383$\pm$ 0.063 &  2.362$\pm$ 0.070   &  3.052$\pm$ 0.075 &  2.605$\pm$ 0.088  &  2.601$\pm$ 0.044 &  2.588$\pm$ 0.048        \\
3868\ [Ne\ {\sc iii}]\                 &  0.407$\pm$ 0.024 &  0.403$\pm$ 0.025   &  0.380$\pm$ 0.019 &  0.322$\pm$ 0.020   &  0.216$\pm$ 0.005 &  0.215$\pm$ 0.005        \\
3889\ He\ {\sc i}\ +\ H8\              &  0.163$\pm$ 0.019 &  0.178$\pm$ 0.023   &  0.026$\pm$ 0.009 &  0.278$\pm$ 0.167   &  0.179$\pm$ 0.004 &  0.187$\pm$ 0.005        \\
3967\ [Ne\ {\sc iii}]\ +\ H7\          &  0.278$\pm$ 0.012 &  0.290$\pm$ 0.015   &        ...        &        ...         &  0.198$\pm$ 0.004 &  0.205$\pm$ 0.005        \\
4101\ H$\delta$\                       &  0.246$\pm$ 0.012 &  0.259$\pm$ 0.016   &  0.056$\pm$ 0.007 &  0.295$\pm$ 0.061  &  0.247$\pm$ 0.005 &  0.254$\pm$ 0.006        \\
4340\ H$\gamma$\                       &  0.472$\pm$ 0.035 &  0.479$\pm$ 0.037   &  0.290$\pm$ 0.040 &  0.468$\pm$ 0.090  &  0.419$\pm$ 0.012 &  0.424$\pm$ 0.012        \\
\end{tabular}
 }
\end{table*}

\begin{table*}
\centering{
\caption{Line intensities and derived parameters of ESO302-021, ESO359-029 and ESO119-016}
\label{t:Intens3}
\begin{tabular}{lcccccc} \hline
\rule{0pt}{10pt}
& \MC{2}{c}{ESO302-021=J0355--4041}      
& \MC{2}{c}{ESO359-029=J0412--3300}      
& \MC{2}{c}{ESO119-016=J0451--6139}        \\ \hline     
\rule{0pt}{10pt}                  
$\lambda_{0}$(\AA) Ion   & F($\lambda$)/F(H$\beta$)&I($\lambda$)/I(H$\beta$) & F($\lambda$)/F(H$\beta$)&I($\lambda$)/I(H$\beta$) & F($\lambda$)/F(H$\beta$)&I($\lambda$)/I(H$\beta$)  \\ \hline
3727\ [O\ {\sc ii}]\                  &  1.292$\pm$ 0.027 &  1.176$\pm$ 0.028   &  3.648$\pm$ 0.194 &  3.517$\pm$ 0.261  &  3.364$\pm$ 0.164 &  3.452$\pm$ 0.195         \\
4101\ H$\delta$\                      &  0.169$\pm$ 0.006 &  0.267$\pm$ 0.013   &  0.145$\pm$ 0.025 &  0.327$\pm$ 0.083  &  0.120$\pm$ 0.018 &  0.183$\pm$ 0.031         \\
4340\ H$\gamma$\                      &  0.365$\pm$ 0.009 &  0.442$\pm$ 0.013   &  0.272$\pm$ 0.040 &  0.454$\pm$ 0.093  &  0.498$\pm$ 0.116 &  0.542$\pm$ 0.133         \\
4363\ [O\ {\sc iii}]\                 &  0.097$\pm$ 0.006 &  0.088$\pm$ 0.006   &        ...        &        ...         &  0.082$\pm$ 0.097 &  0.081$\pm$ 0.100         \\
4471\ He\ {\sc i}\                    &        ...        &        ...          &        ...        &        ...         &  0.135$\pm$ 0.030 &  0.132$\pm$ 0.030         \\
4861\ H$\beta$\                       &  1.000$\pm$ 0.020 &  1.000$\pm$ 0.023   &  1.000$\pm$ 0.063 &  1.000$\pm$ 0.082  &  1.000$\pm$ 0.046 &  1.000$\pm$ 0.048         \\
\end{tabular}
 }
\end{table*}

\begin{table*}
\centering{
\caption{Line intensities and derived parameters of HIPASSJ0525, PGC017603 and PGC017716}
\label{t:Intens4}
\begin{tabular}{lcccccc} \hline
\rule{0pt}{10pt}
& \MC{2}{c}{HIPASSJ0525=J0525--6315}      
& \MC{2}{c}{PGC017603=J0541+0640}      
& \MC{2}{c}{PGC017716=J0545+0504}        \\ \hline 
\rule{0pt}{10pt}                  
$\lambda_{0}$(\AA) Ion   & F($\lambda$)/F(H$\beta$)&I($\lambda$)/I(H$\beta$) & F($\lambda$)/F(H$\beta$)&I($\lambda$)/I(H$\beta$) & F($\lambda$)/F(H$\beta$)&I($\lambda$)/I(H$\beta$)  \\ \hline
3727\ [O\ {\sc ii}]\                   &  1.838$\pm$ 0.042 &  2.167$\pm$ 0.053   &  1.760$\pm$ 0.035 &  2.966$\pm$ 0.067  &  0.829$\pm$ 0.086 &  1.368$\pm$ 0.095        \\
3798\ H10\                             &  0.024$\pm$ 0.004 &  0.032$\pm$ 0.007   &        ...        &        ...         &        ...        &        ...               \\
3835\ H9\                              &  0.040$\pm$ 0.006 &  0.050$\pm$ 0.009   &        ...        &        ...         &        ...        &        ...               \\
3868\ [Ne\ {\sc iii}]\                 &  0.319$\pm$ 0.008 &  0.367$\pm$ 0.010   &  0.143$\pm$ 0.011 &  0.222$\pm$ 0.019  &        ...        &        ...               \\
3889\ He\ {\sc i}\ +\ H8\              &  0.160$\pm$ 0.009 &  0.187$\pm$ 0.011   &  0.075$\pm$ 0.008 &  0.189$\pm$ 0.025  &        ...        &        ...               \\
3967\ [Ne\ {\sc iii}]\ +\ H7\          &  0.221$\pm$ 0.009 &  0.254$\pm$ 0.012   &  0.091$\pm$ 0.005 &  0.205$\pm$ 0.015  &  0.145$\pm$ 0.032 &  0.285$\pm$ 0.079        \\
\end{tabular}
 }
\end{table*}

\begin{table*}
\centering{
\caption{Line intensities and derived parameters of ESO364-029, ESO490-017 and PGC076040}
\label{t:Intens5}
\begin{tabular}{lcccccc} \hline
\rule{0pt}{10pt}
& \MC{2}{c}{ESO364-029=J0605--3304}      
& \MC{2}{c}{ESO490-017=J0637--2600}      
& \MC{2}{c}{PGC076040=J0646--1756}        \\ \hline
\rule{0pt}{10pt}                  
$\lambda_{0}$(\AA) Ion   & F($\lambda$)/F(H$\beta$)&I($\lambda$)/I(H$\beta$) & F($\lambda$)/F(H$\beta$)&I($\lambda$)/I(H$\beta$) & F($\lambda$)/F(H$\beta$)&I($\lambda$)/I(H$\beta$)  \\ \hline
3727\ [O\ {\sc ii}]\                  &  1.788$\pm$ 0.046 &  1.885$\pm$ 0.054   &  2.850$\pm$ 0.056 &  3.107$\pm$ 0.071  &  1.852$\pm$ 0.073 &  3.474$\pm$ 0.167         \\
3868\ [Ne\ {\sc iii}]\                &  0.237$\pm$ 0.018 &  0.246$\pm$ 0.020   &  0.141$\pm$ 0.009 &  0.150$\pm$ 0.011  &        ...        &        ...                \\
3889\ He\ {\sc i}\ +\ H8\             &  0.153$\pm$ 0.018 &  0.232$\pm$ 0.031   &  0.137$\pm$ 0.007 &  0.212$\pm$ 0.013  &        ...        &        ...                \\
3967\ [Ne\ {\sc iii}]\ +\ H7\         &  0.190$\pm$ 0.013 &  0.275$\pm$ 0.022   &  0.119$\pm$ 0.005 &  0.190$\pm$ 0.011  &        ...        &        ...                \\
4101\ H$\delta$\                      &  0.170$\pm$ 0.010 &  0.253$\pm$ 0.018   &  0.185$\pm$ 0.008 &  0.269$\pm$ 0.015  &  0.064$\pm$ 0.014 &  0.267$\pm$ 0.082         \\
4340\ H$\gamma$\                      &  0.423$\pm$ 0.037 &  0.479$\pm$ 0.044   &  0.398$\pm$ 0.016 &  0.467$\pm$ 0.021  &  0.246$\pm$ 0.051 &  0.461$\pm$ 0.121         \\
\end{tabular}
 }
\end{table*}

\begin{table*}
\centering{
\caption{Line intensities and derived parameters of ESO059-001, ESO496-010 and PGC044982}
\label{t:Intens6}
\begin{tabular}{lcccccc} \hline
\rule{0pt}{10pt}
& \MC{2}{c}{ESO059-001=J0731--6811}      
& \MC{2}{c}{ESO496-010=J0849--2619}      
& \MC{2}{c}{PGC044982=J1302--1714}        \\ \hline
\rule{0pt}{10pt}                  
$\lambda_{0}$(\AA) Ion   & F($\lambda$)/F(H$\beta$)&I($\lambda$)/I(H$\beta$) & F($\lambda$)/F(H$\beta$)&I($\lambda$)/I(H$\beta$) & F($\lambda$)/F(H$\beta$)&I($\lambda$)/I(H$\beta$)  \\ \hline
3727\ [O\ {\sc ii}]\                  &  2.746$\pm$ 0.128 &  2.638$\pm$ 0.152   &  2.982$\pm$ 0.083 &  3.428$\pm$ 0.113  &  3.889$\pm$ 0.417 &  3.942$\pm$ 0.572         \\
3868\ [Ne\ {\sc iii}]\                &  0.062$\pm$ 0.012 &  0.059$\pm$ 0.013   &        ...        &        ...         &        ...        &        ...                \\
3889\ He\ {\sc i}\ +\ H8\             &  0.051$\pm$ 0.014 &  0.156$\pm$ 0.062   &  0.103$\pm$ 0.016 &  0.222$\pm$ 0.043  &        ...        &        ...                \\
3967\ [Ne\ {\sc iii}]\ +\ H7\         &        ...        &        ...          &  0.114$\pm$ 0.019 &  0.219$\pm$ 0.044  &        ...        &        ...                \\
4101\ H$\delta$\                      &  0.116$\pm$ 0.012 &  0.235$\pm$ 0.034   &  0.168$\pm$ 0.014 &  0.276$\pm$ 0.030  &        ...        &        ...                \\
4340\ H$\gamma$\                      &  0.402$\pm$ 0.029 &  0.488$\pm$ 0.042   &  0.358$\pm$ 0.016 &  0.465$\pm$ 0.027  &  0.273$\pm$ 0.064 &  0.471$\pm$ 0.159         \\
\end{tabular}
 }
\end{table*}

\begin{table*}
\centering{
\caption{Line intensities and derived parameters of ESO274-001, HIPASSJ1558-10 and IC4951}
\label{t:Intens7}
\begin{tabular}{lcccccc} \hline
\rule{0pt}{10pt}
& \MC{2}{c}{ESO274-001=J1514--4648}      
& \MC{2}{c}{HIPASSJ1558-10=J1558--1032}      
& \MC{2}{c}{IC4951=J2009--6151}        \\ \hline   
\rule{0pt}{10pt}                  
$\lambda_{0}$(\AA) Ion   & F($\lambda$)/F(H$\beta$)&I($\lambda$)/I(H$\beta$) & F($\lambda$)/F(H$\beta$)&I($\lambda$)/I(H$\beta$) & F($\lambda$)/F(H$\beta$)&I($\lambda$)/I(H$\beta$)  \\ \hline
3727\ [O\ {\sc ii}]\                  &  2.003$\pm$ 0.046 &  3.088$\pm$ 0.079   &  1.029$\pm$ 0.026 &  1.272$\pm$ 0.035  &  1.230$\pm$ 0.035 &  1.475$\pm$ 0.046         \\
3868\ [Ne\ {\sc iii}]\                &  0.165$\pm$ 0.018 &  0.239$\pm$ 0.026   &  0.281$\pm$ 0.008 &  0.336$\pm$ 0.011  &  0.323$\pm$ 0.020 &  0.434$\pm$ 0.25          \\
3889\ He\ {\sc i}\ +\ H8\             &  0.093$\pm$ 0.013 &  0.138$\pm$ 0.024   &  0.149$\pm$ 0.006 &  0.215$\pm$ 0.013  &  0.108$\pm$ 0.010 &  0.162$\pm$ 0.017         \\
3967\ [Ne\ {\sc iii}]\ +\ H7\         &  0.123$\pm$ 0.012 &  0.174$\pm$ 0.021   &  0.167$\pm$ 0.008 &  0.233$\pm$ 0.015  &  0.123$\pm$ 0.011 &  0.181$\pm$ 0.018         \\
4101\ H$\delta$\                      &  0.197$\pm$ 0.013 &  0.263$\pm$ 0.023   &  0.191$\pm$ 0.009 &  0.258$\pm$ 0.016  &  0.209$\pm$ 0.007 &  0.269$\pm$ 0.011         \\
4340\ H$\gamma$\                      &  0.424$\pm$ 0.041 &  0.513$\pm$ 0.052   &  0.418$\pm$ 0.025 &  0.480$\pm$ 0.031  &  0.416$\pm$ 0.024 &  0.474$\pm$ 0.029         \\
\end{tabular}
 }
\end{table*}

\begin{table*}
\centering{
\caption{Line intensities and derived parameters of NGC7064, PGC677866 and PGC069224}
\label{t:Intens8}
\begin{tabular}{lcccccc} \hline
\rule{0pt}{10pt}
& \MC{2}{c}{NGC7064=J2129--5246}      
& \MC{2}{c}{PGC677866=J2157--3319}      
& \MC{2}{c}{PGC069224=J2234--0442}        \\ \hline  
\rule{0pt}{10pt}                  
$\lambda_{0}$(\AA) Ion   & F($\lambda$)/F(H$\beta$)&I($\lambda$)/I(H$\beta$) & F($\lambda$)/F(H$\beta$)&I($\lambda$)/I(H$\beta$) & F($\lambda$)/F(H$\beta$)&I($\lambda$)/I(H$\beta$)  \\ \hline
3727\ [O\ {\sc ii}]\                  &  3.390$\pm$ 0.068 &  3.507$\pm$ 0.082   &  3.967$\pm$ 0.368 &  2.889$\pm$ 0.450  &  2.147$\pm$ 0.066 &  2.116$\pm$ 0.077         \\
3868\ [Ne\ {\sc iii}]\                &  0.169$\pm$ 0.015 &  0.173$\pm$ 0.017   &        ...        &        ...         &        ...        &        ...                \\
3889\ He\ {\sc i}\ +\ H8\             &  0.102$\pm$ 0.015 &  0.205$\pm$ 0.036   &        ...        &        ...         &        ...        &        ...                \\
3967\ [Ne\ {\sc iii}]\ +\ H7\         &  0.114$\pm$ 0.006 &  0.210$\pm$ 0.016   &        ...        &        ...         &        ...        &        ...                \\
4101\ H$\delta$\                      &  0.177$\pm$ 0.008 &  0.267$\pm$ 0.016   &        ...        &        ...         &  0.178$\pm$ 0.013 &  0.283$\pm$ 0.027         \\
4340\ H$\gamma$\                      &  0.403$\pm$ 0.027 &  0.472$\pm$ 0.035   &  0.110$\pm$ 0.034 &  0.459$\pm$ 0.295  &  0.382$\pm$ 0.015 &  0.456$\pm$ 0.022         \\
\end{tabular}
 }
\end{table*}

\begin{table*}
\centering{
\caption{Line intensities and derived parameters of PGC069415, ESO346-007 and PGC069990}
\label{t:Intens9}
\begin{tabular}{lcccccc} \hline
\rule{0pt}{10pt}
& \MC{2}{c}{PGC069415=J2239--0445}      
& \MC{2}{c}{ESO346-007=J2253--3847}      
& \MC{2}{c}{PGC069990=J2254--2653}        \\ \hline
\rule{0pt}{10pt}                  
$\lambda_{0}$(\AA) Ion   & F($\lambda$)/F(H$\beta$)&I($\lambda$)/I(H$\beta$) & F($\lambda$)/F(H$\beta$)&I($\lambda$)/I(H$\beta$) & F($\lambda$)/F(H$\beta$)&I($\lambda$)/I(H$\beta$)  \\ \hline
3727\ [O\ {\sc ii}]\                  &  0.919$\pm$ 0.111 &  1.054$\pm$ 0.131   &  4.297$\pm$ 0.107 &  4.151$\pm$ 0.143  &  0.941$\pm$ 0.021 &  0.903$\pm$ 0.023         \\
3868\ [Ne\ {\sc iii}]\                &        ...        &        ...          &        ...        &        ...         &  0.565$\pm$ 0.016 &  0.541$\pm$ 0.016         \\
3889\ He\ {\sc i}\ +\ H8\             &        ...        &        ...          &        ...        &        ...         &  0.180$\pm$ 0.005 &  0.236$\pm$ 0.008         \\
3967\ [Ne\ {\sc iii}]\ +\ H7\         &        ...        &        ...          &        ...        &        ...         &  0.289$\pm$ 0.007 &  0.338$\pm$ 0.009         \\
4101\ H$\delta$\                      &  0.238$\pm$ 0.034 &  0.281$\pm$ 0.046   &        ...        &        ...         &  0.216$\pm$ 0.006 &  0.263$\pm$ 0.008         \\
4340\ H$\gamma$\                      &  0.423$\pm$ 0.118 &  0.463$\pm$ 0.131   &  0.286$\pm$ 0.020 &  0.473$\pm$ 0.048  &  0.394$\pm$ 0.010 &  0.421$\pm$ 0.012         \\
\end{tabular}
 }
\end{table*}

\begin{table*}
\centering{
\caption{Line intensities and derived parameters of NGC7412A and PGC732721}
\label{t:Intens10}
\begin{tabular}{lcccc} \hline
\rule{0pt}{10pt}
& \MC{2}{c}{NGC7412A=J2257--4248}      
& \MC{2}{c}{PGC732721=J2302--2909}        \\ \hline
\rule{0pt}{10pt}                  
$\lambda_{0}$(\AA) Ion    & F($\lambda$)/F(H$\beta$)&I($\lambda$)/I(H$\beta$) & F($\lambda$)/F(H$\beta$)&I($\lambda$)/I(H$\beta$)  \\ \hline
3727\ [O\ {\sc ii}]\                  &  2.569$\pm$ 0.052 &  2.525$\pm$ 0.060   &  1.903$\pm$ 0.085 &  1.750$\pm$ 0.090         \\
3868\ [Ne\ {\sc iii}]\                &  0.197$\pm$ 0.011 &  0.193$\pm$ 0.011   &        ...        &        ...                \\
3889\ He\ {\sc i}\ +\ H8\             &  0.157$\pm$ 0.011 &  0.208$\pm$ 0.017   &        ...        &        ...                \\
3967\ [Ne\ {\sc iii}]\ +\ H7\         &  0.196$\pm$ 0.010 &  0.247$\pm$ 0.015   &        ...        &        ...                \\
4101\ H$\delta$\                      &  0.206$\pm$ 0.009 &  0.263$\pm$ 0.014   &        ...        &        ...                \\
4340\ H$\gamma$\                      &  0.440$\pm$ 0.031 &  0.474$\pm$ 0.035   &  0.325$\pm$ 0.021 &  0.381$\pm$ 0.031         \\
\end{tabular}
 }
\end{table*}




\label{lastpage}

\end{document}